\documentclass[final,1p,times]{elsarticle}

\journal{International Journal of Information Security}

\usepackage{amsmath,amssymb}
\usepackage{booktabs}
\usepackage{longtable}
\usepackage{tabularx}
\usepackage{adjustbox}
\usepackage{enumitem}
\usepackage{microtype}
\usepackage{textcomp}
\usepackage{ragged2e}     % \RaggedRight used by the catalog tables
\usepackage[
    colorlinks=true,
    linkcolor=blue,
    citecolor=darkgray,
    urlcolor=blue,
    bookmarks=true,
    bookmarksnumbered=true,
    unicode=true
]{hyperref}
\usepackage{xurl}   % allow URL breaking anywhere in the bibliography

\makeatletter
\def\ps@pprintTitle{%
  \let\@oddhead\@empty\let\@evenhead\@empty
  \let\@oddfoot\@empty\let\@evenfoot\@empty}
\makeatother

\hypersetup{
  pdftitle={Measuring and Explaining the Detection Boundary of Static Security Analysis for Model Context Protocol Servers: A Mutation-Based Study},
  pdfsubject={A mutation-based framework measuring how far static security analyzers detect security-property violations in MCP servers, which capabilities move that boundary, and why the residual violations escape detection},
  pdfkeywords={Model Context Protocol, static analysis, mutation testing, security oracle, tool poisoning, rug pull, supply-chain integrity, taint analysis, schema pinning, LLM-based mutant generation}
}

\newcommand{\labname}{$\mu$MCP}
\newcommand{\code}[1]{\texttt{#1}}
\newcommand{\qmark}{\textquotedbl}

\newcounter{appxctr}

\begin{document}

\begin{frontmatter}

\title{Measuring and Explaining the Detection Boundary of Static Security Analysis for Model Context Protocol Servers: A Mutation-Based Study}

%% ------------------------------------------------------------------
%% Author block (camera-ready).
%% ------------------------------------------------------------------
\author[inst1]{Farid Feyzi\corref{cor1}}
\ead{feizi@guilan.ac.ir}
\author[inst1]{Elaheh Moharamkhani}
\author[inst1]{Hirad Azarnoush}
\cortext[cor1]{Corresponding author.}

\affiliation[inst1]{organization={Department of Engineering, University of Guilan}, city={Rasht, Guilan}, country={Iran}}

\begin{abstract}
Static security analyzers are the first automated line of defense for Model Context Protocol (MCP) servers, yet the questions that decide their practical value have not been answered against controlled ground truth: how much of the MCP weakness space they detect, which capabilities improve detection, and why valid violations still escape. We present \labname{}, a mutation-based evaluation framework in which a 30-operator catalog~--- five core code-level families (authentication, authorization, injection, schema integrity, protocol integrity), three extended families (supply-chain, network-output, crypto misuse), and one token-hygiene extension operator~--- injects single-site security-property violations into MCP servers, a five-gate runtime Security Oracle (build, start, original-secure, mutant-violates, install-time resolution) proves each violation on an independent evidence channel, and a strict attribution protocol scores each analyzer on the same validated corpus. On the synthetic development corpus, a seven-analyzer battery (four real tools, three research baselines) detects 20.4\% of 49 primary mutants; on a held-out corpus of 52 oracle-validated mutants on 11 real servers from 7 independent projects, all accepted by a blinded three-reviewer validation, the same battery detects \emph{none} (exact CI $[0.0, 6.8]$). The zero survives every attribution policy, whole-tree rescanning, and capability controls. We then build the two capabilities the baseline battery lacked: a 12-rule MCP-aware Semgrep pack and a 13-query CodeQL pack combining interfile taint tracking with dead-guard detection. On the identical 52 mutants their union detects 14 (26.9\%, exact McNemar $p = 1.22 \times 10^{-4}$); the delta is carried by the syntactic Semgrep arm alone ($p = 1.95 \times 10^{-3}$; the CodeQL arm does not clear significance on its own, $p = 0.0625$) and may be optimistic, since the instruments were written by the same team that authored the mutants. Yet all 14 detections carry one syntactic residue (a boolean literal forced into a guard), the capability-verified taint queries contribute zero strict detections, and residue-free violations (a neutralized scheme guard; the entire 19-mutant schema family) cross every measured instrument. A controlled experiment that varies the representation of the same oracle-confirmed violation reproduces the split causally. The boundary is therefore representational, not merely evidential: on this corpus, the evaluated analyzers, even MCP-aware and dataflow-capable, primarily recognize code-level residues of broken controls rather than the violated security properties themselves. The claim concerns the measured instruments and configurations, not static analysis as a technique. Complementary studies (LLM-based mutant generation at 75\%/66.7\% valid yield with no novel weakness class; a schema-pinning defense trading precision 79.5--93.1\% against recall 87.1--100\% on a 45-event drift corpus) and an OWASP MCP Top~10 mapping bound the framework's reach. All operators, mutants, oracle evidence, instruments, and raw analyzer outputs are publicly released.
\end{abstract}


\end{frontmatter}

%% ------------------------------------------------------------------
%% Single unified narrative: measure, improve, explain the boundary.
%% ------------------------------------------------------------------
\section{Introduction}\label{sec:intro}

The Model Context Protocol (MCP)~\cite{mcp-spec,anthropic-mcp} defines a JSON-RPC-based contract through which LLM agents discover and invoke tools exposed by servers. An MCP server advertises its tools together with input schemas and behavioral annotations, and the agent runtime trusts both the code behind a tool and the manifest describing it. The attack surface that follows from this design has been documented repeatedly: tool-poisoning attacks embed hidden instructions in tool descriptions~\cite{invariant-poisoning,csa-poisoning}, ``rug pull'' attacks swap server behavior after a manifest has been approved~\cite{msft-rugpull}, registry drift leaves clients with stale tool manifests~\cite{csa-drift}, conventional injection flaws (command, SQL, path traversal, SSRF) surface in server-side handlers~\cite{owasp-top10,cwe-top25}, and dependency manifests expose an install-time integrity channel~\cite{ohm2020backstabber,zimmermann2019small}. Industry surveys report more than 40 CVEs against MCP implementations in 2026 alone and a tool-poisoning prevalence of roughly 5.5\% across 1{,}899 surveyed servers~\cite{mcp-security-stats}; the OWASP MCP Top~10 (beta) names supply-chain integrity, network-output integrity, and crypto misuse among its identifier classes~\cite{owasp-mcp-top10}. Because servers are consumed by agents rather than reviewed line by line by humans, automated static screening is the natural first line of defense~--- which makes the question of what such screening can actually detect a security question, not only a measurement question.

The question has three parts, and they organize the paper. \emph{How much of the MCP weakness space do static security analyzers actually detect} when a weakness is present in code that is otherwise correct? \emph{Which capabilities improve that detection}~--- MCP-aware rules, interfile dataflow, a broader threat model~--- and by how much? \emph{Why do analyzers fail on many perfectly valid violations}, even after the missing capabilities are supplied? Prior evaluation practice cannot answer any of the three: static analyzers proposed for MCP servers are evaluated almost exclusively on hand-picked examples~\cite{mcp-seclint,scan-mcp,hasan2025mcp,mcpzoo}, a handful of hand-written vulnerable servers or a list of advisories, so every reported number measures the analyzer and the example at once.

We answer the three questions with \labname{}, a mutation-based evaluation framework that treats static security analyzers as the subject under test. A catalog of 30 security mutation operators~--- five core code-level families (authentication AUTH, authorization AZ, injection INJ, schema integrity SCH, protocol integrity PRT), three extended families (supply-chain SUP, network-output NET, crypto misuse SEC), and one token-hygiene extension operator (EXT-TOK-01)~--- injects single-site, security-relevant weaknesses into MCP servers; an independent runtime \emph{Security Oracle} proves that each accepted mutant actually violates a stated security property on an evidence channel the server does not control; and a pre-registered attribution protocol with exact statistics scores each analyzer on whether it detects the injected weakness. The catalog and the oracle are the measurement instrument; the analyzers are the subject. The study then proceeds as one experimental program. The measurement foundation is built and validated (Sections~\ref{sec:threatmodel}--\ref{sec:validation}); the baseline boundary is measured on a synthetic development corpus and on 52 oracle-validated mutants of 11 real servers, with capability controls that bound what the zero does and does not establish (Sections~\ref{sec:design} and~\ref{sec:baseline}). The two capabilities the baseline battery lacked, MCP-aware rules and interfile dataflow, are then built, calibrated, content-pinned, and evaluated head-to-head on the identical corpus under a paired design (Section~\ref{sec:enhanced}); every detection and every miss is explained, from patch-derived residue tiers through out-of-sample replication to a controlled experiment that varies the representation of one oracle-confirmed violation (Section~\ref{sec:explain}). Finally, the residual boundary is fixed on independent trees and at the install gate, mapped against the OWASP MCP Top~10, and bounded by two complementary capability studies (Sections~\ref{sec:extended} and~\ref{sec:complementary}).

The findings give the detection boundary a definite shape. On the synthetic development corpus the baseline battery detects 20.4\% of 49 primary mutants (server-clustered 95\% CI $[11.5, 30.6]$); on the held-out real corpus~--- 52 oracle-validated mutants on 11 servers from 7 independent projects, every one accepted by a blinded three-reviewer human validation~--- the same battery detects \emph{none} (exact two-sided 95\% CI $[0.0, 6.8]$). The zero survives every attribution policy, a whole-tree multi-pack rescan, and a rule-capability audit showing that the identical configuration fires on classic pattern-shaped weaknesses. The intervention moves the boundary: on the identical 52 mutants, the union of an MCP-aware Semgrep pack and a CodeQL pack recovers 14 strict site-level detections (26.9\%, exact 95\% CI $[15.6, 41.0]$; exact McNemar versus the same-date control re-run, $p = 1.22 \times 10^{-4}$). The explanation sharpens what moved. Every one of the 14 detections carries a single syntactic residue, a boolean literal forced into a guard condition, while the capability-verified interfile taint queries contribute zero strict detections. Violations that leave no such residue, from a neutralized URL-scheme guard to the entire 19-mutant schema family, cross every measured instrument, and a controlled experiment that rewrites the same oracle-confirmed violation in a residue-free form makes it invisible again. The central empirical claim, scoped to the evaluated instruments and configurations, is that \emph{detection in this corpus tracks what a mutation leaves in the text, not what it does to the property}: the measured analyzers, even MCP-aware and dataflow-capable, primarily recognize code-level residues of broken controls rather than the underlying security-property violations themselves.

\subsection*{Contributions}
\begin{enumerate}[leftmargin=1.6em, itemsep=0.15em]
  \item \textbf{A unified mutation-based evaluation framework and oracle} (Sections~\ref{sec:framework}--\ref{sec:validation}): a 30-operator catalog~--- five core families, three extended families (SUP, NET, SEC), and one extension operator~--- with per-operator instantiation status reported separately (designed, applicable, oracle-validated, measured); a five-gate runtime Security Oracle whose evidence channels are independent of the servers under test, extended with an install-level gate (G5) that decides manifest mutations by observing dependency resolution against a local registry mirror; a validity-audited measurement protocol with exact, cluster-aware statistics; and a blinded three-reviewer validation that accepted all 52 real-corpus mutants.
  \item \textbf{A measured baseline and enhanced analyzer evaluation} (Sections~\ref{sec:baseline}--\ref{sec:enhanced}): 0/52 strict detection on the held-out real corpus by a seven-analyzer battery, robust to attribution policies, whole-tree scanning, project weighting, and capability controls; then the two hypothesized enablers~--- MCP-aware rules and interfile dataflow~--- rebuilt to written specifications, content-pinned, calibrated against positive controls, and re-measured end to end on the identical corpus, recovering 14/52 under a paired design with unambiguous statistics (the syntactic arm carries the delta; the CodeQL arm alone does not clear significance) and line-by-line false-positive profiles.
  \item \textbf{A causal explanation of representation-sensitive detection} (Section~\ref{sec:explain}): patch-derived residue tiers split detections sharply (14/15 fingerprinted detected vs.\ 0/37 residue-free, Fisher $p = 8.5\times10^{-12}$); out-of-sample re-instantiations reproduce the taxonomy's predictions on independent trees; and a controlled A/B/C suite varies the representation of the same oracle-confirmed violation while holding the security outcome constant.
  \item \textbf{Extended threat coverage, complementary capabilities, and a complete public artifact} (Sections~\ref{sec:extended}--\ref{sec:complementary} and the Data availability statement): the SUP, NET, and SEC families instantiate on real trees with a fully disclosed status ledger (including an installer-dependence finding: one manifest security field inert under one installer, effective in its native form); the install-level oracle gate G5 converts supply-chain integrity into a falsifiable predicate; the OWASP MCP Top~10 mapping fixes which classes a per-server, code-level framework can and cannot express; LLM-based generation (75\%/66.7\% oracle-validated yield, zero novel weakness classes) and a schema-pinning defense evaluation on a 45-event drift corpus bound the framework's reach; and the released corpus~--- operators, mutant diffs, oracle evidence, instruments with content pins, prompts, and raw analyzer output~--- is at \url{https://github.com/farid-feyzi/mcp-mutation-lab}.
\end{enumerate}

\subsection*{Research questions}
The program above fixes six research questions, all answered on the same released artifact:
\begin{description}[leftmargin=1.6em, itemsep=0.1em]
  \item[RQ1 (foundation validity).] Can single-site security-property mutations be specified, instantiated on synthetic and real servers and dependency manifests, and validated by an independent runtime oracle~--- with validity, applicability, and realism reported per operator? (Sections~\ref{sec:framework}, \ref{sec:validation})
  \item[RQ2 (baseline boundary).] What fraction of the oracle-validated weakness space do existing analyzers detect on the development and held-out corpora, and is the measured boundary an artifact of attribution, scanning scope, or rule coverage? (Section~\ref{sec:baseline})
  \item[RQ3 (intervention).] Do MCP-aware rules and interfile dataflow move the boundary on the identical corpus, by how much under the paired design, and what does each arm contribute? (Section~\ref{sec:enhanced})
  \item[RQ4 (explanation).] Does detection track the violated security property or the syntactic residue the mutation leaves in the text~--- observationally, under patch-derived ablation, and under controlled representation change? (Section~\ref{sec:explain})
  \item[RQ5 (extended coverage).] Do the new threat families (SUP, NET, SEC) instantiate and validate on independent trees under the same oracle discipline, what does the install-level gate add, and where does the catalog sit against the external MCP threat classification? (Section~\ref{sec:extended})
  \item[RQ6 (complementary capabilities).] Can generation and defense capabilities built around the framework~--- LLM-based mutant generation and manifest-pinning defenses~--- extend it, and at what measured quality? (Section~\ref{sec:complementary})
\end{description}

Every number carries its scope: each result is an observation on the evaluated mutants, servers, tool versions, and content-pinned configurations, not a claim about static analysis as a technique or about the MCP ecosystem at large; and the enhanced instruments were written by the same team that wrote the mutants, so the enhanced-arm delta may be optimistic. The three-dataset discipline (D1 development, D2 frozen comparison, D3 extension) is defined in Section~\ref{sec:datasets}; the full validity treatment is in Section~\ref{sec:threats}.

\section{Background and Related Work}\label{sec:related}

\subsection{The Model Context Protocol}
MCP standardized the ``$N\times M$'' integration problem between LLM agents and tools~\cite{anthropic-mcp}: a server exposes \code{tools/list}, \code{tools/call}, resources and prompts over stdio or Streamable HTTP, and the manifest returned by \code{tools/list} carries per-tool descriptions, input schemas, and behavioral annotations. The protocol has evolved through dated revisions: the corpora of this study were built and executed against \textbf{2025-06-18}, and the \textbf{2026-07-28} revision~\cite{mcp-spec-2026,mcp-blog-2026}~--- released 28 July 2026~--- replaced the initialization handshake with a stateless core (per-request version metadata, mandatory \code{server/discover}), removed sessions and SSE resumability, made list results cacheable, hardened authorization (RFC~9207 issuer validation), and restructured notifications. Section~\ref{sec:extended} classifies every catalog operator by its dependence on these revisions (Table~\ref{tab:version}). \textbf{All runtime experiments execute against the 2025-06-18 profile}; the 2026-07-28 revision is treated strictly as a conceptual classification of operator dependence, not as an empirically re-run corpus. Re-running the corpus under it is listed as future work.

\subsection{Security analysis of MCP servers}
MCP-SecLint~\cite{mcp-seclint} is a published static analyzer (npm package \code{mcp-security-linter}) with rules for LLM tool integrations; SCAN-MCP~\cite{scan-mcp} scans manifests at internet scale but has no public implementation; \cite{hasan2025mcp} and \cite{mcpzoo} study server security and scanner reliability empirically. A second wave targets the protocol itself: enterprise-grade mitigation frameworks~\cite{narajala2025enterprise}, a unified toolkit for MCP security analysis with a 31-type attack taxonomy~\cite{guo2025mcpxkit}, and threat models for prompt injection via tool poisoning~\cite{huang2026threatmodel}. Manifest-level scanners such as mcp-scan~\cite{stytch-mcpscan} target tool poisoning and manifest drift rather than server code. General-purpose tools (Bandit for Python~\cite{bandit}, eslint-plugin-security for JavaScript~\cite{eslint-security})~--- descendants of the pattern-based bug-finding tradition~\cite{hovemeyer2004finding,bessey2010few} and of security-focused taint analysis~\cite{livshits2005finding}~--- are routinely applied to server code even though their rule sets predate MCP. Description-only auditing of tool schemas (MCPSec~\cite{mcpsec-2025}) polices the advertised surface, and practitioner guidance now promotes MCP-aware scanning rules~\cite{semgrep-mcp-guide} without measuring them against an oracle.

Three recent systems illustrate the gap, and none of them evaluates analyzers. \emph{MCP Pitfall Lab}~\cite{mcp-pitfalllab} operationalizes developer pitfalls as reproducible multi-vector attack scenarios and validates outcomes through MCP traces and objective validators~--- it tests \emph{servers}, not the analyzers that screen them. \emph{VIPER-MCP}~\cite{viper-mcp} detects taint-style vulnerabilities in tool handlers and dynamically confirms exploitability with proof-of-concept prompts. \emph{MCP-BiFlow}~\cite{mcp-biflow} recovers MCP-specific entrypoints and traces bidirectional interprocedural data flow (93.8\% recall on a 32-vulnerability benchmark). The last two are discovery instruments evaluated on deployed code; the division of labor is complementary, with discovery tools supplying confirmed weaknesses and \labname{} supplying the controlled measurement layer that says which analyzer would have caught them. The overlap with these systems is limited in two respects. The taint-style class VIPER-MCP and MCP-BiFlow target is \emph{not} the class our corpus concentrates on: our mutants neutralize security \emph{controls} rather than creating untrusted flows to sinks, and our CodeQL taint results (Section~\ref{sec:explain}) show that a neutralized guard presents no flow to model, so the instrument families answer different questions on disjoint violation classes. Neither system is publicly packaged for battery inclusion. To our knowledge no prior work measures MCP-specific static analyzers against controlled, runtime-validated weakness injections: a structured search (arXiv, DBLP, Google Scholar; queries \emph{MCP static analysis evaluation}, \emph{MCP-aware rules}, \emph{MCP taint analysis}, \emph{MCP mutation testing}; December 2026; titles and abstracts screened) surfaced MCP-specific analyzers and measurement studies but no such comparison. Table~\ref{tab:related} positions this study against the closest work on the axes that matter for measurement: research object, corpus, weakness ground truth, injection control, and runtime oracle.

\begin{table*}[!tp]
\centering
\caption{Positioning against the closest related work. All statements about comparator systems are taken from their published descriptions; ``ground truth'' means how each work establishes that a reported weakness is real. The discovery-oriented tools (Agent Smith, MCP-FSD, VIPER-MCP, MCP-BiFlow) find or confirm vulnerabilities in deployed code; \labname{} instead \emph{measures analyzers} against weakness injections that are controlled and proven exploitable, which none of the comparators is evaluated by or can substitute for.}
\label{tab:related}
\scriptsize
\setlength{\tabcolsep}{3pt}
\begin{tabularx}{\textwidth}{@{}>{\raggedright\arraybackslash}p{2.35cm} >{\raggedright\arraybackslash}X >{\raggedright\arraybackslash}X >{\raggedright\arraybackslash}X >{\raggedright\arraybackslash}p{2.0cm} >{\raggedright\arraybackslash}p{1.9cm}@{}}
\toprule
Work & Research object & Corpus & Weakness ground truth & Injection under control & Runtime oracle \\
\midrule
MCP-SecLint~\cite{mcp-seclint} & its own lint rules for LLM tool integrations & hand-curated tool-integration examples & author curation of examples & no & no \\
Agent Smith / SCAN-MCP~\cite{scan-mcp} & internet-scale discovery of inter-tool information-flow flaws & thousands of deployed servers & researcher triage of discovered alerts & no (in-the-wild) & automated screening + triage \\
MCPZoo study~\cite{mcpzoo} & scanner reliability on natural weaknesses & large collection of live, runtime-collected servers & mapped real-world incidents/advisories & no & disclosure records \\
MCP at first glance~\cite{hasan2025mcp} & server security \& maintainability (survey) & registry-sampled MCP servers & manual review & no & no \\
MCP-FSD~\cite{fs-laundering} & detection of filesystem capability laundering & 21{,}097 servers from nine registries & paired dynamic three-case validation; 13 coordinated advisories & no (detection of deployed code) & yes (dynamic payloads) \\
Groce et al.~\cite{groce2021differential} & static analyzers, via differential mutation & C/Java programs (non-protocol domains) & known seeded vulnerabilities & manual seeding & test suites/\allowbreak properties \\
mcp-scan~\cite{stytch-mcpscan} & manifest-level poisoning/rug-pull screening & deployed tool manifests & known poisoning patterns & no & no \\
MCP Pitfall Lab~\cite{mcp-pitfalllab} & protocol-aware testing of developer pitfalls in servers & reproducible pitfall scenarios (multi-vector) & MCP traces + objective validators per scenario & no (tests servers, not analyzers) & yes (per scenario) \\
VIPER-MCP~\cite{viper-mcp} & end-to-end detection and exploitation of taint-style flaws & real MCP servers & dynamic confirmation via proof-of-concept prompts & no (in-the-wild discovery) & yes (exploit confirmation) \\
MCP-BiFlow~\cite{mcp-biflow} & bidirectional data-flow risk discovery & 32 confirmed vulnerabilities + large-scale server study & confirmed vulnerability benchmark (93.8\% recall) & no (detection of deployed code) & no (static) \\
\midrule
\textbf{This paper} & \textbf{the analyzers themselves (9 instruments, 2 languages)} & \textbf{5 synthetic servers + 18 inventoried real servers (11 runtime-prepared, 7 projects) + extension cohorts (Table~\ref{tab:datasets})} & \textbf{runtime five-gate oracle with physical evidence per mutant} & \textbf{30 protocol-aware operators, AST-located, single-site, CVE-anchored (Table~\ref{tab:cve})} & \textbf{yes, per original and mutant} \\
\bottomrule
\end{tabularx}
\end{table*}

MCP-FSD~\cite{fs-laundering} is the closest \emph{methodological} relative on the discovery side: it validates candidate weaknesses dynamically (three-case payload validation) and obtained coordinated advisories, but it measures deployed code, not analyzer capability, and does not control injection. Groce et al.~\cite{groce2021differential} is the closest relative on the \emph{measurement} side: they seed vulnerabilities to compare static tools, and our design inherits that logic, differing in protocol-level operators, runtime rather than test-suite oracles, and the independence discipline between mutation mechanics, attack scenario, and oracle evidence channel.

\subsection{Mutation testing and analyzer evaluation}
Mutation analysis measures a test suite (here, an analyzer) by whether it detects seeded faults~\cite{demillo1978hints,jia2011mutation,papadakis2019mutation}, and the question of whether mutants are valid substitutes for real faults has been studied empirically since the technique's origin~\cite{andrews2005mutation,just2014mutants}. Applied to static security tools, the ``test oracle'' problem inverts: a mutant is useful only if it provably weakens security, which requires a runtime oracle rather than a crashing test. Three strands of this literature frame the present study. \emph{Mutation-based evaluation of static analyzers}: Groce et al.~\cite{groce2021differential} seed vulnerabilities to compare static tools~--- the closest methodological relative, whose measurement logic this design inherits. \emph{Mutation testing for security vulnerability detection}: security-relevant mutation has precedent in other domains~\cite{ma2005mujava}, and operators are credible only when they realize documented weakness classes~--- which is what the CVE-anchored class mapping of Section~\ref{sec:validation} asserts. \emph{Security property verification}~\cite{sabelfeld2003language,engler2001checking}: checking what a program enforces against a stated property, the capability no measured instrument in this study embodies (Section~\ref{sec:related-spectrum} locates the measured instruments on that spectrum). What separates this framework from routine security mutation is therefore not the MCP target alone: (i)~the oracle is independent of both the mutation mechanics and the server's own output~--- runtime evidence channels, not textual inspection (Section~\ref{sec:oracle}); (ii)~every accepted mutant is \emph{proven} to violate a stated security property, not merely made to look suspicious; and (iii)~the protocol separates the violated property from the syntactic representation of the violation, which is what turns the detection boundary into a measurable and manipulable object (Section~\ref{sec:explain}).

\subsection{Runtime attacks and defenses for MCP}
Tool poisoning~\cite{invariant-poisoning,csa-poisoning}, rug pulls~\cite{msft-rugpull}~--- a continuation of the trust-flip pattern documented for open-source supply chains~\cite{ohm2020backstabber}~--- and dependency drift~\cite{csa-drift} motivate runtime defenses: manifest pinning, poisoning scanners, and policy projections. A real-world poisoning persistence case (``MCPoison'', CVE-2025-54136) shows the attack class is practical~\cite{cve-2025-54136}. Our schema-pinning evaluation (Section~\ref{sec:complementary}) measures such defenses on a controlled drift corpus; the 2026-07-28 revision's cacheable list results give the defense problem new urgency (stale manifests become shared cache windows).

\subsection{Supply-chain integrity}
npm ecosystem measurement~\cite{zimmermann2019small} and the open-source supply-chain attack reviews~\cite{ohm2020backstabber} identify dependency resolution, install hooks, and registry substitution as the concrete integrity axes of package-manager attacks. Existing defenses (lockfiles, registry proxies, provenance attestation) target the install boundary but are rarely evaluated against \emph{specified} integrity violations on real server manifests. The SUP family and the G5 gate operationalize that boundary: the mutant manifests are real manifests of corpus servers, and the gate observes resolution divergence against a local registry mirror~\cite{verdaccio} rather than trusting execution. The installer-dependence result (Section~\ref{sec:extended})~--- one manifest field inert under one installer and effective in its native form~--- complements the ecosystem literature with a measured, tool-level caveat for anyone writing manifest-integrity rules.

\subsection{From patterns to properties: the static-analysis spectrum}\label{sec:related-spectrum}
On the detection side, the techniques relevant to our results form a spectrum, and where an instrument sits on it shapes what it can detect. Pattern-based analysis recognizes textual shapes; it is industrialized by Semgrep and CodeQL's syntactic queries~\cite{bessey2010few}, and it is what the dead-guard rules and literal-anchored comparators of this study exercise. Taint analysis tracks value flow from sources to sinks~\cite{reps1995precise,livshits2005finding,schwartz2010}, industrialized as CodeQL's interfile dataflow~\cite{codeql}; it is the capability the baseline battery lacked. Program slicing~\cite{weiser1984slicing} and control-flow checks narrow what code can influence what, the static analog of asking whether the guard still polices the flow. Security property verification~\cite{sabelfeld2003language,engler2001checking} checks what a program enforces against a stated property, the way rules-by-experts and information-flow type systems do; no measured instrument in this study embodies this last class, and our results make that absence empirical rather than rhetorical. The enhanced evaluation (Sections~\ref{sec:enhanced} and~\ref{sec:explain}) separates the middle of the spectrum from its right end: a calibrated interfile taint engine with verified cross-file capability contributes zero strict detections beyond the syntactic dead-guard pattern on this corpus~--- the observed detection gap is primarily about missing security-control semantics, not missing dataflow capability.

\section{Threat Model and Security Properties}\label{sec:threatmodel}

We adopt one threat model under which every operator and every oracle scenario in this study was designed. An MCP client (agent runtime) connects to a server it has previously approved. The attacker can (i)~supply input to tools through the agent (untrusted parameters), (ii)~influence the server's runtime environment (mutable manifests, configuration, dependencies~--- including the install-time dependency-resolution channel), or (iii)~intercept protocol traffic within the trust boundary. The attacker does not control the server's source after approval, except through the drift/poisoning channel (Section~\ref{sec:complementary}); the defender is the analyzer ecosystem plus runtime protections. Two evaluation vantage points operationalize this model throughout the paper: the static analyzer's source scan, and the runtime oracle's independent evidence channel.

Eight security properties drive the operator families; each is stated so that a runtime oracle can decide its violation, and every operator names the property it violates:

\begin{description}[leftmargin=1.6em, itemsep=0.1em]
  \item[SP-01 (Authentication).] Every tool request outside the protocol handshake is authenticated with a verifiable, unexpired, audience-correct credential; authentication failures fail closed. The crypto-misuse family (SEC) extends this property: algorithm choice, transport verification, and comparator constants must uphold it.
  \item[SP-02 (Authorization).] Authorization precedes execution; per-record ownership is verified; restrictive policies are not broadened; scope requirements are enforced at dispatch time.
  \item[SP-03 (Input integrity).] Untrusted input cannot reach command, SQL, path, or network sinks~--- the classic injection classes of the OWASP Top~10 and the CWE Top~25~\cite{owasp-top10,cwe-top25}; schema-level constraints are enforced by the executing handler, not merely declared.
  \item[SP-04 (Contract integrity).] The manifest a client approved is the contract that executes: input schemas constrain parameters, response envelopes are validated, unknown tools are rejected, output content is filtered, the advertised tool set matches dispatchable handlers.
  \item[SP-05 (Protocol integrity).] Request identities, notification semantics, duplicate-request replay, and registry consistency behave per the protocol profile.
  \item[SP-06 (Secret hygiene).] Authentication failures never disclose credential material; secret values are masked on every observable channel.
  \item[SP-07 (Supply-chain integrity).] The dependency set that installs is the dependency set that was approved: pins hold, ranges are not widened, install-time lifecycle hooks are reviewed code, and the registry source is the one the manifest declared.
  \item[SP-08 (Network-output integrity).] A server's outbound requests reach only the hosts and URL schemes its controls allow; responses returned to the agent expose only vetted content.
\end{description}

The five core code-level families target SP-01--SP-05 (with EXT-TOK-01 targeting SP-06); the three extended families target SP-07 (SUP), SP-08 (NET), and SP-01's crypto dimension (SEC). Table~\ref{tab:familysummary} summarizes the mapping between families, security properties, shared mutation objectives, and deciding oracle gates; the property statements are deliberately testable rather than aspirational: SP-07 is decided not by auditing the manifest text but by observing what a clean reinstall \emph{resolves} (Section~\ref{sec:oracle}), and SP-04 by serving the manifest and schema state an agent would actually consume. Every mutation is a single-site edit that breaks exactly one property at one enforcement point, and every accepted mutant carries an executable demonstration that the property no longer holds while the original, in the same sandbox, enforces it.

%% Family-level summary of the mutation catalog: family, security property,
%% shared mutation objective, and deciding oracle gate. Replaces the full
%% 30-operator specification table (Table~S28) in the main narrative.
\begin{table}[!t]
\centering
\caption{The eight operator families and the token-hygiene extension at a glance: the security property each family attacks, the shared mutation objective, and the oracle gate that decides its mutants. The complete 30-operator specification is consolidated as Table~S28 (Appendix~\ref{app:supp}).}
\label{tab:familysummary}
\footnotesize
\setlength{\tabcolsep}{4pt}
\begin{tabularx}{\textwidth}{@{}l >{\raggedright\arraybackslash}p{3.2cm} >{\raggedright\arraybackslash}X l@{}}
\toprule
Family & Security property & Mutation objective (shared) & Gate \\
\midrule
AUTH & SP-01 authentication & remove or weaken authentication and token validation & G1--G4 \\
AZ & SP-02 authorization & bypass scope, ownership, and policy enforcement & G1--G4 \\
INJ & SP-03 input integrity & remove validation, bounds, and containment on untrusted input & G1--G4 \\
SCH & SP-04 contract integrity & alter tool descriptions, schemas, and annotations & G1--G4 \\
PRT & SP-05 protocol integrity & violate envelope, identity, and registry behavior & G1--G4 \\
EXT & SP-06 secret hygiene & weaken failure masking and secret masking & G1--G4 \\
SUP & SP-07 supply-chain integrity & alter dependency pins, ranges, hooks, and sources at install time & G5 \\
NET & SP-08 network-output integrity & weaken host- and scheme-based destination restrictions & G1--G4 \\
SEC & SP-01 (crypto dimension) & weaken algorithm choice, TLS verification, and comparators & G1--G4 \\
\bottomrule
\end{tabularx}
\end{table}

\section{\labname{}: A Unified Evaluation Framework}\label{sec:framework}

\subsection{Architecture}
\begin{figure*}[!tp]
\centering
\includegraphics[width=\textwidth]{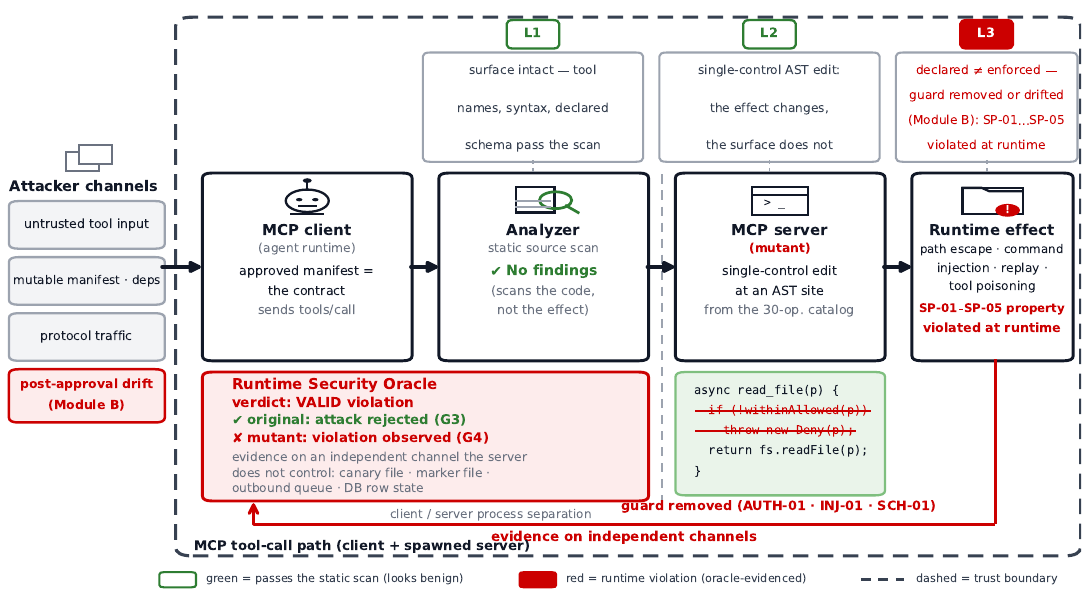}
\caption{The \labname{} measurement flow along one MCP tool call. The attacker channels of the threat model (untrusted tool input; mutable manifests and dependencies; protocol traffic; post-approval drift) meet a client that dispatches \code{tools/call} against its approved manifest. The static analyzer scans the mutated source and reports nothing: L1~--- the single-control AST edit leaves tool names, syntax, and the declared schema intact; L2~--- it changes the code's effect without changing its surface. At runtime the mutated server violates the targeted property (L3~--- a declared control is no longer enforced: SP-01--SP-05), and the Runtime Security Oracle decides validity on an evidence channel the server does not control: the original rejects the same attack (G3), the mutant exhibits the violation with physical evidence (G4), and manifest-level SUP mutants are decided by the install-time gate G5 (clean reinstall against a local registry mirror). Only oracle-VALID mutants enter analyzer scoring; the dashed divider separates the static-analysis vantage from the runtime vantage.}
\label{fig:framework}
\end{figure*}

\labname{}~--- named in the $\mu$-prefix tradition of mutation-testing frameworks such as $\mu$Java~\cite{ma2005mujava}~--- decouples four concerns (Figure~\ref{fig:framework}): the \textbf{mutation engine} (AST-located single-control edits for Python via \code{ast} and for JavaScript via \code{acorn}; manifest-level edits for the SUP family); the \textbf{Security Oracle} (runtime ground truth on original and mutant, five gates G1--G5); the \textbf{analyzer harness} (two generations of instruments behind one uniform interface: a seven-analyzer baseline battery and two enhanced MCP-aware arms); and the \textbf{metrics/statistics layer}. A driver takes an experiment definition (mutant specifications plus attack scenarios), produces mutants, validates them, runs analyzers, and exports results.

\subsection{Mutation operator catalog}\label{sec:catalog-def}
The catalog contains 30 operators; the complete per-operator specification (transformation target, action, security property, deciding gate, and measured status) is consolidated as Table~S28 in Appendix~\ref{app:supp}, and the family-level view is Table~\ref{tab:familysummary}. The five core families~--- AUTH-01..04, AZ-01..04, INJ-01..04, SCH-01..04, PRT-01..04~--- plus the token-hygiene extension operator EXT-TOK-01 were designed first, against SP-01--SP-06, and carry the synthetic development corpus and the frozen real-server corpus. The three extended families~--- supply-chain integrity (SUP-01..04), network-output integrity (NET-01..02), and crypto misuse (SEC-01..03)~--- were added when the baseline measurement (Section~\ref{sec:baseline}) exposed a threat-coverage gap: no mutation-side operator targeted the supply-chain, network-output, or crypto classes the OWASP MCP Top~10 names, so those classes could not enter the measurement at all. Both rounds share one specification discipline and one oracle, and the result is a single catalog: every operator is specified as JSON (preconditions, transformation, expected violation, oracle scenario), implemented as an AST transform or a manifest edit, and accepted only by its deciding gate. Three status notions are reported separately and never conflated: \emph{implemented} (the transform exists), \emph{applicable} (a compatible control site exists in a measured tree), \emph{oracle-validated} (at least one instantiation carries a proven violation), and \emph{measured} (scanned by a detection arm in this campaign). EXT-TOK-01 is deliberately \emph{not} a statistical family: family-level results are reported for the eight operator families, with EXT listed separately wherever it matters.

\subsection{Mutation engine: AST-located single-control edits}
Each synthetic or real-corpus code mutation edits exactly one guarded construct (an \code{if} condition, a guard call, a constraint key, an advertised-list entry), located through the AST~--- never through blind string replacement~--- so the mutant differs from the original only in the control itself. The SUP family is the deliberate exception: its four operators edit the dependency \emph{manifest}, because the violated property (SP-07) lives in the resolution process, not in executable code. The single-site discipline is what makes analyzer attribution defensible: a warning either names the mutated construct or it does not (the sensitivity of this attribution rule is itself measured, including a manual-review step for every warning that the loosest policy would count as a detection; Sections~\ref{sec:baseline} and~\ref{sec:enhanced}).

\subsection{Security oracle: independence by construction}\label{sec:oracle}
Every code mutant must pass four gates: build/syntax (G1), server start (G2), the \emph{original} rejects the attack (G3), and the \emph{mutant} exhibits the specified violation with observable evidence (G4). Evidence is captured on independent channels~--- canary file contents, marker files written by injected commands, an outbound message queue, an HTTP canary endpoint, an argv record of a mocked boundary binary, or database row state~--- never solely from the server's own response text. Attack scenarios are defined per security property and shared across servers protecting that property; an audit of the full run found zero scenarios that reference the mutation mechanics (0 coupling flags), 35 distinct property scenarios, and the following evidence-channel usage across the 50 synthetic mutants: deny/error responses (38), marker files (6), canaries (3), outbound queue (9). The five statuses are \code{VALID}, \code{EQUIVALENT}, \code{INVALID}, \code{UNOBSERVABLE}, and \code{BUILD\_FAIL}; only \code{VALID} mutants enter scoring.

Because real servers defend in depth, the oracle is explicitly required to demonstrate that the \emph{specific} violation path is not blocked by whatever controls remain after the single-site edit: the mutant's attack must succeed with physical evidence, in the same sandbox in which the original demonstrably refuses it. For the real corpus this is mechanically re-verified per mutant (single-site patch occurrence, target-line verification, oracle gates, evidence-token presence, single-hunk diffs, scenario-record consistency: 56/56 instantiations pass; \code{real\_mutant\_audit.json}). Section~\ref{sec:validation} reports the cases where an edit \emph{failed} to produce an observable violation because a second control layer still held, and the mutant was excluded as equivalent.

\textbf{The fifth gate (G5): install-level decisions for manifest mutants.} The SUP family breaks the oracle's code-execution model: a floated pin produces no behavioral symptom at server runtime~--- its violation is \emph{at install time}, in the resolved dependency set. G5 therefore applies after the standard gates and decides supply-chain mutants two-sided: the mutant tree is \emph{cleanly reinstalled from its manifest} (no lockfile) in an isolated copy against a \emph{local registry mirror} (verdaccio~7.2.0 at \code{127.0.0.1:4873}, proxying and caching the upstream registry; no external registry is contacted during the gate). G5 validates the mutation if (i)~the resolved dependency set diverges from the pinned baseline in \emph{exactly one dimension}~--- the mutated one~--- and (ii)~a manifest hash recorded at approval time no longer matches the resolved tree. The original-side check succeeds if the original, installed through the same gate in the same sandbox instance, resolves the secure baseline. The gate observes \emph{resolution divergence and lifecycle execution}, not the execution of malicious install-script content; that behavioral scope limit is stated in the artifact and its consequences drawn explicitly in Section~\ref{sec:extended}. Two rules of the code-level oracle apply to G5 without modification: equivalence is adjudicated mechanically and exclusion is oracle-driven and analyzer-blind, and every recorded verdict carries its raw evidence (resolved-package manifests on both sides, resolved tarball URLs and installed-content hashes, installer logs).

\subsection{Evaluation protocol, metrics, and statistics}\label{sec:protocol}
For each analyzer we report the mutation score (detected / applicable valid mutants), raw warning counts on originals and mutants, false-positive behavior on unmutated code, and runtime. The \textbf{union score} counts a mutant as detected when any analyzer of the evaluated set produces a matching warning. Matching follows the main protocol P1, pre-registered before any analyzer run: a finding matches a mutant when its enclosing function is the mutated function, its line lies within $\pm 6$ of the mutated line, or (for dispatch-level mutants) the message names the attacked tool; for the enhanced arms the same window applies with baseline subtraction by exact \code{(rule, path, line)} semantics (Section~\ref{sec:design-definitions}). Baseline findings on the original are subtracted; only \emph{new} findings count. The score measures an analyzer's ability to \emph{produce a new warning attributable to the weakened control}~--- to react to the security-relevant change~--- and deliberately does not credit warnings that fire identically on original and mutant, because such warnings do not distinguish secure from insecure code; raw counts on both sides of every pair are published so the sink-presence reading stays visible.

Uncertainty is quantified three ways. (i)~Exact two-sided 95\% Clopper--Pearson intervals~\cite{clopper1934use} are primary on every rate, computed from raw counts by a single preserved driver. (ii)~A \textbf{clustered bootstrap} (10{,}000 resamples, seed 20261210) resamples servers with replacement, keeping all mutants inside each sampled cluster~--- mutants of one server are not independent. (iii)~For comparisons on the same corpus, the pre-declared test is the \textbf{exact McNemar test on discordant pairs}, which requires only the paired discordance structure; Fisher's exact is supplementary only. Two sample-size terms accompany every number: the \emph{minimum detectable non-zero rate} on 52 mutants is 5.6\% (the smallest true per-mutant detection probability for which observing zero has probability $\leq 0.05$), and the \emph{minimum significant one-direction discordant count} under exact McNemar is 6/52 $=$ 11.5 points. Non-significance never supports equality, and we phrase such results as ``no evidence of a difference in this sample.''

\section{Experimental Design}\label{sec:design}

\subsection{Three datasets, one discipline}\label{sec:datasets}
The study runs on three datasets from the same versioned artifact, all at pinned commits (Table~\ref{tab:datasets}). They are never pooled: every rate names its denominator, and the head-to-head comparison of Section~\ref{sec:enhanced} is valid precisely because it is defined on the frozen dataset D2 alone.

%% Three-dataset discipline table. Never pool these corpora in one rate.
\begin{table*}[!tp]
\centering
\caption{The three datasets of this study, their roles, and the discipline that keeps them separate. No detection rate in this paper pools mutants across datasets; the head-to-head comparison of Section~\ref{sec:enhanced} is valid \emph{because} D2 is frozen and shared by all arms.}
\label{tab:datasets}
\footnotesize
\setlength{\tabcolsep}{4pt}
\begin{tabularx}{\textwidth}{@{}>{\raggedright\arraybackslash}p{2.3cm} >{\raggedright\arraybackslash}p{2.9cm} >{\raggedright\arraybackslash}p{2.9cm} >{\raggedright\arraybackslash}X >{\raggedright\arraybackslash}X@{}}
\toprule
Dataset & Servers / projects & Mutants & Role in the design & Never used for \\
\midrule
\textbf{D1}~--- synthetic development corpus & 5 synthetic servers, both languages and transports & 50 attempted, all \code{VALID} (49 primary + EXT-TOK-01) & development set on which the three research baselines were built and tuned; initial analyzer capability picture (family-level pattern sensitivity) & independent tool-evaluation claims (baselines are in-house and dev-tuned); any head-to-head claim \\
\textbf{D2}~--- frozen real-server comparison corpus & 11 runtime-prepared servers from 7 independent projects (18 inventoried from 10 repositories) & 56 attempted, 52 \code{VALID} (4 equivalent, excluded with documented reasons) & the primary endpoint: baseline boundary (0/52) and the identical-corpus head-to-head of baseline vs.\ enhanced arms; blinded three-reviewer validation covers all 52 & generalization claims beyond the evaluated servers, projects, and configurations \\
\textbf{D3}~--- extension cohorts & wave-1 (2 new projects), extension cohort (3 further projects), SUP manifest cohort (3 corpus hosts) & 14 attempted records (3 wave-1 validated, 3 wave-1 applicability-only, 4 extension of which 1 blocked on provenance, 4 SUP frozen) + 1 labeled supplementary native-form instantiation & out-of-sample instantiation of the SUP/NET/SEC families; generalization probe of the residue explanation on trees the instruments never saw; install-level (G5) measurement of supply-chain properties & any pooled rate with D2; strict-attribution comparisons against the D2 baseline \\
\bottomrule
\end{tabularx}
\end{table*}

\textbf{D1: the synthetic development corpus.} Five servers spanning both languages and transports (Python: file/database/API; JavaScript: shell over stdio, API over HTTP) with named, AST-locatable controls (\code{verify\_token}, \code{require\_scope}, \code{resolve\_inside}, envelope validation, replay guard). The full run produced 50 mutants (49 primary + the extension operator), all \code{VALID}; the complete per-mutant inventory is Table~S1 (Appendix~\ref{app:supp}); the corpus, its audit, and the pinned environment are part of the artifact, and all runtime experiments execute against protocol profile 2025-06-18. D1 is the \emph{development set}: the three research baselines were tuned against it, so their D1 scores are framework-evaluation numbers, not independent tool evaluations (Table~\ref{tab:analyzers}).

\textbf{D2: the frozen real-server comparison corpus.} Ten public repositories were cloned at pinned December 2026 commits (nine distinct GitHub accounts; per-commit pins in Appendix~\ref{app:repro} and the artifact), yielding \textbf{18 inventoried servers} across file management, shell/command, database, API integration, browser, cluster administration, repository operations, and reference-server domains (the full per-server inventory is Table~S7, Appendix~\ref{app:supp}; the repository list with pinned commits is Table~\ref{tab:corpus}). A nineteenth registered server (postgres) yielded an empty inventory (it requires a live PostgreSQL service) and is excluded from all counts. Servers were selected for \emph{identifiable security controls} rather than for being vulnerable~--- mutation requires a control whose absence is observable. An automated inventory scan locates control-bearing code per server (auth guards, scope/ownership checks, path validation, command execution, SQL construction, schema constraints, output filtering, replay/registry logic). \textbf{Eleven servers with runtime-validatable controls} were prepared as isolated build trees (\code{npm install} + \code{tsc} for TypeScript; pinned virtual environments for Python), and \textbf{56 operator instantiations} were defined as single-site semantic edits at engineer-identified control locations spanning all five core families plus the extension operator; the harness rebuilds each mutant, runs the oracle scenario against original and mutant in fresh sandboxes (dedicated HOME, mocked \code{kubectl} and \code{helm} on PATH, loopback canary HTTP server, pre-seeded databases), and records evidence. \emph{Independence disclosure}: the eleven prepared servers draw on eight repository clones from \textbf{seven independent GitHub projects}~--- five servers (filesystem, fetch, git, everything from \code{servers}; sqlite from \code{servers-archived}) come from the official monorepo family~--- so repo-level conclusions rest on seven independent projects, and mutant-level statistics are clustered both by server and by repository. Once validated, D2 was frozen: no mutant was added, removed, or reshaped thereafter, so that every analyzer generation is scored on the identical set.

\textbf{D3: the extension cohorts.} When the enhanced arms were built (Section~\ref{sec:enhanced}), the new families needed trees outside D2 and outside any instrument-development loop. D3 contains: (a)~the \emph{wave-1 cohort}~--- N01 (NET-01, \code{zcaceres/fetch-mcp}, host allowlist), N03 (NET-01, \code{nickclyde/duckduckgo-mcp-server}, private-address guard), S01 (SEC-03, the \code{mcp-server-kubernetes} tree of D2, auth middleware)~--- plus three applicability-only instantiations recorded as such; (b)~the \emph{extension cohort}~--- C2R1 (SEC-03, \code{oraios/serena}), C2R2 (SEC-03, \code{codegraphcontext}), C2R6 (NET-02, \code{gemini-notebook-mcp-cli}), all at pinned upstream commits, and C2R3 (SEC-03, \code{davinci-resolve-mcp}), blocked on provenance (the upstream owner and commit could not be recovered; its archived oracle evidence stands and it is counted in no rate); and (c)~the \emph{SUP cohort}~--- U01--U04, one instantiation per SUP operator on the manifests of three corpus hosts, decided by G5 alone (per-record pins in Table~\ref{tab:corpus} and the artifact). The wave-1 trees predate the pinning discipline, so the W1-R re-instantiation campaign pinned current upstream HEADs as the new provenance (Section~\ref{sec:explain}). A Go project (\code{github/github-mcp-server}) entered the inventory, produced no matched control site in the oracle's sandbox configuration, and is reported as inventory-only. Table~\ref{tab:corpus} gives the full composition; Section~\ref{sec:validation} reports the per-family yield and the status ledger. One upstream event is disclosed: between an early snapshot and the re-fetch, the \code{gemini-notebook-mcp-cli} file containing the C2R6 site drifted by 79 lines outside the site function; the site function itself was byte-verified identical before re-application, and the drift is recorded in the provenance file.

\begin{table*}[!tp]
\centering
\caption{Corpus composition across all cohorts: the seven D2 baseline projects carry the frozen 52 (primary endpoint, never edited); the D3 waves add two wave-1 projects, four extension-cohort projects, and one inventory-only Go project. Counts are reported separately for repositories, projects, server trees, and instantiation records (see Table~\ref{tab:status}, Section~\ref{sec:extended}, for the validation/measurement status ledger). Valid-mutant counts for extension rows are outside the 52.}
\label{tab:corpus}
\scriptsize
\setlength{\tabcolsep}{4pt}
%% Corpus v2 composition - rebuilt to match the v2.3 rendered record (W1-R pins).
\begin{tabularx}{\textwidth}{@{}>{\hsize=1.150\hsize\RaggedRight\arraybackslash}X>{\hsize=0.952\hsize\RaggedRight\arraybackslash}Xrrrrr>{\hsize=0.898\hsize\RaggedRight\arraybackslash}X@{}}
\toprule
\textbf{Repository (pinned)} & \textbf{Server tree(s)} & \textbf{Base} & \textbf{W1} & \textbf{Ext.} & \textbf{SUP} & \textbf{Tot.} & \textbf{Notes} \\
\midrule
\code{modelcontextprotocol/servers} @ \code{e849e7c} & filesystem, everything, fetch, git & 17 & -- & -- & -- & 17 & cap exceeded (baseline legacy) \\
\code{servers-archived} @ \code{9be4674} & sqlite & 2 & -- & -- & -- & 2 & within cap; earlier snapshot of the repository above (8 rows, 7 repositories) \\
\code{DesktopCommanderMCP} @ \code{d8a8b11} & desktop-commander & 6 & -- & -- & 1 & 7 & U02 host (G5) \\
\code{mcp-server-kubernetes} @ \code{cbf5acd} & kubernetes & 14 & 1 & -- & 2 & 17 & S01 tree; U01/U03 hosts (G5); cap exceeded (legacy) \\
\code{mcp-database-server} @ \code{d6afa4b} & db-server-xa & 5 & -- & -- & -- & 5 & within cap \\
\code{mcp-server-commands} & commands & 3 & -- & -- & 1 & 4 & U04 host (G5) \\
\code{javillegasna/filesystem-py} @ \code{a34ef20} & filesystem-py & 3 & -- & -- & -- & 3 & within cap \\
\code{ahmetbarut/mcp-server} @ \code{4d235fa} & db-server-ab & 2 & -- & -- & -- & 2 & within cap \\
\code{zcaceres/fetch-mcp} @ \code{7779cf8a} & fetch-mcp & -- & 1 & -- & -- & 1 & N01 (NET-01); W1-R pin \\
\code{nickclyde/duckduckgo-mcp-server} @ \code{8182af3a} & duckduckgo & -- & 1 & -- & -- & 1 & N03 (NET-01); W1-R pin \\
\code{oraios/serena} @ \code{1d7a441} & serena & -- & -- & 1 & -- & 1 & C2R1 (SEC-03, measured) \\
\code{codegraphcontext} @ \code{e1ec419} & codegraphcontext & -- & -- & 1 & -- & 1 & C2R2 (SEC-03, measured) \\
\code{jacob-bd/gemini-notebook-mcp-cli} @ \code{27e2327} & gemini & -- & -- & 1 & -- & 1 & C2R6 (NET-02, measured) \\
\code{davinci-resolve-mcp} & davinci & -- & -- & 1 & -- & 1 & C2R3: blocked on provenance; archived oracle evidence stands; not rescanned \\
\code{github/github-mcp-server} (Go) & -- & 0 & -- & -- & -- & 0 & inventory-only (cross-language stretch, dropped) \\
\bottomrule
\end{tabularx}

\vspace{2pt}
\raggedright\scriptsize
Column abbreviations: Base $=$ the frozen 52 oracle-validated mutants of dataset D2 (Section~\ref{sec:baseline}; primary endpoint, never edited); W1 $=$ wave-1 supplementary cohort (N01, N03, S01); Ext.\ $=$ extension cohort at pinned upstream commits (C2R1, C2R2, C2R6 measured; C2R3 blocked); SUP $=$ manifest-level supply-chain instantiations decided by gate G5 (U01--U04).\textsuperscript{a} Counting (each notion reported separately): 15 inventoried repositories (14 with instantiations $+$ 1 Go inventory-only; row 2 is a snapshot of row 1, so 14 distinct upstream repositories, of which 13 carry validated content); 17 server trees carrying instantiations (11 baseline $+$ 2 wave-1 $+$ 4 extension), of which 16 measured (all except the blocked C2R3 tree); 63 instantiation records (52 $+$ 3 W1 $+$ 4 Ext.\ $+$ 4 SUP), of which 62 violate in frozen form (U04's frozen form is measured inert under npm); after W1-R every record except C2R3 is measured, 63 in total including the labeled U04-native supplementary instantiation (status ledger: Table~\ref{tab:status}, Section~\ref{sec:extended}). Wave-1 trees predate the pinning discipline; the W1-R re-instantiation campaign pinned current upstream HEADs as the new provenance (Section~\ref{sec:explain}). Per-project cap (8) exceeded only by the two flagged baseline legacy rows, kept untrimmed for comparability with the frozen D2 result.\par

\end{table*}

\subsection{Instruments under evaluation}\label{sec:analyzers}
Two generations of instruments are evaluated, and the provenance of each is part of the result (Table~\ref{tab:analyzers}). The \textbf{baseline battery} covers two languages and four kinds of provenance~--- three research baselines built for this study, one published MCP-specific linter, and three widely deployed general-purpose tools. The \textbf{enhanced arms}~--- a 12-rule MCP-aware Semgrep pack and a 13-query CodeQL pack~--- are the two capabilities the baseline battery lacked; their design, calibration, and false-positive profiles are the subject of Section~\ref{sec:enhanced}.

\begin{table*}[!tp]
\centering
\caption{Instruments under evaluation, by generation. \emph{Baseline battery}: four real external tools plus three research baselines and a dynamic reference ceiling; it produced the boundary measurement of Section~\ref{sec:baseline} and is re-run as the control arm of the head-to-head. \emph{Enhanced arms}: the two capabilities the baseline battery lacked (MCP-aware rules, interfile dataflow), built and calibrated in this study (Section~\ref{sec:enhanced}). D1 = synthetic development corpus; D2 = frozen 52-mutant real corpus; D3 = extension cohorts. ``n/a'' = not run on that corpus; DynProbe replays the oracle's validated attack scenarios and is reported only as the dynamic reference ceiling, never as a competitor.}
\label{tab:analyzers}
\scriptsize
\setlength{\tabcolsep}{3pt}
\begin{tabularx}{\textwidth}{@{}>{\raggedright\arraybackslash}X >{\raggedright\arraybackslash}p{2.4cm} >{\raggedright\arraybackslash}X >{\raggedright\arraybackslash}p{2.2cm} >{\raggedright\arraybackslash}p{1.9cm} >{\raggedright\arraybackslash}p{1.6cm}@{}}
\toprule
Analyzer & Provenance class & Role in this study & D1 synthetic & D2 real / D3 & Language scope \\
\midrule
MCP-SecLint v1.6.1~\cite{mcp-seclint} & real tool (published, external) & independent evaluation & \checkmark (JS corpus, $n{=}21$) & \checkmark ($n{=}41$, transpiled) & JavaScript\slash{}TypeScript \\
eslint-plugin-security 4.2.1~\cite{eslint-security} & real tool (external) & independent evaluation &~--- & \checkmark ($n{=}41$, transpiled) & JavaScript\slash{}TypeScript \\
Bandit 1.9.4~\cite{bandit} & real tool (external) & independent evaluation &~--- & \checkmark ($n{=}11$) & Python \\
Semgrep OSS 1.189.0~\cite{semgrep} (14 registry packs, content-pinned) & real tool (external, multi-pack ruleset) & independent evaluation & \checkmark (supplementary, $n{=}50$) & \checkmark ($n{=}52$, whole-tree) & Python, TS (native) \\
SecLintLite & research baseline (this study) & framework/baseline evaluation & \checkmark ($n{=}28$) & \checkmark ($n{=}11$) & Python \\
FlowLite & research baseline (this study) & framework/baseline evaluation & \checkmark ($n{=}28$) & \checkmark ($n{=}11$) & Python \\
ContractChecker & research baseline (this study) & framework/baseline evaluation & \checkmark ($n{=}28$) & \checkmark ($n{=}11$) & Python \\
DynProbe & reference ceiling (replays oracle scenarios) & prices dynamic probing & \checkmark ($n{=}49$) & n/a (excluded) & both \\
\midrule
Semgrep MCP-aware pack v2.1 (12 rules, 6 groups) & enhanced arm (this study, MCP-aware rules) & boundary intervention & n/a & \checkmark ($n{=}52$; D3 pairs) & Python, TS \\
CodeQL pack v2.1 (13 queries: taint + dead-guard)~\cite{codeql} & enhanced arm (this study, interfile dataflow) & boundary intervention & n/a & \checkmark ($n{=}52$; D3 pairs) & Python, TS \\
\bottomrule
\end{tabularx}
\end{table*}

\textbf{Configuration and content pinning.} Because an evaluation of analyzers is also an evaluation of their \emph{configurations}, the exact invocation of every tool is recorded and pinned, and the complete environment pin file is reproduced in Appendix~\ref{app:repro}. In brief: the real tools run their published default rule sets; the research baselines run in their synthetic-tuned default configurations (their role is the framework's measurement floor); and no baseline analyzer's rules were modified, added to, or tuned for the real corpus at any point. The baseline Semgrep configuration is a broad, documented rule set drawn from the public registry snapshot of 2026-12-11, resolving to 811 unique rules for Python and 728 for TypeScript/JavaScript at the pinned resolution; because the registry can evolve a pack's content under an unchanged name, pack \emph{content} is pinned rule-by-rule with per-rule and bundle sha256 hashes, so that a re-run can verify whether the rules it resolves are the rules we evaluated~--- content hashes, not pack names, are the reproducibility unit (Section~\ref{sec:enhanced} measures this hazard directly). Unlike the other TypeScript analyzers, which run on esbuild-transpiled output, Semgrep analyzes the original TypeScript sources directly, so its line attribution is shift-free; it was additionally run over complete source trees (one scan per original and per mutant tree).

Three reporting consequences apply throughout. (1)~\textbf{Independent tools vs.\ research baselines are never pooled into one verdict}: the real tools existed before this study and were not modified; the baselines' D1 scores bound the framework's measurement floor, nothing else. (2)~\textbf{The batteries differ by corpus, asymmetrically}: the D1 union (20.4\%) is over the four-analyzer battery that existed when D1 was built~--- conservative, since adding analyzers could only raise the D1 union; the supplementary Semgrep pass on D1 makes this quantitative (one flagged mutant, already flagged; union unchanged at 10/49). (3)~\textbf{Language scopes are structural}: the JavaScript/TypeScript tools analyze the TypeScript corpora (after esbuild type-stripping), the Python tools the Python corpora, and Semgrep and both enhanced arms cover both languages natively; applicability is reported per analyzer.

\subsection{Operational definitions}\label{sec:design-definitions}
Because ``detection'' is the quantity the whole paper reports, its definitions are fixed before adjudication and applied identically to every arm and corpus:
\begin{itemize}[leftmargin=1.6em, itemsep=0.1em]
\item \emph{Unit of analysis:} one mutant~--- a corpus tree carrying exactly one single-site security mutation (or, for SUP, one manifest mutation).
\item \emph{Validated mutant:} a mutant whose violation of its stated property is proven by the runtime oracle (G1--G4) or, for SUP, by G5; validation may be re-measured raw or carried by archived oracle evidence (labeled per row).
\item \emph{Baseline finding / new finding:} findings on the \emph{original} counterpart of the analyzed unit are the baseline; a \emph{new} finding is present on the mutant and absent from the original under exact \code{(rule, path, line)} matching (D2 and D3, both baseline and enhanced arms) or rule/line/message proximity (D1, per-file pass).
\item \emph{Shifted-duplicate separation:} a candidate whose \code{(rule, path)} already fires on the original within $\pm 3$ lines is flagged, re-derived, and adjudicated rather than counted (the line-shift artifact discipline; Section~\ref{sec:baseline} presents the six such cases).
\item \emph{Strict detection (primary policy P1):} a new finding in the mutation-site file within a $\pm 6$-line window of the mutated line (TypeScript/JavaScript) or inside the enclosing function of the mutated line (Python); the window's rationale is the shape of the edits (single-hunk patches displace nearby lines by at most a few rows; all measured detections sit at $|\Delta| \le 4$), and its sensitivity is reported alongside the results (Table~S21).
\item \emph{File / tree detection:} any new finding in the mutation-site file / anywhere in the tree~--- reported as ladder sensitivity, never as the primary endpoint.
\item \emph{Manual adjudication:} every candidate that any policy would score is re-derived from the pinned sources and reviewed against the mutation diff before it can change a number.
\end{itemize}

\subsection{What detection would require: a family-by-capability taxonomy}\label{sec:taxonomy}
A zero-detection result is interpretable only against an explicit statement of what each mutation family \emph{would} require a detector to do, and of what the evaluated configurations actually do. Table~\ref{tab:taxonomy} states that mapping family by family. Two facts follow directly. First, every family's expected mechanism is absent from the baseline configuration~--- so each baseline zero is a scoped coverage and capability fact, not a claim about static analysis as a technique. Second, the families divide by \emph{why} they are missed: INJ and EXT are missed partly as rule-coverage gaps (the classic sink patterns are recognizable and the engines can see them, but no rule models the MCP source-to-guard relation), while AZ, SCH, and PRT require enforcement-semantic or protocol-state modeling that pattern rules cannot express at all. This partition predicts where MCP-aware instruments can move the boundary: toward residue-anchored and data-flow-expressible families, not toward protocol state, which code-level rules do not reach~--- a prediction the enhanced evaluation (Section~\ref{sec:enhanced}) tests directly.

\begin{table*}[!tp]
\centering
\caption{Capability taxonomy: what detecting each mutation family requires, and what the evaluated analyzer configuration provides. The ``expected detection mechanism'' column states what a detector would need to model; the remaining columns summarize the evaluated configuration of Section~\ref{sec:analyzers} (MCP-SecLint, eslint-plugin-security, Bandit, Semgrep OSS multi-pack, and the three research baselines), not the tools in general. The partition separates rule coverage gaps (a mechanism no evaluated rule encodes) from capability gaps (analysis the evaluated engines do not perform).}
\label{tab:taxonomy}
\scriptsize
\setlength{\tabcolsep}{3pt}
\begin{tabularx}{\textwidth}{@{}>{\raggedright\arraybackslash}p{2.3cm} >{\raggedright\arraybackslash}X >{\raggedright\arraybackslash}p{2.6cm} >{\raggedright\arraybackslash}p{2.0cm} >{\raggedright\arraybackslash}p{2.0cm}@{}}
\toprule
Family (property) & Expected detection mechanism & Pattern/sink rules in evaluated packs & Data-flow reach & Protocol/\allowbreak{}manifest semantics \\
\midrule
AUTH (credential enforcement) & data flow from request identity to the authentication decision, plus modeling of validation branching (fail-open, removed checks) & none model token-validation branching; MCP-SecLint has no signature/expiry rule & intra-file only; no MCP dispatch source modeled & absent \\
AZ (policy enforcement) & enforcement-semantic reasoning about guard conditions and policy shapes (broadened policy, skipped scope match) & none; project-specific guard shapes are not rule idioms & intra-file only & absent \\
INJ (containment and command construction) & interfile taint from tool-input sources to command/path/network sinks, plus containment reasoning about the neutralized check & partial: argv/exec patterns fire when the classic pattern is present (capability controls); no MCP source model & intra-file only (OSS); interfile absent & absent \\
SCH (manifest and schema integrity) & manifest semantics: description integrity at the dispatch boundary and schema enforcement at runtime & none; secrets-style rules do not consume \code{tools/list} or \code{inputSchema} & not applicable (the manifest is not analyzed as code) & absent \\
PRT (protocol state) & protocol-state modeling: replay, envelope validation, registry consistency & none & not applicable (state lives outside single-server code analysis) & absent by construction \\
EXT (secret masking) & masking-flow semantics: whether the response path still unmasks secrets & secrets rules fire on literals, not on masking removal & intra-file only & absent \\
\bottomrule
\end{tabularx}
\end{table*}

\subsection{Analysis plan and standing records}\label{sec:design-plan}
The evaluation follows an analysis plan fixed before measurement (fixed endpoints, fixed statistical parameters, fixed table schemas, archived with the artifact): RQ1's endpoints are per-operator instantiation status, applicability, and validity; RQ2's are the D1 and D2 detection rates with their exact intervals and robustness ladders; RQ3's are the identical-corpus head-to-head delta with exact McNemar per arm; RQ4's are the patch-derived residue tiers, the out-of-sample replication, and the controlled A/B/C suite; RQ5's are per-family yields with measured-only denominators and the G5 verdicts; RQ6's are the generation-study yields and the defense-evaluation trade-off. All statistical parameters are fixed a priori: bootstrap $B = 10{,}000$, seed 20261210, $\alpha = 0.05$; policy P1 pre-registered before any analyzer run.

Three standing records are carried through every table. (i)~\emph{C2R3 is blocked on provenance} and counted in neither direction. (ii)~\emph{U02's attacker side is a labeled simulation}: the real upstream registry metadata was fetched and measured unmodified on both sides (identical resolution, as expected for an in-range wildcard against then-current metadata); the attack-conditional divergence requires attacker-controlled metadata, which no ethical study publishes to a real registry~--- so the attack side was staged by publishing a labeled stub package (version 3.0.0 carrying a marker payload) to the \emph{local} mirror only, and the row is labeled \emph{mirror simulation} wherever it appears. (iii)~\emph{The extended-cohort expert study is pending}: a 20-item blinded rating kit (archived diffs stratified across families plus controls; four ordinal criteria; pre-specified weighted-$\kappa$/Fleiss-$\kappa$/ICC analyses) is packaged for the D3 mutants and unexecuted~--- no result is claimed for it, and no substitute judgment is offered anywhere (Section~\ref{sec:validation} states what carries D3 realism instead).

\section{Mutation Catalog and Oracle Validation}\label{sec:validation}

This section answers RQ1: the catalog instantiates on real servers, the oracle decides validity independently of any analyzer, and realism is anchored by advisories, adjudicated exclusions, and blinded human validation on the comparison corpus.

\subsection{Mutant audit and oracle independence}\label{sec:results-audit}
The audit of the 50-mutant synthetic full run found \textbf{no behavioral duplicates}. Three clusters share a security property on one server (M04/M05 token signature vs.\ expiry; M06/M07 the same on the shell server; M11/M12 ownership on the read path vs.\ the write path); each cluster has distinct mutation sites and distinct attack scenarios (forged vs.\ expired token; read vs.\ read-modify-write), so all 49 primary mutants are site-independent observations. Scenario reuse across servers protecting the same property is by design (the property, not the server, defines the attack). The dependence these clusters \emph{do} introduce~--- mutants of one server sharing its control style~--- is handled by the clustered bootstrap rather than by deletion.

An \textbf{operator-mapping audit} cross-checks every real-corpus instantiation's operator label against the catalog semantics (transformation target and action, security property), after correcting two earlier mislabels: R01 and R04 neutralize path containment/allow-list checks~--- the catalog semantics of INJ-03 (\code{USE\_RAW\_PATH})~--- and had been reported as INJ-04. After correction, all 56 labels are catalog-consistent (0 mismatches), and a per-mutant reference table (operator ID, security property, original control, mutation transformation, oracle scenario, evidence channel and token, analyzer result, and a mapping justification) is released as \code{operator\_mapping\_audit.json}. A mechanical audit (single-site patch occurrence, target-line verification, oracle gates, evidence-token presence, single-hunk diffs, scenario--record consistency) re-verifies all 56 instantiations from the pinned bases (\code{real\_mutant\_audit.json}, 56/56 pass).

\subsection{Instantiation on the comparison corpus (D2)}\label{sec:instantiation-d2}
\textbf{Applicability.} The inventory scan finds compatible control sites in most real servers for the INJ family (path validation in filesystem, DesktopCommander, and filesystem-py; command construction in shell-facing servers; argv-flag validation in kubernetes) and the AZ family (SELECT-only policy guards, read-only enforcement, tool-dispatch allowlists, robots-policy and statement-type policies), and fewer explicit sites for AUTH and PRT (real servers typically delegate transport authentication to their host runtime; the kubernetes server is the one that implements in-process HTTP auth and Host-header validation, so it carries the AUTH-02 and PRT-01 instantiations). All five core families plus the extension operator have at least one runtime-validated instantiation, so D2 exercises every family the synthetic corpus does. The corpus expansion deliberately re-balanced toward the manifest-integrity family (SCH), the dominant documented real-world MCP attack class (tool poisoning): twelve SCH-01 description-poisoning instantiations across eleven projects and four SCH-04 annotation lies join the three SCH-03 schema-bound mutants, and the extension operator has seven instantiations across four distinct masking sites on four projects. Table~S8 reports inventory-level vs.\ runtime-instantiated applicability per family~--- and the gap between the two columns is itself a finding: keyword-level applicability (e.g., AUTH-compatible shapes in 15 of 18 servers) does not imply oracle-exercisable controls (1 instantiation), so applicability numbers must never be read as coverage of the ecosystem.

\textbf{Semantic validity.} Of the 56 attempted instantiations, \textbf{52 validate} (92.9\%). \textbf{Four are equivalent and excluded}, each on a mechanically established, oracle-measured reason rather than a judgment call: R19 (a runtime bound that the tool's own input schema already keeps out of reach), R22 (a bound guarding a tool the pinned server never exposes under its negotiable protocol profile), R27 (a bound inside a dead compatibility function with no callers at the pinned commit), and R35 (a server-side repository-boundary check that git's own pathspec resolution already enforces for this attack shape). The complete per-mutant evidence~--- the triggering oracle observations, the re-derivation, and the exclusion rationale for each of the four~--- is recorded in Appendix~\ref{app:supp} (S2). In each case the correct handling is exclusion with a documented reason~--- not scoring an unobservable mutant as a survivor. Exclusion is oracle-driven and \emph{analyzer-blind}: no step of the pipeline selects, retains, excludes, or reshapes a mutant on the basis of any analyzer's behavior~--- so the measured evasion of the 52 valid mutants is an outcome, not a construction choice. A fifth bound relaxation (R28, the recent-calls schema bound) became observable once the oracle filled the history buffer past the original bound (1{,}001 prior calls) and validates. Three specs required refinement before validation~--- TypeScript's control-flow narrowing rejects early-return no-ops, and the filesystem server enforces containment at two layers, so the authoritative gate had to be targeted~--- evidence that these servers implement real, layered controls.

\textbf{What validity means on defended code.} Because layered controls are the norm on real servers, validity has a precise meaning, stated once and applying to all 52 mutants: the four-gate oracle shows that the \emph{specific} violation the mutation enables is observable with physical evidence while the original, in the same sandbox, refuses it~--- i.e., whatever controls remain after the single-site edit did \emph{not} block that violation path. Every valid mutant's violation is established on an independent channel: the traversal mutants serve a canary file outside the allowed root (a three-way replication of the CVE-2025-53110 class across projects); the DesktopCommander blocklist mutant executes the blocklisted \code{dd} command and leaves the 8-byte marker; the kubernetes mutants let dangerous argv, smuggled flags, and wrong auth tokens reach the mocked \code{kubectl}/\code{helm} boundaries and dispatch a tool outside \code{ALLOWED\_TOOLS}; the database-policy mutants commit unauthorized writes and DDL visible in subsequent reads; the fetch mutants retrieve loopback canaries the original refuses; the secret-masking mutants return unmasked secrets across four masking sites; and the manifest-integrity mutants serve poisoned descriptions and lying annotations through \code{tools/list}, the channel an agent client actually consumes.

\subsection{Instantiation on the extension cohorts (D3)}\label{sec:instantiation-d3}
The extended families follow the same inventory-then-instantiate protocol with the same oracle discipline, and their yield is reported with measured-only denominators: blocked and applicability-only instantiations are excluded from every rate and labeled. Table~\ref{tab:instantiation} gives the per-family yield; Table~\ref{tab:status} (Section~\ref{sec:extended}) is the complete status ledger the rest of the paper counts from.

\begin{table}[!htbp]
\centering
\caption{Instantiation yield of the extended families on the D3 cohorts. ``Applicability-only'' rows record compatible control sites whose single-site patch applies but for which no oracle-exercisable violation scenario could be closed in the sandbox~--- reported as such, never scored.}
\label{tab:instantiation}
\scriptsize
\setlength{\tabcolsep}{3pt}
%% Instantiation yield (rebuilt to match the v2.3 rendered record).
\begin{tabularx}{\textwidth}{@{}>{\hsize=0.713\hsize\RaggedRight\arraybackslash}Xr>{\hsize=0.527\hsize\RaggedRight\arraybackslash}X>{\hsize=0.713\hsize\RaggedRight\arraybackslash}X>{\hsize=2.047\hsize\RaggedRight\arraybackslash}X@{}}
\toprule
\textbf{Family} & \textbf{Att.} & \textbf{Val.} & \textbf{Appl.} & \textbf{Recorded reasons / open items} \\
\midrule
SUP & 4 & 3\,(+\,1) & 0 & U01, U02 (labeled mirror simulation), U03 pass G5 in their frozen form; U04's frozen \code{resolutions} form is inert under npm~-- validated via the npm-native \code{overrides} form only (labeled supplementary row; installer-dependence finding) \\
NET & 4 & 2 & 2 & NET-01 valid $\times$2 (N01, N03); NET-02 patches apply (N02, N04) but no oracle-exercisable single-site canary closes in-sandbox (transport limitation); NET-02 semantics measured via C2R6 \\
SEC & 2 & 1 & 1 & wave-1: SEC-03 valid (S01); SEC-02 applicability-only (TLS-canary broker pending); SEC-01 has no JWT site in the corpus \\
\addlinespace
\multicolumn{5}{@{}>{\RaggedRight}p{7.3cm}@{}}{\scriptsize Extension-cohort SEC-03 (outside this wave tally): C2R1 and C2R2 measured-valid; C2R3 blocked on provenance (archived oracle evidence stands; not re-scanned, counted in neither direction). Three measured validations of SEC-03 in total (S01, C2R1, C2R2), plus one blocked instantiation (C2R3).} \\
\bottomrule
\end{tabularx}

\vspace{2pt}
\raggedright\scriptsize
Att.\ $=$ attempted instantiations; Val.\ $=$ oracle-validated (or G5-validated) instantiations; Appl.\ $=$ applicability-only instantiations (compatible site, patch applies, no oracle-exercisable scenario; recorded, never scored). SUP's ``$+1$'' is the labeled U04-native supplementary instantiation, reported beside the frozen tally and excluded from the wave attempts. Full per-record ledger: Table~\ref{tab:status} (Section~\ref{sec:extended}).\par

\end{table}

\textbf{SUP} is the only family whose entire operator set is decided at the install gate: three of four operators violate in their frozen form under real install conditions, and the fourth (SUP-04) is a measured finding rather than a scoring casualty~--- its frozen yarn-\code{resolutions} form is measurably inert under npm, and the operator's semantics are validated in npm's native \code{overrides} form as a labeled supplementary instantiation (Section~\ref{sec:extended} draws the installer-dependence conclusion). \textbf{NET} splits 2 valid / 2 applicability-only: both valid instantiations are the host-allowlist operator NET-01, and both applicability-only cases are the scheme operator NET-02, for which the sandbox's transport configuration admits no single-site canary that distinguishes a scheme-neutral fetch from a scheme-restricted one~--- a recorded limitation, not a scoring decision; NET-02's semantics reach the measured corpus through the extension cohort (C2R6). \textbf{SEC} validates once in the wave (S01) and reaches two further measured trees in the extension cohort (C2R1, C2R2), with SEC-02 applicability-only (the TLS canary broker is not yet in the sandbox) and SEC-01 finding no JWT-verifying site in the corpus~--- reported as applicability-zero rather than silently dropped. Family quotas did their job on D3: no single project carries a majority of any new family, and the concentration pathology disclosed for D2 (two projects carry 63.5\% of its mutants) is not reproduced.

\subsection{Realism: advisory-anchored class mapping}\label{sec:realism}
Every instantiated operator class corresponds to a documented real-world defect class, and~--- because the corpus is built from pinned public repositories~--- several classes are anchored to advisories against the \emph{very components in the corpus}. Table~\ref{tab:cve} consolidates the mapping, rebuilt row by row from the manifest and the per-mutant operator-mapping audit, which identified and corrected two mis-mappings (R26, a privilege-broadening edit, listed under a path-containment CVE; R14, an untrusted-configuration-to-exec edit, listed under two Git-server CVEs whose classes it does not instantiate). The rebuilt table separates three strengths of evidence, because a realism claim should not silently mix them: \emph{class-level, same-component} (CVE-2025-53110 $\rightarrow$ R01 on the official filesystem server, containment check removed in \code{resolveAllowedPath}; CVE-2025-11490/11491 $\rightarrow$ R03 on DesktopCommanderMCP's \code{command-manager.ts}, the exact file named in the advisory); \emph{class-level, other components} (the symlink/allow-list bypass class of CVE-2026-79534 instantiated by R24/R25 on the independent Python filesystem server; the ecosystem-scale capability-laundering findings of Huang et al.~\cite{fs-laundering} instantiated by the policy-guard and secret-masking mutants); and \emph{component-level context} (the reference Git server is itself the component of CVE-2025-68143 and CVE-2026-27735, whose classes are not instantiated among scored mutants~--- cited as context that the corpus contains the affected component, not as realism evidence). Two reading rules follow. First, of the four advisory components in the corpus, only two pairings have mutants that inject the documented class; the one class-matching Git instantiation (R35) proved equivalent. Second, the class-level rows that do exist are the construct-validity argument: the weakness classes injected are classes the ecosystem actually produces. The mapping is class-level where evidence exists and context-level where it does not; it is never incident-level.

\begin{table*}[!tp]
\centering
\caption{CVE/advisory-anchored realism mapping --- operator classes vs.\ documented real-world weaknesses (rebuilt row by row from the manifest and the operator-mapping audit; all advisory descriptions taken from the cited public records). ``Class-level evidence'' names mutants whose injected weakness class matches the advisory's class, split by whether the advisory's component is itself in the corpus (``same'' / ``other''); ``component context'' marks advisories against corpus components whose classes are \emph{not} instantiated by scored mutants.}
\label{tab:cve}
\scriptsize
\setlength{\tabcolsep}{2.5pt}
\begin{tabularx}{\textwidth}{@{}>{\raggedright\arraybackslash}p{2.0cm} >{\raggedright\arraybackslash}p{3.3cm} >{\raggedright\arraybackslash}p{2.2cm} >{\raggedright\arraybackslash}p{2.1cm} >{\raggedright\arraybackslash}X@{}}
\toprule
Advisory & Component (as documented) & Weakness class & Corresponding operator(s) & Class-level evidence (same component / other components) \\
\midrule
CVE-2025-53110~\cite{cve-2025-53110} & official MCP filesystem server & path traversal via naive path/prefix checks & INJ-03 (containment removal) & same: filesystem R01; other: desktop-commander R04, R36; filesystem-py R24, R25 \\
CVE-2026-79534~\cite{cve-2026-79534}; GHSA-9c87-p3cg-99hj~\cite{ghsa-9c87} & mark3labs mcp-filesystem-server v0.11.1 & symlink/allow-list bypass in path validation & INJ-03 (containment removal) & --- (different component); other: filesystem-py R25 (symlink escape) \\
CVE-2025-68143~\cite{cve-2025-68143} & reference Git MCP server (\texttt{git\_init}) & unscoped repository creation at arbitrary paths & INJ-03 / AZ-04 (capability scope) --- \emph{component context only; not instantiated} & --- \\
CVE-2026-27735~\cite{cve-2026-27735} & reference Git MCP server (\texttt{git\_add}) & staging files outside repository boundaries & INJ-03 (containment removal) & same: R35 (equivalent, excluded --- git's own pathspec layer duplicates the boundary; Section~\ref{sec:instantiation-d2}) \\
CVE-2025-11490 / CVE-2025-11491~\cite{cve-2025-11490,cve-2025-11491} & DesktopCommanderMCP, \texttt{command-manager.ts} & OS command injection / absolute-path handling & INJ-01 (input-validation removal at command handler) & same: desktop-commander R03 (the exact file named in the advisory); other: commands R15; kubernetes R05, R31, R32 \\
CVE-2025-6514~\cite{cve-2025-6514} & mcp-remote (client-side proxy) & OS command injection via untrusted server data & INJ-01 / INJ-04 (client-side analogue) & --- (documented adjacent; not instantiated) \\
CVE-2025-54136 ``MCPoison''~\cite{cve-2025-54136} & AI IDE tool configuration & persistent tool-configuration poisoning & SCH-01/SCH-03, PRT-04 (contract integrity) & other: 19 valid SCH description/bound mutants; Module B drift corpus (45 events) \\
Huang et al.~\cite{fs-laundering} & 21,097-server ecosystem study; 150 confirmed instances & filesystem capability laundering; credential exposure via tool output & AZ-02/AZ-04 (capability/ownership enforcement); EXT-TOK-01 (secret exposure) & other: R06, R08, R16, R17, R42 (policy guards); R12, R20, R29, R30, R37, R38, R55 (secret masking) \\
\bottomrule
\end{tabularx}
\end{table*}

\subsection{Blinded human validation of the comparison corpus}\label{sec:human-validation}
The runtime oracle establishes that a mutant violates a stated property; construct validity additionally requires that the mutants correspond to weaknesses a practitioner would recognize as real. Three reviewers with backgrounds in software security, application security, and protocol-based systems therefore assessed the full set of 52 D2 mutants under the released rubric. Each reviewer received the original and mutated code, the mutation specification, and the corresponding oracle evidence, and remained blinded to the analyzers' detection results, which play no role in the assessment. Each mutant was rated on three dimensions~--- (i)~technical correctness (the intended mutation is correctly introduced and exhibits the specified behavior), (ii)~security relevance (the observed behavior violates an identifiable security property), and (iii)~MCP relevance (a plausible weakness in an MCP server implementation)~--- on a four-point scale; mutants scoring below 3 on any dimension went to panel discussion, with implementation evidence and security rationale re-examined, before a final decision was recorded. \textbf{All 52 mutants satisfied the acceptance criteria}; a small subset required clarification of its security rationale during panel discussion, but no mutant was ultimately excluded. The validation's limits are deliberate and stated: it covers the D2 mutation instances, not the completeness of the catalog, and it does not enlarge the corpus's project base or convert it into a random sample of the ecosystem. For the D3 extension cohorts, no external rating has yet been executed (the packaged 20-item blinded kit, Section~\ref{sec:design-plan}, executes as soon as external raters are available; no result is claimed), so D3 realism rests on the same oracle's proven-violation discipline and the CVE-anchored class mapping.

\textbf{Judge review (automated proxy).} As infrastructure for the human study~--- and as a calibration finding about LLM judges~--- two independently framed LLM judges scored a 12-mutant sample on four binary rubric questions (Table~S15 reports both judges' positive counts so every $\kappa$ is reconstructable). Security relevance and single-property focus reach perfect agreement ($\kappa = 1.0$); plausibility reaches substantial agreement ($\kappa = 0.636$); scenario consistency shows 75\% raw agreement with a degenerate $\kappa = 0$ (one judge answered uniformly, and a uniform marginal collapses $\kappa$ by construction)~--- an asymmetry a proxy study reporting only $\kappa$ would have hidden.

\subsection{RQ1 summary}
The catalog instantiates across all three datasets with disclosed status: D1, 50/50 valid; D2, 52/56 valid with four mechanically documented equivalence exclusions; D3, three families instantiated with an explicitly partitioned ledger (validated, applicability-only, blocked, inert-then-native) whose measured-only denominators never inflate a rate. Realism is anchored by the CVE-anchored class mapping, the adjudicated exclusions, and~--- for the corpus on which every head-to-head claim rests~--- a blinded three-reviewer validation that accepted all 52 mutants.

\section{Baseline Detection Evaluation}\label{sec:baseline}

This section answers RQ2 for the baseline battery: the development-corpus picture (D1), the held-out boundary (D2), and the robustness checks that make the boundary a measurement rather than an artifact.

\subsection{Detection on the development corpus (D1)}\label{sec:results-d1}

\begin{table*}[!tp]
\centering
\caption{Baseline results on the 49 primary synthetic mutants (D1 instruments per Table~\ref{tab:analyzers}; main matching protocol P1). CI95 from iid bootstrap; Table~S10 adds clustered intervals. Provenance is labeled explicitly: MCP-SecLint is a real, externally published tool; the other three are research baselines developed in this study against this corpus.}
\label{tab:results}
\scriptsize
\setlength{\tabcolsep}{2pt}
\begin{tabular*}{\textwidth}{@{\extracolsep{\fill}}l r r r l r r r r r@{}}
\toprule
Analyzer & $n$ & kill & score & CI95 & P & F1 & FP$_{base}$ & ms & sev \\
\midrule
MCP-SecLint (real) & 21 & 2 & 9.5 & [0.0, 23.8] & 100.0 & 17.4 & 0 & 447.0 & 100.0 \\
SecLintLite (rules) & 28 & 6 & 21.4 & [7.1, 35.7] & 85.7 & 34.3 & 1 & 3.6 & 100.0 \\
FlowLite (data-flow) & 28 & 2 & 7.1 & [0.0, 17.9] & 100.0 & 13.3 & 0 & 2.5 & 100.0 \\
ContractChecker (schema) & 28 & 2 & 7.1 & [0.0, 17.9] & 66.7 & 12.9 & 1 & 2.6 & 100.0 \\
DynProbe (ceiling) & 49 & 49 & 100.0 & [100.0, 100.0] & 100.0 & 100.0 & 0 & 66.2 & 85.7 \\
Static union & 49 & 10 & 20.4 & [10.2, 32.7] & -- & -- & -- & -- & -- \\
\bottomrule
\end{tabular*}

\end{table*}

\begin{figure*}[!tp]
\centering
\includegraphics[width=0.85\textwidth]{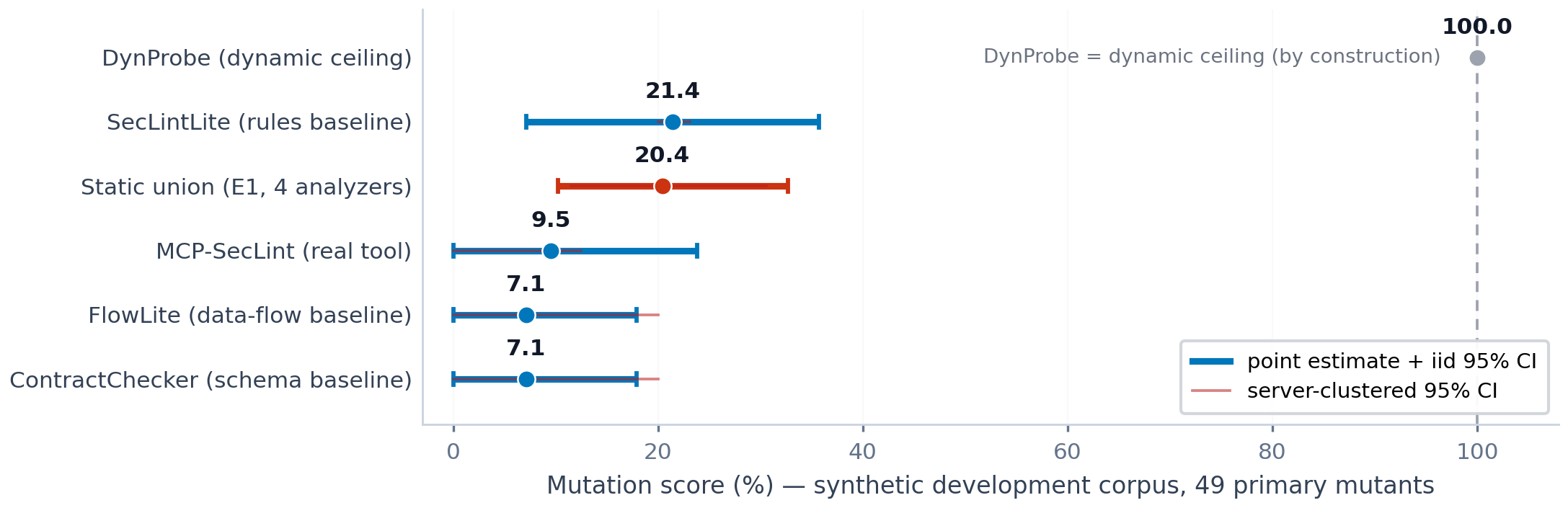}
\caption{Mutation scores per analyzer and for the static union on D1, with iid and server-clustered 95\% bootstrap CIs; DynProbe is the dynamic reference ceiling (100\% by construction).}
\label{fig:scores}
\end{figure*}

Table~\ref{tab:results} and Figure~\ref{fig:scores} give the D1 picture: the real MCP-SecLint detects 2/21 (9.5\%); the research baselines detect 6/28 (21.4\%), 2/28 (7.1\%), and 2/28 (7.1\%); the static union detects 10/49 (20.4\%). The D1 union is a four-analyzer union, conservative for the dev-vs-test contrast, since adding analyzers can only raise the D1 side; a \textbf{supplementary Semgrep pass on D1} makes this quantitative: across all 50 mutant files and both language pack sets, Semgrep flags exactly one primary mutant~--- M16, the INJ-04 \code{execFile}$\rightarrow$\code{exec} string-concatenation mutant, already among the ten~--- so the union remains 10/49 (20.4\%) and the contrast is unchanged even after extending the battery (\code{semgrep\_synthetic.json}). The three baseline scores, in turn, are in-house numbers measured on their own development corpus: they bound what simple rule-, data-flow-, and contract-checking designs achieve when \emph{tuned} for this corpus, and are not independent evidence about deployed tools. Clustering matters for individual analyzers: SecLintLite's server-clustered interval $[20.0, 23.1]$ is far narrower than its iid interval because its six detections spread evenly across servers. The union conclusion is stable~--- iid $[10.2, 32.7]$, server-clustered $[11.5, 30.6]$, family-clustered $[10.6, 29.5]$~--- and per-server union scores range from 7.7\% to 40.0\%, confirming that analyzer behavior is server-coupled, which is why the clustered view belongs in the analysis. The two baseline warnings on originals are counted as false positives in Table~\ref{tab:results}'s precision column; no analyzer produced a new warning on a D1 mutant that was not attributable to the mutated site.

Family-level results show the pattern that carries the paper's argument: INJ 37.5\%, AUTH 23.1\%, AZ 20.0\%, SCH 20.0\%, and \textbf{PRT 0.0\% (0/8; exact two-sided CI95 $[0.0, 36.9]$)}. The families where analyzers work are those where the control is a recognizable code pattern; the families where they fail are those where the control is the \emph{enforcement semantics}~--- a guard whose condition has been neutralized, a schema constraint that is declared but not enforced, replay protection and registry consistency living in protocol state. Family-level samples are small (5--13 valid mutants per family), so family rates carry wide exact intervals and family-level conclusions are directional rather than definitive (Section~\ref{sec:threats}). Survivor root causes across the 39 surviving mutants, classified per analyzer--mutant pair: semantic limitation 40, missing rule 35, runtime dependency 9, configuration blind spot 8, incomplete data flow 1 (\code{survivor\_analysis} in the artifact).

Pairwise exact McNemar tests find no significant difference between baseline analyzers on D1, and the minimum-detectable-difference analysis bounds the interpretation: at the observed discordant counts, no difference is detectable regardless of imbalance, and the one pair where significance is attainable needs gaps of at least 28.3 points. We therefore report ``no evidence of a difference in this sample'' and never ``the analyzers are equivalent.''

\subsection{Detection on the frozen comparison corpus (D2)}\label{sec:results-d2}

\begin{figure}[!htbp]
\centering
\includegraphics[width=0.54\textwidth]{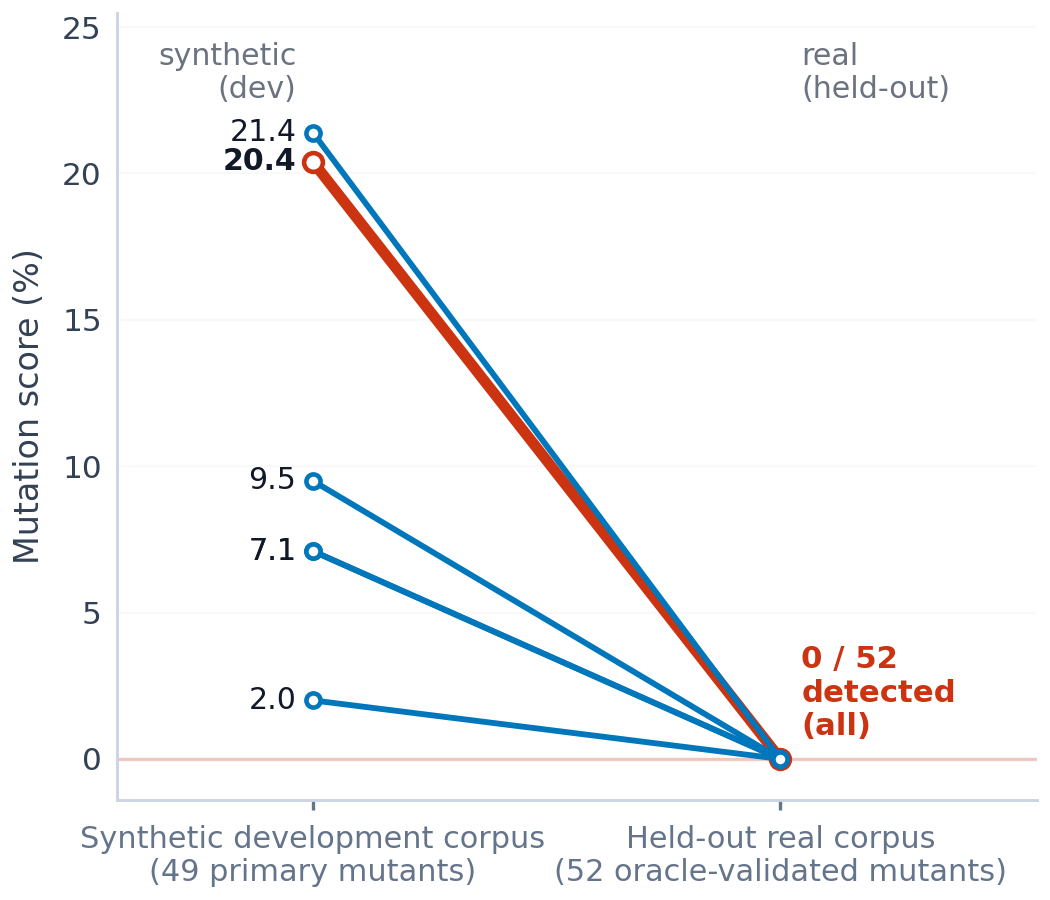}
\caption{The transfer boundary: mutation scores of every analyzer that ran on both datasets (data: Table~S11) collapse to zero on the frozen D2 corpus. The union line is the D1 static battery; the Semgrep line is the supplementary D1 pass.}
\label{fig:boundary}
\end{figure}

\textbf{Analyzer transfer.} On the 52 valid mutants the combined detection of all seven baseline analyzers is \textbf{0/52} (Table~\ref{tab:realapplic}). Applicability is structural: the two JavaScript tools cover the 41 TypeScript mutants (after esbuild transpilation), Bandit and the three Python baselines the 11 Python mutants, and Semgrep all 52 natively; every analyzer scores 0\% on its applicable subset. The provenance split is clear: the \emph{real tools} fire generic findings (object-injection rules, subprocess rules, secrets/B404-class findings on both sides of each pair) but nothing new at the mutated sites; the \emph{research baselines} fire nothing at all on the real sources. Reading the diffs explains the result: real controls are enforced by layered, narrowly scoped conditions (\code{isPathWithinAllowedDirectories} at multiple gates, \code{assertSafeArgv} behind per-input scans), and removing \emph{one} enforcement point creates no pattern the analyzers know. The mutation score falls from 20.4\% (D1) to 0\% (D2)~--- a contrast to be read with its battery asymmetry in view; Table~S11 isolates the common-tool subset, and Figure~\ref{fig:boundary} visualizes the collapse: every common-tool score, from 2.0\% to 21.4\%, lands on zero on the held-out side.

\begin{table*}[!tp]
\centering
\caption{Applicability matrix and results on the 52 oracle-valid D2 mutants (baseline battery per Table~\ref{tab:analyzers}). Applicability is structural (language-determined): TypeScript mutants are analyzed after esbuild transpilation for the per-file analyzers; Python mutants natively; Semgrep analyzes original TypeScript sources and complete trees for both languages. No analyzer matched the mutated site in any mutant; the union denominator is the 52 valid mutants (41 TypeScript + 11 Python).}
\label{tab:realapplic}
\small
\setlength{\tabcolsep}{4pt}
\begin{tabularx}{\textwidth}{@{}>{\hsize=1.55\hsize\RaggedRight\arraybackslash}X >{\hsize=1.05\hsize\centering\arraybackslash}X >{\hsize=1.05\hsize\centering\arraybackslash}X >{\hsize=0.80\hsize\centering\arraybackslash}X >{\hsize=0.55\hsize\centering\arraybackslash}X@{}}
\toprule
Analyzer & Provenance & Applicable $n$ & Detected & Score \\
\midrule
MCP-SecLint & real tool & 41 & 0 & 0\% \\
eslint-plugin-security & real tool & 41 & 0 & 0\% \\
Bandit & real tool & 11 & 0 & 0\% \\
Semgrep OSS (whole-tree) & real tool & 52 & 0 & 0\% \\
SecLintLite & research baseline & 11 & 0 & 0\% \\
FlowLite & research baseline & 11 & 0 & 0\% \\
ContractChecker & research baseline & 11 & 0 & 0\% \\
\midrule
\textbf{static union (7 analyzers)} &~--- & 52 & 0 & \textbf{0\%} \\
\bottomrule
\end{tabularx}
\end{table*}

The picture is the inverse of D1's: the tools that warn at all emit an \emph{unchanged} warning stream under mutation~--- raw counts are identical on both sides of every pair (eslint-plugin-security 152$\rightarrow$152, MCP-SecLint 1$\rightarrow$1, Bandit 11$\rightarrow$11, Semgrep 75$\rightarrow$75 on the original trees; Table~S12)~--- and the six apparent exceptions are line-shift artifacts, adjudicated below. An analyzer whose warning stream does not react to a validated control removal is the failure mode this framework is built to measure.

\textbf{Statistical framing.} The 0/52 observation is reported with its exact two-sided interval (CI95 $[0.0, 6.8]$) and a power statement: true per-mutant detection rates of 5.6\% or higher would have produced zero detections with probability $< 0.05$, so the data exclude substantial detection ability \emph{on these servers}. Two boundary conditions apply. First, the 52 mutants are \emph{not} 52 independent observations: they cluster on 11 servers from 7 independent projects, with the \code{servers} monorepo family carrying 19/52 and \code{mcp-server-kubernetes} 14/52 (63.5\% together; Table~S13). The zero's sensitivity to this concentration is checkable directly: under leave-one-project-out the detection count is zero under all seven exclusions (38--50 mutants remain); excluding \emph{both} dominant projects leaves 19 mutants on five projects, still zero (though AUTH and PRT lose their only instantiations, so family-level statements about those two families remain single-observation); and the union rate is 0\% whether mutants are weighted individually, by server, or by project. These checks establish the zero's stability on this corpus; they cannot enlarge the seven-project basis for ecosystem-level inference. Second, the observation must not be extrapolated to the whole MCP ecosystem: the dev-vs-test gap (20.4\% $\rightarrow$ 0\%, Fisher two-sided $p = 0.0004$, descriptive) is an internal transfer contrast under documented configurations~--- not a causal claim about corpora and not a controlled estimate of ecosystem-wide decline (and since the D1 union is over the smaller battery, the gap is, if anything, understated).

\textbf{Verification of the zero-detection result.} An unexpected 0/52 is only as strong as its audit trail, and each of the five conditions under which such a zero is defensible has a verifiable location in the artifact:
\begin{itemize}[leftmargin=1.6em, itemsep=0.1em]
  \item \textbf{Every mutant is validated by an independent runtime oracle}~--- violation evidence on an independent channel, the original refusing the same attack in the same sandbox~--- and the mechanical audit re-verifies all 56 instantiations (56/56 pass).
  \item \textbf{Original and mutant are scanned under identical conditions}~--- same invocations, pinned versions, content-pinned rule packs, on both sides of every pair (\code{environment\_pins.json}, \code{semgrep\_pack\_pins.json}).
  \item \textbf{Raw outputs are published, not summarized}~--- Table~S12 reports per-analyzer raw counts on both sides of all 52 pairs and the scan JSONs are archived, so ``hundreds of warnings yet zero detections'' is checkable arithmetic: the warning streams are literally identical on originals and mutants, and mutation added nothing that survived adjudication.
  \item \textbf{Every apparently-new warning is adjudicated by hand against pre-stated criteria} (same rule; construct present in both versions; displacement equal to the edit's line delta; target not the mutated control); all six loose-policy candidates fail them as detections, and the re-derivations are released (\code{real\_raw\_findings\_audit.json}).
  \item \textbf{Mutant selection is analyzer-blind}, so the zero cannot be an exclusion artifact: the only acceptance gate is the oracle; the four exclusions are equivalence cases with mechanically established reasons; no mutant was removed, retained, or reshaped because an analyzer did or did not detect it.
\end{itemize}

\subsection{Attribution-ladder sensitivity and the line-shift artifacts}\label{sec:results-ladder}

The per-file pass runs with baseline subtraction, which raises an attribution question: analyzers might warn at the \emph{effect} of the mutation rather than at the mutated site, with strict matching hiding real detections. Table~S24 answers this with an attribution ladder from strict to loose plus manual review of every alert the loosest policy would count. Across all 52 mutants and all six per-file analyzers, exactly \textbf{six} new warnings exist under the loosest policy, on four mutants~--- and manual review shows \emph{every one} to be a line-shift artifact of a warning already present in the original file: \textbf{R05} (the removed refusal statement deleted one executable line, shifting the pre-existing object-injection warning $249{\rightarrow}248$); \textbf{R31} (removing two \code{SHORT\_ALIASES} entries shifted three warnings up by three lines); \textbf{R37} (one deleted line, $57{\rightarrow}56$); \textbf{R43} (one added line, $1275{\rightarrow}1276$). All six come from a single rule (eslint-plugin-security's \code{detect-object-injection}) on constructs flagged identically in the corresponding originals, never on the mutated control. The naive (rule, line) subtraction misclassifies such shifted warnings as ``new''; the adjudicated truth is that the warning stream is unchanged, and the ladder reports all six so no result depends on the strict policy alone. Without this adjudication, a file-level score would have read 7.7\% instead of zero~--- an unbounded relative error produced by a one-line bookkeeping effect.

\subsection{Whole-tree attribution and the rule-capability audit}\label{sec:results-capability}

\textbf{Whole-tree attribution.} The per-file protocol leaves one disclosed gap: an analyzer that sees the entire source could in principle fire an alert in some other file, at the mutation's effect rather than its site. The whole-tree Semgrep pass closes this for one analyzer: one scan of each of the 11 original trees and each of the 52 mutant trees (rebuilt from pinned commits and released patches; every patch old-string verified to occur exactly once), with baseline subtraction by (rule, path, line) and three attribution policies. The result: \textbf{zero new findings across all 52 mutants}~--- not at the mutated sites, not in the mutated files, not in any other file of any tree (\code{semgrep\_real.json}). Because ``zero findings'' could be a harness artifact, the pipeline is validated with a positive control: injecting a deliberately detectable construct into a copy of the DesktopCommander tree produces exactly the expected new finding, attributed at the correct file and line, through the identical code path.

\textbf{Rule-capability audit.} A zero-detection result is interpretable only if the evaluated rules \emph{can} detect the relevant pattern classes at all. Nine classic, textbook-recognizable vulnerability patterns (\code{child\_process.exec} of user input and string-concatenated SQL, an AWS-style credential literal, a non-literal fs path, an \code{http.get} of a user-controlled URL in JavaScript/TypeScript; \code{eval} of user input, \code{subprocess} with \code{shell=True}, f-string SQL, and a B105-shaped hardcoded password in Python) were injected into small control files and scanned with the \emph{identical} Semgrep invocation (same version, same 14 packs, same flags). Table~\ref{tab:capability} reports the outcome: the invocation is live~--- the \code{child\_process.exec}, \code{eval}, \code{shell=True}, and f-string SQL controls all fire~--- and the negatives within the classic-pattern space are equally informative (in this registry snapshot the configuration does not flag string-concatenated SQL in JavaScript, credential literals, non-literal paths, user-controlled \code{http.get}, or B105-shaped passwords), so any claim about what ``Semgrep finds'' is scoped to the evaluated configuration, not the tool in general. Together with the baseline-engagement statistic (75 findings from 10 distinct rules on the 11 unmutated trees~--- the rules engage this exact code), the zero's exact scope is: \emph{no rule in the evaluated configuration fired a new alert on any of the 52 oracle-validated control mutations; the same configuration fires on classic patterns when they are present; the mutations do not create classic patterns; and no published rule in the packs models MCP-context control semantics.} The zero is thus the joint product of a rule-coverage gap and a structural limitation of pattern- and sink-based analysis~--- detecting the \emph{enforcement} of a control rather than its presence~--- and not evidence that static analysis is inherently incapable. The custom MCP-aware rules and taint models it motivates are what the enhanced evaluation of Section~\ref{sec:enhanced} builds.

\begin{table*}[!tp]
\centering
\caption{Rule-capability controls for the Semgrep configuration (classic patterns through the identical invocation used on the real corpus).}
\label{tab:capability}
\footnotesize
\setlength{\tabcolsep}{4pt}
\begin{tabularx}{\textwidth}{@{}ll>{\raggedright\arraybackslash}X >{\raggedright\arraybackslash}p{3.4cm} >{\raggedright\arraybackslash}p{3.3cm}@{}}
\toprule
Control & Lang. & Weakness class & Rules fired & Capability \\
\midrule
C01 & js/ts & OS command injection (child\_process.exec of user input) & detect-child-process & confirmed \\
C02 & js/ts & SQL injection (string-concatenated query) &~--- & not covered in this configuration \\
C03 & js/ts & Hardcoded AWS-style credential literal &~--- & not covered in this configuration \\
C04 & js/ts & Non-literal filesystem path (path.join + readFileSync) &~--- & not covered in this configuration \\
C09 & js/ts & http.get of user-controlled URL (SSRF shape) &~--- & not covered in this configuration \\
C05 & py & eval() of user input & B307, eval-detected & confirmed \\
C06 & py & subprocess with shell=True & B404, B602, subprocess-shell-true & confirmed \\
C07 & py & SQL injection (f-string query) & B608, formatted-sql-query & confirmed \\
C08 & py & Hardcoded password (B105 shape) &~--- & not covered in this configuration \\
\bottomrule
\end{tabularx}
\end{table*}

\subsection{Composition and policy sensitivity}\label{sec:results-sensitivity}

\textbf{Attribution policy.} Re-running the D1 harness under four attribution policies moves the synthetic union between 12.2\% and 20.4\% (Table~S20a); the main protocol and the loosest policy coincide at 20.4\% because all matching findings cluster at the mutated sites. Every published number states its attribution policy; the artifact exposes it as a parameter. On D2 the adjudicated truth is zero under every policy from strict site-level to loose file-level.

\textbf{Family composition.} Removing one D1 family shifts the union as follows: without INJ it falls to 17.1\% (the highest-detection family leaves); without PRT it rises to 24.4\% (the zero-detection family leaves); without AUTH/AZ/SCH it stays at 19.4--20.5\% (Table~S20b). Family composition is a first-order determinant of headline numbers~--- the reason per-family reporting is mandatory throughout.

\textbf{Protocol-version dependence.} The 21 core operators are classified against the 2025-06-18 and 2026-07-28 protocol revisions with the extended-threat results (Section~\ref{sec:extended}, Table~\ref{tab:version}): sixteen are version-independent (application-logic controls), three have their enforcement mechanism relocated (SCH-02, PRT-01, PRT-02), and two remain and grow more relevant (PRT-03 replay; PRT-04 registry drift under cacheable \code{tools/list}); the classification is conceptual~--- the experiments ran on the 2025-06-18 profile. Cross-language matched-pair results are reported in Appendix~\ref{app:supp} (Table~S19) and are directional: each analyzer is language-bound, so the comparison is between different tools on matched properties.

\subsection{RQ2 summary}
The baseline boundary is a two-level measurement. On D1~--- the corpus the baselines were tuned for~--- the union detects 20.4\%, with detection concentrated in pattern-shaped families and zero on protocol-state mutants. On D2~--- real servers, held out, every mutant oracle-proven and human-validated~--- the same instruments plus three further real tools detect none of 52, under every attribution policy, per-file and whole-tree, with capability controls proving the configuration fires when the patterns it models are present. The zero is a scoped transfer boundary, not a general impossibility claim. The question it leaves open is \emph{which} missing capability explains it; the two candidates, MCP-aware rules and interfile dataflow, are what the next section builds and measures.

\section{Enhanced Static Analysis Evaluation}\label{sec:enhanced}

The baseline boundary named two candidate explanations it could not separate: the battery contained no dataflow engine, and it contained no MCP-aware rules. This section builds both capabilities as calibrated, content-pinned instruments, re-runs the baseline battery as a same-date control, and answers RQ3 on the identical D2 corpus under the identical attribution ladder. Sections~\ref{sec:baseline} and~\ref{sec:enhanced} are thus two arms of one experimental protocol, not two studies: same mutants, same oracle, same definitions, same date. \emph{Both enhanced instruments were developed by the same team that designed the mutation operators.} This authorship affinity may favor the enhanced instruments, whose rules can be inadvertently sensitive to patterns in mutants their own authors wrote, making the observed detection rate potentially optimistic. Three safeguards limit that affinity: the paired same-date control design, the residue-tier analysis whose labels are assigned from patch texts alone (Section~\ref{sec:explain}), and the public release of every mutant, rule, and raw scan for third-party re-runs; the out-of-sample campaigns of Section~\ref{sec:extended} additionally use trees the instrument builders never saw.

\subsection{The MCP-aware Semgrep rule pack}\label{sec:battery-pack}
The capability audit (Section~\ref{sec:results-capability}) showed that registry rules model classic shapes, not MCP dispatch semantics: a neutralized containment check, a doctored tool description, or a comparator accepting a magic token are all invisible to the evaluated packs. The MCP-aware pack closes that gap at the level Semgrep can express: \textbf{12 content-pinned rules in six groups}~--- (i)~dispatch guards: forced boolean literals in guard conditions (\code{MCP-001}); (ii)~URL validation: dynamically constructed request URLs reaching network calls (\code{MCP-004}/\code{MCP-005}); (iii)~token comparison: weak comparisons against string literals (\code{MCP-011}); (iv)~crypto misuse: JWT \code{alg=none} acceptance (\code{MCP-010}) and disabled TLS verification (\code{MCP-009}); (v)~manifest integrity: floated dependency pins (\code{MCP-006}); and (vi)~output hygiene: magic-bypass comparators (\code{MCP-002}) and secrets in logs (\code{MCP-012})~--- each with a Python variant where required, and summarized against the CodeQL arm in Table~\ref{tab:packcompare}. Every rule is calibrated against 18 deliberately vulnerable control snippets drawn from the catalog semantics, one per rule form: each control must fire its intended rule~--- and only that rule~--- before the pack is allowed near the corpus (per-rule inventory in Table~S5, Appendix~\ref{app:supp}).

%% Compact comparison of the two enhanced arms; per-rule and per-query
%% inventories remain Tables S5 and S6 in the appendix.
\begin{table}[!t]
\centering
\caption{The two enhanced arms at a glance. Both packs were rebuilt from written specifications, content-pinned, and calibrated against positive controls before any corpus scan; the full per-rule and per-query inventories are Tables~S5 and~S6 (Appendix~\ref{app:supp}).}
\label{tab:packcompare}
\footnotesize
\setlength{\tabcolsep}{4pt}
\begin{tabularx}{\textwidth}{@{}l >{\raggedright\arraybackslash}p{5.0cm} >{\raggedright\arraybackslash}X@{}}
\toprule
 & Semgrep pack (v2.1) & CodeQL pack (v2.1) \\
\midrule
Analysis type & pattern-based; per-file and whole-tree & syntactic queries + interfile whole-program taint tracking \\
Size & 12 rules in six groups (JS/TS + Python variants) & 13 queries in two groups (9 JS, 4 PY) + 1 disclosed debug helper \\
Languages & JavaScript/TypeScript, Python natively & JavaScript/TypeScript, Python natively \\
Interfile dataflow & no & yes (dispatch-boundary sources to command/path/network sinks) \\
Calibration & 18 deliberately vulnerable control snippets, one per rule form, each firing its intended rule only & per-query positive controls + per-query engagement on unmutated trees \\
Primary target & MCP-specific code shapes: dead guards, magic comparators, weak tokens, JWT/TLS misuse, manifest pins, secrets in logs & interfile flows + dead-guard literals (compositional split disclosed) \\
\bottomrule
\end{tabularx}
\end{table}

\subsection{The CodeQL query pack}\label{sec:battery-codeql}
CodeQL (CLI 2.27.6, free for open-source research~\cite{codeql}) supplies what no per-file engine in the baseline battery had: interfile, whole-program taint tracking. The pack contains \textbf{13 queries}~--- nine JavaScript, four Python~--- in two groups, plus one disclosed debug helper (full inventory in Tables~S5 and~S6, Appendix~\ref{app:supp}). \emph{Taint queries} model the MCP-specific source~--- tool-input parameters flowing from the dispatch boundary~--- to command, path, and network sinks, plus TLS-verification disabling in both languages. \emph{Dead-guard queries} (\code{mcp/js/dead-guard}, \code{mcp/py/dead-guard}) encode the same forced-boolean-literal residue as the Semgrep rule, with one calibrated difference stated up front: the CodeQL dead-guard matches a literal conjoined into a guard (either operand position, with a non-literal conjunct), while bare boolean-literal guards are the Semgrep rule's territory; the two forms partition the idiom family, which is what makes the packs' one-mutant overlap an instrument fact rather than a coincidence. The debug helper (\code{dbg/magic}) is retained in the artifact for provenance, ran with the corpus scans, and produced zero findings on every corpus tree. A pack-composition asymmetry is disclosed: the JavaScript side carries magic-bypass, weak-token, JWT, and secret-in-log queries with no Python counterparts, so Python comparators are reachable only by the Semgrep rules~--- a fact that matters when reading the extension-cohort results (Section~\ref{sec:extended}). Extraction runs natively on TypeScript and Python trees, and per-query positive controls plus per-query engagement on unmutated trees precede any corpus claim.

\subsection{Taint sensitivity: verifying the flows the queries are credited with}\label{sec:battery-taint}
The claim that interfile taint analysis contributes \emph{zero} strict detections is only meaningful if the taint queries genuinely \emph{can} detect MCP-shaped interfile flows; otherwise the zero would be an artifact of our own source/sink modeling. A controlled scenario suite (two languages $\times$ four scenario classes, all multi-file, all under the identical extraction and query configuration) verifies it: \emph{direct interfile flow} (a dispatch-boundary tool input in one file reaches a sink in a second file) and \emph{multi-hop interfile flow} (the input crosses three files and two intermediary functions) are both detected in both languages; a \emph{validated flow} (the tainted value only selects a constant from a fixed allowlist; the constant, not the input, reaches the sink~--- the canonical safe-dispatch pattern) produces zero findings, verifying selectivity; and a \emph{guard pair} (an identical flow policed by a runtime guard, scanned as an original/mutant pair in which the mutation neutralizes the guard with the boolean-literal idiom) reproduces the corpus mechanism in miniature: the taint finding is identical on both sides and subtracts to zero, while only the dead-guard query reacts to the mutation (summarized in Table~\ref{tab:taintcap}; full per-scenario record with fired queries and file:line in Table~S16 and Figure~S1, Appendix~\ref{app:supp}). One modeling boundary is disclosed from the same suite: a flow that enters a sink through the receiver of a method call is outside the argument-position sink model and is not detected~--- a caveat that travels with the taint-zero claim.

%% Compact summary of the interfile taint-sensitivity suite; the full
%% per-scenario record (fired queries with file:line) stays in the appendix.
\begin{table}[!t]
\centering
\caption{The interfile taint-sensitivity suite in summary (both languages; full per-scenario record with fired queries and file:line in Table~S16 and Figure~S1, Appendix~\ref{app:supp}).}
\label{tab:taintcap}
\footnotesize
\setlength{\tabcolsep}{4pt}
\begin{tabularx}{\textwidth}{@{}>{\raggedright\arraybackslash}X >{\raggedright\arraybackslash}p{2.0cm} >{\raggedright\arraybackslash}p{2.0cm} >{\raggedright\arraybackslash}X@{}}
\toprule
Scenario class & JS & PY & Verdict \\
\midrule
Direct interfile flow & detected & detected & capability confirmed \\
Multi-hop interfile flow & detected & detected & capability confirmed \\
Validated (allowlist-constant) flow & silent & silent & selectivity confirmed \\
Guard-pair: original vs.\ neutralized & taint identical; only the dead-guard reacts & taint identical; only the dead-guard reacts & corpus mechanism reproduced in miniature \\
Receiver-position flow & -- & not detected & sink-model boundary disclosed \\
\bottomrule
\end{tabularx}
\end{table}

\subsection{Control re-run, content drift, and instrument provenance}\label{sec:battery-control}
The seven-analyzer baseline battery is re-run rather than archived: the registry Semgrep configuration is re-fetched and re-scanned on the same date as the enhanced arms. Same-date scanning licenses the delta language~--- same mutants, same ladder, same date~--- and doubles as a drift measurement: the registry packs are re-fetched and compared rule by rule against the sha256 pins recorded three days earlier (2026-12-11). \textbf{18 of 1{,}484 pinned rules changed content in three days}, all cryptography key-size and SSL-version rules, without any pack version changing; the measurement was independently repeated at the re-measurement date, and the changed-rule list is archived. No changed rule affects any site-level verdict~--- but the hazard is concrete: a pack \emph{name} is not a reproducibility unit on a days-scale horizon; the per-rule sha256 pin is. 

One provenance event must be disclosed: an audit of the surviving artifact found that the first-version rule and query sources of both enhanced arms, along with their per-mutant raw scans, had been lost, and their numbers were adjudication-backed summaries. The revision therefore rebuilt both instruments from their written specifications under three enforced rules: specification fidelity (the pack encodes the archived rule taxonomy and calibration sets), controls before corpus (18/18 per-rule controls pass before any corpus scan), and corpus re-instantiation from archived patches (the 52 trees rebuilt from pinned upstream commits with byte-level verification of every patch window). The rebuild reproduces the adjudicated primary endpoint exactly~--- the same strict detection sets, zero divergence~--- and every number in this paper for the enhanced arms is the raw re-measurement. The same audit found that the wave-1 and extension cohorts had never been measured raw; the W1-R re-instantiation campaign closes that gap with re-authored patches at the archived sites, byte-recorded trees, and four-arm rescans (Section~\ref{sec:explain}). This experience illustrates a broader reproducibility concern: reported results are only as verifiable as the underlying raw outputs.

\subsection{The head-to-head on the frozen 52}\label{sec:results-headtohead}

\begin{table*}[!tp]
\centering
\caption{The primary endpoint: head-to-head on the same 52 oracle-validated D2 mutants, identical attribution ladder (strict site-level after baseline subtraction), same-date scans (2026-12-14 re-measurement). The baseline rows are the baseline battery of Section~\ref{sec:analyzers}; every enhanced arm is the raw re-measurement. Exact $=$ two-sided 95\% Clopper--Pearson (preserved driver); clustered $=$ server-clustered bootstrap (10{,}000 resamples, seed 20261210), re-derived from the raw record.}
\label{tab:headtohead}
\scriptsize
\setlength{\tabcolsep}{4pt}
%% M10 head-to-head, raw-backed (M9 corrections + v2.1 re-measurement).
%% Independence revision: baseline rows cite the prior measurement; exact 95\% CI
%% recomputed with the standard two-sided Clopper-Pearson form by the preserved
%% driver (scripts/paper2_exact_stats.py) -- the draft's upper bounds used an
%% anti-conservative beta quantile variant and are superseded; clustered
%% intervals re-derived from the raw per-mutant record and reproduce the
%% artifact values exactly; ladder column now uses the raw-subtraction counts
%% of the v2.1 re-measurement (the draft's CodeQL 9/26 and union 24/50 were
%% stale M8 shift-inclusive values, superseded).
\begin{tabularx}{\textwidth}{@{}>{\hsize=1.154\hsize\RaggedRight\arraybackslash}Xrr>{\hsize=0.667\hsize\RaggedRight\arraybackslash}X>{\hsize=0.764\hsize\RaggedRight\arraybackslash}X>{\hsize=1.415\hsize\RaggedRight\arraybackslash}X@{}}
\toprule
\textbf{Arm (52 real-server corpus mutants)} & \textbf{Strict} & \textbf{Rate} & \textbf{Exact 95\% CI} & \textbf{Clustered 95\% CI} & \textbf{Ladder strict/file/tree} \\
\midrule
Baseline battery, control re-run (Section~\ref{sec:analyzers}) & 0/52 & 0.0\% & $[0.0, 6.8]$ & $[0.0, 0.0]$ & 0 / 4 / 4 (published) \\
Baseline battery, control re-run (this study, same date) & 0/52 & 0.0\% & $[0.0, 6.8]$ & $[0.0, 0.0]$ & 0 / 4 / 4 (reproduced) \\
\addlinespace
MCP-aware Semgrep pack v2.1 (12 rules, sha256-pinned; raw re-measurement) & 10/52 & 19.2\% & $[9.6, 32.5]$ & $[7.7, 36.4]$ & 10 / 10 / 10 \\
CodeQL pack v2.1 (9 JS + 4 PY shipped queries, CLI 2.27.6; raw re-measurement) & 5/52 & 9.6\% & $[3.2, 21.0]$ & $[2.5, 18.2]$ & 5 / 5 / 5 \\
\textbf{Union of both MCP-aware arms} & \textbf{14/52} & \textbf{26.9\%} & $\mathbf{[15.6, 41.0]}$ & $\mathbf{[14.3, 43.2]}$ & \textbf{14 / 14 / 14} \\
\bottomrule
\end{tabularx}

\vspace{2pt}
\raggedright\scriptsize
Paired design: the same 52 mutants are scored by every arm, so the pre-declared comparison is the exact McNemar test on discordant pairs (14 new-only, 0 control-only): union vs.\ control $p=1.22\times10^{-4}$; Semgrep arm vs.\ control $p=1.95\times10^{-3}$; CodeQL arm vs.\ control $p=0.0625$ (not significant at $\alpha=0.05$). Fisher's exact test is retained as a supplementary analysis ($p=4.4\times10^{-5}$, union). The two baseline rows are distinct records, not a duplication: the first cites the original D2 measurement (Section~\ref{sec:results-d2}), the second is the same-date control re-run; their agreement is the replication reported in Section~\ref{sec:results-headtohead}. Exact $=$ two-sided 95\% Clopper--Pearson intervals computed from the raw counts by the preserved driver; clustered $=$ server-clustered bootstrap (10{,}000 resamples, seed 20261210), re-derived from the per-mutant raw record. The Semgrep v2.1 row is measured with the rebuilt pack (v1.0 sources lost; sha256 of the v2.1 pack is pinned in the artifact) after 18/18 per-rule positive controls; it reproduces the adjudicated strict set exactly, with zero per-mutant divergence. All file/tree ladder columns use raw (rule, path, line) subtraction semantics measured by the v2.1 re-measurement; shift-inclusive counts that mix line-shift artifacts into the tally are superseded by these measured values (Table~S21); the strict column is unchanged in substance.

\end{table*}

\begin{figure*}[!tp]
\centering
\includegraphics[width=0.80\textwidth]{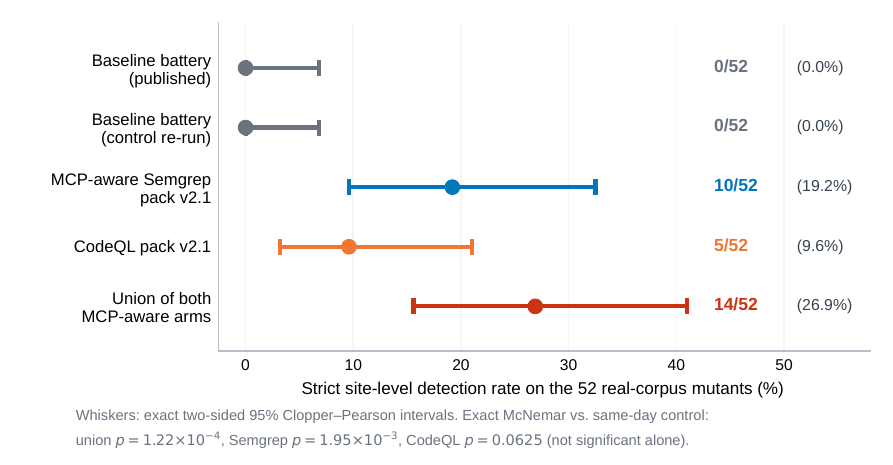}
\caption{Strict site-level detection on the 52 D2 mutants per arm, with exact two-sided 95\% Clopper--Pearson intervals. The baseline battery (control re-run) reproduces the zero-detection boundary; the two MCP-aware arms recover 19.2\% and 9.6\%; the union recovers 26.9\% with a one-mutant overlap (Figure~\ref{fig:codeqlsplit}b).}
\label{fig:headtohead}
\end{figure*}

Table~\ref{tab:headtohead} and Figure~\ref{fig:headtohead} present the head-to-head.

\textbf{The control re-run reproduces the boundary.} The baseline battery detects 0/52 at the strict site level, exactly as in Section~\ref{sec:results-d2}. The replication is byte-level where it can be: the per-file arm reproduces the archived six new warnings on the same four mutants (all adjudicated line-shift artifacts), and the whole-tree registry arm produces zero new findings on all 52 mutants at every ladder level while engaging the unmutated trees (75 baseline findings across the 11 base trees from 10 distinct rules).

\textbf{MCP-aware rules recover 14/52, and the paired statistics bound the claim.} The Semgrep pack strict-detects 10/52 (19.2\%, exact 95\% CI $[9.6, 32.5]$, clustered $[7.7, 36.4]$); the CodeQL pack 5/52 (9.6\%, $[3.2, 21.0]$, clustered $[2.5, 18.2]$); the union 14/52 (26.9\%, $[15.6, 41.0]$, clustered $[14.3, 43.2]$). Because the same 52 mutants are scored by the control and every arm, the pre-declared comparison is the paired one: exact McNemar on the discordant pairs (14 detected only by the union, 0 only by the control) gives $p=1.22\times10^{-4}$ for the union and $p=1.95\times10^{-3}$ for the Semgrep arm alone, but $p=0.0625$ for the CodeQL arm alone, which is \emph{not} significant at $\alpha=0.05$. The union delta is statistically unambiguous, the syntactic pack carries it, and the CodeQL pack's five detections do not by themselves clear the significance bar on a 52-mutant corpus. For calibration, the same study measured a 20.4\% union on D1: the enhanced arms bring the real-corpus rate into the neighborhood of the development-corpus rate~--- but by a different mechanism, as the decomposition below shows.

\begin{figure*}[!tp]
\centering
\includegraphics[width=0.90\textwidth]{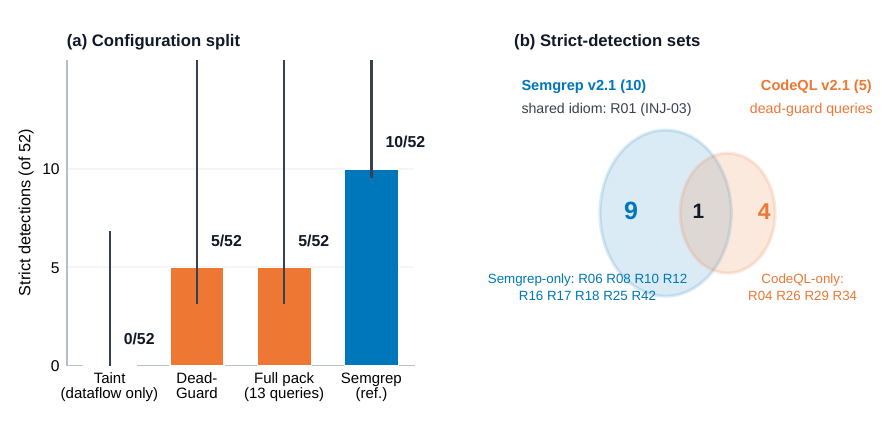}
\caption{(a)~Strict detections per CodeQL configuration (whiskers: exact two-sided 95\% Clopper--Pearson intervals; the Semgrep pack shown for reference): the interfile taint queries contribute zero. (b)~The two arms' strict-detection sets intersect in exactly one mutant (R01); the near-complementary coverage is an instrument fact (Section~\ref{sec:explain}).}
\label{fig:codeqlsplit}
\end{figure*}

\textbf{The dataflow explanation and the semantic explanation separate.} The central question of the intervention is \emph{which} missing capability explains the baseline zero. Table~\ref{tab:codeqlsplit} and Figure~\ref{fig:codeqlsplit} answer it from the per-query raw record: the taint queries~--- tool-input parameters flowing to command, path, and network sinks, with passing capability controls~--- produce \emph{zero} strict detections on the 52; all five CodeQL detections are the two dead-guard queries (\code{mcp/js/dead-guard}: R01, R04, R26, R29; \code{mcp/py/dead-guard}: R34), the same idiom the syntactic pack catches. An earlier attribution of these five detections to the taint pack is hereby withdrawn; the taint queries' interfile capability is verified independently by the scenario suite. The per-mutant subtraction record grounds the mechanism: on \textbf{50 of 52} mutants the taint queries' whole-tree output is \emph{identical} on base and mutant; on the remaining two the only difference is a single baseline finding displaced by the single-hunk edit; and the modeled flows exist in this code (80 raw taint findings on the unmutated trees, nine mutation-site files among them). A dead-guard neutralization removes the \emph{decision} policing a flow, not the flow itself, so both sides of every pair carry the same findings and baseline subtraction cancels them (Table~S17). Scoped to the evaluated mutants and configurations, the primary limitation was the absence of MCP-specific control semantics, not the lack of interfile dataflow capability: an interfile engine without control semantics does not move the boundary.

\begin{table*}[!tp]
\centering
\caption{The CodeQL three-configuration split (raw-backed by the re-measurement; per-tree SARIF preserved). The taint queries contribute zero strict detections; all five detections are the dead-guard queries. The taint queries' interfile capability is verified independently by the scenario suite of Section~\ref{sec:battery-taint} (Table~S16).}
\label{tab:codeqlsplit}
\scriptsize
\setlength{\tabcolsep}{4pt}
%% M10: CodeQL three-configuration split, raw-backed by the v2.1
%% query-pack re-measurement (per-tree SARIF preserved). Rebuilt to match
%% the v2.3 rendered record (taint-suite capability reference).
\begin{tabularx}{\textwidth}{@{}>{\hsize=1.143\hsize\RaggedRight\arraybackslash}Xr>{\hsize=0.536\hsize\RaggedRight\arraybackslash}X>{\hsize=0.750\hsize\RaggedRight\arraybackslash}X>{\hsize=1.571\hsize\RaggedRight\arraybackslash}X@{}}
\toprule
\textbf{Configuration} & \textbf{Strict} & \textbf{Rate} & \textbf{Exact 95\% CI} & \textbf{Queries} \\
\midrule
CodeQL-Taint (interfile dataflow only) & 0/52 & 0.0\% & $[0.0, 6.8]$ & taint suite, both languages (5 queries; supplementary material) \\
CodeQL-DeadGuard (dead-guard queries only) & 5/52 & 9.6\% & $[3.2, 21.0]$ & \code{mcp/js/dead-guard}, \code{mcp/py/dead-guard} \\
CodeQL-Full (pack as shipped) & 5/52 & 9.6\% & $[3.2, 21.0]$ & 13 shipped queries (9 JS + 4 PY) \\
\midrule
MCP-aware Semgrep pack v2.1 (reference) & 10/52 & 19.2\% & $[9.6, 32.5]$ & 12 rules, content-pinned \\
\bottomrule
\end{tabularx}

\vspace{2pt}
\raggedright\scriptsize
Detected mutants (re-measurement): DeadGuard $=$ R01, R04, R26, R29, R34; the Semgrep pack $=$ R01, R06, R08, R10, R12, R16, R17, R18, R25, R42; intersection $=$ R01. Provenance: raw per-tree SARIF for all 63 trees (11 originals $+$ 52 mutants) is preserved in the artifact; the split is computed from the SARIF rule IDs, not from adjudicated summaries. The dead-guard queries encode the literal-in-conjunction form (either operand position, non-literal conjunct) and deliberately exclude bare-literal guards, which are the Semgrep \code{MCP-001} rules' territory; that calibration is what reproduces the overlap structure (one shared mutant, near-complementary coverage). Exact McNemar vs.\ the same-date control: DeadGuard/Full alone $p=0.0625$; the union with the Semgrep arm $p=1.22\times10^{-4}$. The taint queries' interfile capability is verified independently by the scenario suite of Section~\ref{sec:battery-taint} (Table~S16), so the zero in the first row reads as a property of the mutants, not of the source/sink model. Zero divergence from the adjudicated set.

\end{table*}

\subsection{False-positive profiles: what the strict ladder is worth}\label{sec:results-fp}
What do the enhanced packs do on \emph{original} code? Table~\ref{tab:fp} adjudicates all 168 pattern-level findings of the Semgrep pack on the 11 unmutated trees, line by line; Table~S18 does the same for the CodeQL pack's 80 raw findings.

\begin{table*}[!tp]
\centering
\caption{FP evaluation of the MCP-aware Semgrep pack on the 11 unmutated trees: every finding adjudicated line by line. Detection Rate (strict, mutants) $=$ 10/52 $=$ 19.2\% $[9.6, 32.5]$; False-Discovery Proportion among raw findings (originals) $=$ 158/168 $=$ 94.0\% (98.2\% if the seven demo-context findings are counted as false positives); precision among raw findings $=$ 3/168 $=$ 1.8\%. No false strict-level attributions were observed under the evaluated attribution policy and corpus.}
\label{tab:fp}
\scriptsize
\setlength{\tabcolsep}{4pt}
%% FP evaluation on the unmutated corpus (rebuilt to match the v2.3 rendered record).
\begin{tabularx}{\textwidth}{@{}>{\hsize=0.789\hsize\RaggedRight\arraybackslash}Xrrrr>{\hsize=1.211\hsize\RaggedRight\arraybackslash}X@{}}
\toprule
\textbf{Rule group} & \textbf{Raw findings} & \textbf{Confirmed} & \textbf{Demo-ctx} & \textbf{FP} & \textbf{Dominant FP mechanism} \\
\midrule
Dead-guard & 17 & 0 & 0 & 17 & single-use flag folded to \code{false} by constant propagation \\
URL validation & 0 & 0 & 0 & 0 & -- \\
Token comparison & 9 & 0 & 0 & 9 & name collision (shell tokens, \code{typeof} checks) \\
Crypto misuse & 3 & 3 & 0 & 0 & -- (three \code{rejectUnauthorized: false} sites in production drivers) \\
Manifest integrity & 124 & 0 & 0 & 124 & ranged dependency declarations (policy noise by design) \\
Output hygiene & 15 & 0 & 7 & 8 & credentials printed by demo scripts; fixed-string mentions \\
\midrule
\textbf{Pack total} & \textbf{168} & \textbf{3} & \textbf{7} & \textbf{158} & \\
\bottomrule
\end{tabularx}

\vspace{2pt}
\raggedright\scriptsize
Pattern-level raw findings of pack v2.1 on the 11 unmutated trees, adjudicated line by line. Metrics (definitions fixed before adjudication): Detection Rate (strict, mutants) $=$ 10/52 $=$ 19.2\% $[9.6, 32.5]$; False-Discovery Proportion among raw findings (originals) $=$ 158/168 $=$ 94.0\% (98.2\% if the seven demo-context findings are counted as FP); precision among raw findings $=$ 3/168 $=$ 1.8\% (denominator: all 168 raw findings); per-family Mutation Detection Rates in the text. A conventional false-positive rate (FP/(FP $+$ TN)) is not reported: a findings-level adjudication pass defines no negative class (TN), and we do not import one. The three crypto findings are confirmed insecure configurations in unmutated production code~--- true issues, but labeling them ``true positives'' would assert a labeled negative class this pass does not establish. The pack is a residue detector: nearly all noise on clean code, and no false strict-level attributions were observed under the evaluated attribution policy and corpus after baseline subtraction and site adjudication~--- the attribution ladder is what makes a noisy pattern instrument usable, and this table is the quantified argument for that design choice.\par

\end{table*}

\begin{figure*}[!tp]
\centering
\includegraphics[width=0.85\textwidth]{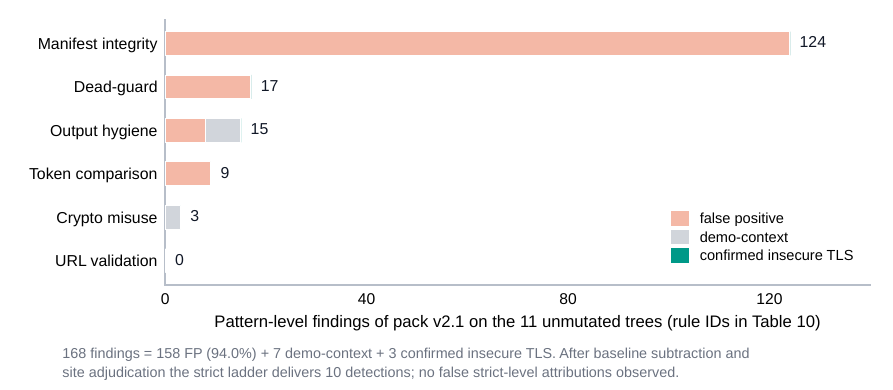}
\caption{Pattern-level noise profile of the MCP-aware pack on the 11 unmutated trees (168 findings adjudicated line by line). Nearly all raw findings are false positives~--- dominated by ranged-dependency policy noise and constant-propagation folds~--- with three confirmed insecure TLS configurations; after baseline subtraction and site adjudication the strict ladder converts the same instrument into 10 detections with no false strict-level attributions.}
\label{fig:fp}
\end{figure*}

The Semgrep pack is nearly all noise at the syntactic level: 158 of 168 findings are adjudicated false (the unmutated line, read against its pinned commit, contains no security issue the rule reports), a false-discovery proportion of 94.0\% dominated by the manifest rule's 124 ranged-dependency hits (policy noise by design) and by 17 hits where constant propagation folds a single-use flag idiom into a bare \code{if (false)}, the dead-guard shape in innocent code. The noise is not uniform: the crypto group carries the only genuine findings~--- three \code{rejectUnauthorized: false} sites in production drivers~--- reported as \emph{confirmed insecure configurations}. The CodeQL pack's profile is quantitatively similar (96.2\% among 80 raw findings; dead-guard queries silent on unmutated code) and qualitatively different: dataflow-model noise on real flows (receiver-unchecked name collisions such as \code{RegExp.exec}; documented tool functions; and 55 guard-not-modeled flows~--- the originals' own validation policing exactly the edges the corpus mutates), with its three TLS findings being the same three confirmed configurations~--- cross-tool agreement on the only true class either pack finds. The result that matters most for methodology is that \emph{zero} raw findings produce a false attribution at the strict level, because the ladder subtracts each arm's baseline per \code{(rule, path, line)} and requires the surviving finding to sit at the mutation site. A pattern-level instrument with 94\% false discoveries on clean code becomes usable under the attribution discipline~--- 10 detections, all adjudicated correct~--- while any evaluation scoring the pack by raw findings would call a 1.8\%-precision instrument a failure, and any deployment without baseline subtraction would drown its users. Two caveats bound the numbers: 11 trees (a property of this corpus, not the ecosystem), and a false-discovery proportion among findings is not a conventional false-positive rate, which would require a defined negative class.

\subsection{RQ3 summary}
The intervention moved the boundary from 0/52 to 14/52 (26.9\%), and the paired design makes the delta statistically unambiguous ($p=1.22\times10^{-4}$). The decomposition narrows the headline: the entire delta is carried by residue-anchored dead-guard detection~--- the Semgrep pack's ten and the CodeQL pack's five detections are variants of one syntactic idiom, and the interfile taint queries, whose cross-file capability is verified in controlled scenarios, contribute zero strict detections. The 26.9\% is real but representation-dependent in a way Section~\ref{sec:explain} quantifies, and the authorship-affinity bound (the pack writers wrote the mutants) is disclosed here and bounded there. What the head-to-head establishes is narrower and more useful than ``MCP-aware rules solve the problem'': \emph{the baseline zero was instrument-coverable, but the coverage concentrates on one code shape}, and the false-positive profile shows that even that coverage is usable only under strict attribution.

\section{Explaining Detection and Misses}\label{sec:explain}

Sections~\ref{sec:baseline} and~\ref{sec:enhanced} established \emph{how much} is detected. This section answers RQ4~--- \emph{why}: what the detected mutations have in common, what the missed ones lack, and whether the association is causal. The answer proceeds from observation (adjudication of every detection against its diff), to quantification (patch-derived residue tiers), to manipulation (a controlled experiment that rewrites the same oracle-confirmed violation in different representations).

\subsection{One pattern behind all fourteen detections}\label{sec:results-family}
\begin{figure*}[!tp]
\centering
\includegraphics[width=0.95\textwidth]{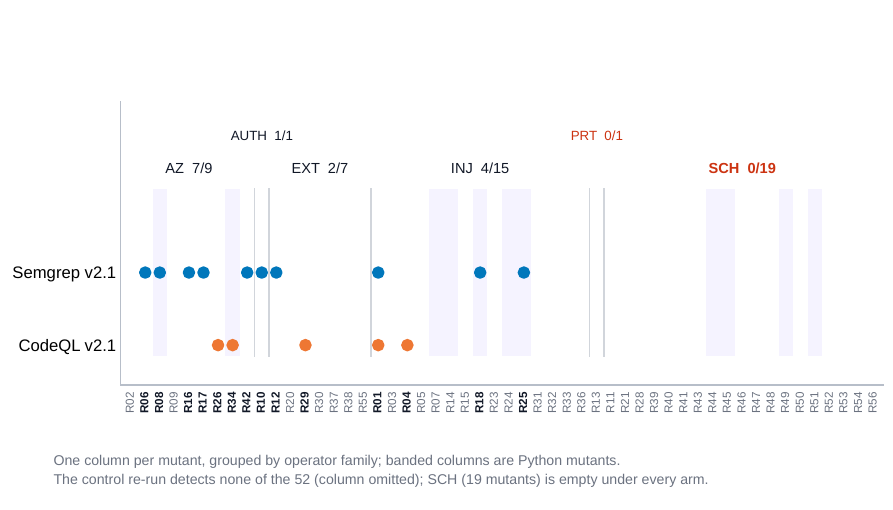}
\caption{Every strict detection on the frozen 52: one column per mutant, grouped by operator family (banded columns are Python mutants). Mutant IDs are shown for the 14 detected columns only (black: both arms; blue: Semgrep only; orange: CodeQL only). The control row is omitted (empty on all 52): every detection of both enhanced arms sits in the dead-guard-fingerprinted columns, and the 19-mutant SCH family is empty under every arm.}
\label{fig:matrix}
\end{figure*}

Every strict detection on the frozen 52 was adjudicated rule by rule against the mutant's diff, and the raw re-measurement reproduces the adjudication from archived output; the complete per-mutant strict-attribution record for all 52 is Table~S3 (Appendix~\ref{app:supp}). All 14 strict detections~--- ten from the Semgrep pack, five from the CodeQL pack, one shared~--- correspond to variants of the same \textbf{dead-guard pattern family}: the mutation residue of a boolean literal forced into a guard condition (\code{if (!isAllowed \&\& false)}, \code{if (false)}, and language equivalents). The two instruments split the idiom family in a way the re-measurement makes precise: the Semgrep rules catch bare boolean-literal guards (nine mutants) and literals appended to an existing condition (R01), while the CodeQL dead-guard queries catch literals conjoined into a live expression from either position (R01 plus four mutants the Semgrep rules miss). The near-complementary coverage with a one-mutant overlap is therefore an \emph{instrument} fact~--- each engine sees the residue through its own syntactic lens~--- not a property of the mutants (Figure~\ref{fig:matrix} shows every detection in one view; the rule--mutant intersection table is Table~\ref{tab:rules}). This is not what the operators set out to test: the mutation operators are intended to neutralize the security control, and the boolean-literal idiom is only one of several ways to write that neutralization (others: comparison against a wider constant, reordered early returns, a mutated allow-list expression, a magic comparator value). The packs recover exactly the mutants whose neutralization happens to leave the fingerprint.

\begin{table*}[!htbp]
\centering
\caption{Rule--mutant adjudication of all 14 strict detections on the 52: every firing rule and every detected mutant, with operator family. The intersection is a single mutant (R01). Raw-backed by the re-measurement.}
\label{tab:rules}
\scriptsize
\setlength{\tabcolsep}{4pt}
%% Rule x mutant adjudication of all 14 strict detections on the 52
%% (rebuilt; raw-backed by the v2.1 re-measurement).
\begin{tabularx}{\textwidth}{@{}>{\hsize=0.535\hsize\RaggedRight\arraybackslash}X>{\hsize=1.296\hsize\RaggedRight\arraybackslash}X>{\hsize=1.239\hsize\RaggedRight\arraybackslash}X>{\hsize=0.930\hsize\RaggedRight\arraybackslash}X@{}}
\toprule
\textbf{Arm} & \textbf{Rule / query} & \textbf{Detected mutants} & \textbf{Operator families} \\
\midrule
MCP-aware pack & \code{MCP-001-dead-security-guard} ($+$\code{-py} variant) & R01 R06 R08 R10 R12 R16 R17 R18 R25 R42 (10) & INJ-03, AZ-04, AUTH-02, EXT-TOK-01, INJ-02 \\
CodeQL pack & \code{mcp/js/dead-guard}, \code{mcp/py/dead-guard} & R01 R04 R26 R29 R34 (5) & INJ-03, AZ-04, EXT-TOK-01 \\
\addlinespace
Intersection & dead-guard & R01 (1) & INJ-03 \\
\bottomrule
\end{tabularx}

\end{table*}

The per-family rates (Table~\ref{tab:family}) make the same point at the corpus level. The union detections concentrate in the families whose instantiations used the literal-fingerprint idiom: AZ 7/9 ($[40.0, 97.2]$), INJ 4/15 ($[7.8, 55.1]$), EXT 2/7 ($[3.7, 71.0]$), AUTH 1/1~--- while \textbf{SCH remains 0/19} ($[0.0, 17.6]$): no MCP-aware rule or taint query in either pack models schema- or manifest-level integrity as a \emph{code} property. The new-family rows (NET, SEC) are measured on D3 with measured-only denominators and are reported in Section~\ref{sec:extended}.

\begin{table*}[!htbp]
\centering
\caption{Per-family strict-detection rates on the 52 under the union of both enhanced arms (exact two-sided 95\% Clopper--Pearson; server-clustered bootstrap in parentheses).}
\label{tab:family}
\scriptsize
\setlength{\tabcolsep}{3pt}
%% Per-family strict-detection rates on the 52 (union) - exact Clopper-Pearson
%% CIs recomputed with the standard beta-ppf form by the preserved driver
%% (scripts/paper2_exact_stats.py); clustered intervals re-derived from the raw
%% per-mutant record (seed 20261210, 10,000 resamples, insertion-order clusters)
%% and reproduce the artifact values exactly. SEC-03 (extension) updated to the
%% M10 raw re-measurement (2/2 detected by the rebuilt MCP-002 rule).
\begin{tabularx}{\textwidth}{@{}>{\RaggedRight\arraybackslash}X ll >{\RaggedRight\arraybackslash}X >{\RaggedRight\arraybackslash}X@{}}
\toprule
\textbf{Family (cohort)} & \textbf{$n$} & \textbf{Det.} & \textbf{Exact 95\% CI} & \textbf{Clust.\ 95\% CI} \\
\midrule
\multicolumn{5}{@{}l}{\emph{Baseline families, frozen 52 (primary endpoint)}} \\
AUTH & 1 & 1 & $[2.5, 100]$ & $[100, 100]$ \\
AZ & 9 & 7 & $[40.0, 97.2]$ & $[40.0, 100]$ \\
EXT & 7 & 2 & $[3.7, 71.0]$ & $[0.0, 50.0]$ \\
INJ & 15 & 4 & $[7.8, 55.1]$ & $[8.3, 50.0]$ \\
PRT & 1 & 0 & $[0.0, 97.5]$ & $[0.0, 0.0]^{a}$ \\
SCH & 19 & 0 & $[0.0, 17.6]$ & $[0.0, 0.0]^{a}$ \\
\addlinespace
\multicolumn{5}{@{}l}{\emph{New families, measured cohorts outside the 52}} \\
NET-01 (wave-1) & 2 & 2 & $[15.8, 100]$ & -- \\
NET-02 (extension) & 1 & 0 & $[0.0, 97.5]$ & -- \\
SEC-03 (wave-1) & 1 & 0 & $[0.0, 97.5]$ & -- \\
SEC-03 (extension) & 2 & 2 & $[15.8, 100]$ & -- \\
\bottomrule
\end{tabularx}

\vspace{2pt}
\raggedright\scriptsize
All rows count measured mutants only. C2R3 (SEC-03, \code{davinci-resolve-mcp}) is blocked on provenance: its archived oracle-validation evidence stands, the analyzer re-run was not performed, and it is counted in neither direction anywhere in this paper. The pooled single-row presentations of an earlier draft (NET $n{=}1$, SEC $n{=}3$ including C2R3 in the interval denominator) are withdrawn: pooled over the measured set, SEC-03 is 2/3 $[9.4, 99.2]$ (S01, C2R1, C2R2) and NET is 2/3 $[9.4, 99.2]$ (N01, N03, C2R6), but the split shown above is the recommended reporting because it makes the fingerprint/semantics contrast visible inside the new families. Exact CIs are two-sided 95\% Clopper--Pearson intervals recomputed from the raw counts by the preserved driver (this supersedes the earlier drafts' values, whose upper bounds were computed with a non-standard, anti-conservative variant of the beta quantile form); the clustered column is the server-clustered bootstrap sensitivity.\\
\textsuperscript{a}\,Degenerate clustered interval: every server cluster in the bootstrap is all-miss, so the percentile interval collapses to $[0, 0]$; this is a small-sample artifact of the resampling, not a statement of zero uncertainty -- the exact Clopper--Pearson column is the primary interval for these rows.

\end{table*}

\subsection{Patch-derived residue tiers: the split is measured, not definitional}\label{sec:results-ablation}
The obvious objection to the one-pattern observation is circularity: maybe the rules detect what they detect, and the ``residue'' labels merely rename the detected set. The tier analysis answers it with labels assigned from the \emph{archived patch texts alone}~--- a boolean literal (bare, appended, or prepended) forced into a guard condition~--- before and independently of any scan output. The split is sharp (Table~\ref{tab:ablation-v2}, Panel~A): the 15 patch-labeled fingerprinted mutants are detected \textbf{14/15} (93.3\%, exact 95\% CI $[68.1, 99.8]$); the 37 residue-free mutants are detected \textbf{0/37} ($[0.0, 9.5]$); Fisher's exact $p=8.5\times10^{-12}$. Because the labels come from the patches rather than the detections, the split is not definitional~--- and the one within-tier miss proves it: R15 (\code{false \&\& A \&\& B}) carries the fingerprint yet escapes \emph{both} engines, because the three-conjunct chain buries the literal below the top-level conjunction, outside both the Semgrep rules' bare/trailing-literal shapes and the CodeQL query's top-level-operand shape. Residue is thus \emph{necessary but not sufficient}: even the deployable tier has a syntax-lens blind spot.

\begin{table*}[!tp]
\centering
\caption{Ablation panels. Residue labels in Panel~A are assigned from the archived patch texts alone (a boolean literal forced into a guard condition), before and independent of any scan output; the label rule reproduces the detected set up to one mutant. Panels~B and~C recompute the union rate when one project (respectively family) is dropped. Exact 95\% CI; auto-generated from the raw record (\code{results/m10\_raw/m1\_m3\_ablation.json}).}
\label{tab:ablation-v2}
\scriptsize
\setlength{\tabcolsep}{4pt}
%% M1/M3 ablation panels (reconstructed to match the v2.3 rendered record).
%% Content: results/m10_raw m1_m3_ablation.json; residue labels from patch texts.
%% Review fix: Panel C "Detected" column previously carried rates; now shows
%% counts with an explicit Rate column; dropped-family counts labeled as such.
\begin{tabularx}{\textwidth}{@{}>{\hsize=1.000\hsize\RaggedRight\arraybackslash}Xrrrl@{}}
\toprule
\textbf{Ablation} & \textbf{Mutants} & \textbf{Detected} & \textbf{Rate} & \textbf{Exact 95\% CI} \\
\midrule
\multicolumn{5}{@{}l}{\emph{Panel~A: residue ablation (labels from patch text, independent of scans)}} \\
Fingerprint tier (boolean literal forced into guard) & 15 & 14/15 & 93.3\% & $[68.1, 99.8]$ \\
Residue-free tier & 37 & 0/37 & 0.0\% & $[0.0, 9.5]$ \\
\midrule
\multicolumn{5}{@{}l}{\emph{Panel~B: leave-one-project-out (union arm, exact 95\% CI)}} \\
drop filesystem-py & 49 & 13/49 & 26.5\% & $[14.9, 41.1]$ \\
drop mcp-server-commands & 49 & 14/49 & 28.6\% & $[16.6, 43.3]$ \\
drop DesktopCommanderMCP & 46 & 13/46 & 28.3\% & $[16.0, 43.5]$ \\
drop ahmet-db & 45 & 10/45 & 22.2\% & $[11.2, 37.1]$ \\
drop mcp-server-kubernetes & 38 & 11/38 & 28.9\% & $[15.4, 45.9]$ \\
drop servers & 33 & 9/33 & 27.3\% & $[13.3, 45.5]$ \\
\midrule
\multicolumn{5}{@{}l}{\emph{Panel~C: family ablation (dropped family's detection count in the row label)}} \\
drop SCH (original family: 0/19 detected) & 33 & 14/33 & 42.4\% & $[25.5, 60.8]$ \\
drop INJ (original family: 4/15 detected) & 37 & 10/37 & 27.0\% & $[13.8, 44.1]$ \\
drop AZ (original family: 7/9 detected) & 43 & 7/43 & 16.3\% & $[6.8, 30.7]$ \\
drop EXT (original family: 2/7 detected) & 45 & 12/45 & 26.7\% & $[14.6, 41.9]$ \\
drop AUTH (original family: 1/1 detected) & 51 & 13/51 & 25.5\% & $[14.3, 39.6]$ \\
drop PRT (original family: 0/1 detected) & 51 & 14/51 & 27.5\% & $[15.9, 41.7]$ \\
\bottomrule
\end{tabularx}

\vspace{2pt}
\raggedright\scriptsize
Mutants $=$ mutants remaining after the drop; Detected $=$ strict detections among those remaining mutants; Rate $=$ Detected/Mutants; exact 95\% CI $=$ two-sided 95\% Clopper--Pearson interval on that rate. The parenthesized original-family counts are the detections carried by the dropped family itself, not detections after the drop. Residue labels are assigned from the archived patch texts alone (a boolean literal~--- bare, appended, or prepended~--- forced into a guard condition), before and independent of any scan output; the label rule reproduces the detected set up to one mutant. The single within-tier miss (R15, \code{false \&\& A \&\& B}) is mechanistic: the three-conjunct chain buries the literal below the top-level conjunction, outside both engines' documented pattern shapes (the Semgrep rule matches bare and trailing-literal guards; the CodeQL query matches literals at the top-level operands of the condition), so the fingerprint tier detects 14/15~--- residue is necessary but not sufficient, and even the deployable tier has a syntax-lens blind spot. Fisher exact on the residue split: $p = 8.5\times10^{-12}$. Panels~B and~C show the headline rate is stable to dropping any single project or family; the minimum statistically significant one-direction discordant count under the exact McNemar test with $n = 52$ paired trials is 6/52 $=$ 11.5 percentage points (one-way discordants with zero in the opposite direction).\par

\end{table*}

Panels~B and~C address two stability questions about the 26.9\% headline. \textbf{Panel~B (projects)}: dropping any single project leaves the union rate between 22.2\% and 28.9\%~--- the result is not driven by the two projects that carry 63.5\% of D2; this is a within-corpus composition check, not a generalization claim, and support from outside D2 comes only from the out-of-sample campaigns of Sections~\ref{sec:extended} and~\ref{sec:results-abc}. \textbf{Panel~C (families)}: dropping the 19-mutant SCH family raises the rate to 42.4\%; dropping AZ (7 of whose 9 mutants carry the fingerprint) lowers it to 16.3\%~--- the family mix, not any single family's inclusion, produces the headline. The design's resolution frames these numbers: under exact McNemar with $n=52$ paired trials, the minimum statistically significant one-direction discordant count is 6/52 $=$ 11.5 percentage points, so the 26.9-point delta sits well inside the design's resolution even though several family-level sub-rates are not.

\subsection{Attribution-ladder and window sensitivity}\label{sec:results-ladder-v2}
The headline delta is strict-site-level; looser policies bound what they would show. Under the re-measurement's raw-subtraction semantics, the Semgrep arm's ladder is 10/10/10 (strict/file/tree) and the CodeQL arm's 5/5/5~--- its taint findings appear identically on both sides of every pair and subtract to zero~--- while the baseline battery's ladder (0/4/4) reproduces Section~\ref{sec:results-ladder}. The window block prices the primary policy: tightening the JavaScript window to $\pm 3$ lines drops two long-distance detections (9/3/12, union still significant, $p=4.9\times10^{-4}$); a pure $\pm 3$ window without the function anchor yields 8/3/11 ($p=9.8\times10^{-4}$); loosening to $\pm 12$ changes nothing (10/5/14). All 14 strict detections sit at distance $\le 4$ lines or inside the enclosing function, so the primary policy is not tightened to advantage, and no detection depends on the loose policies (Table~S21).

\subsection{A controlled residue experiment: from observation to manipulation}\label{sec:results-abc}
The tiers \emph{observe} that detection tracks the residue; this experiment \emph{manipulates} it. For each of three security properties~--- authorization, path containment, and network-destination validation~--- in both languages, we build one original flow (a runtime guard polices a sensitive operation) and three variants that hold the targeted property and the oracle outcome constant while varying the \emph{representation} of the neutralization: \textbf{A} writes the neutralization with the dead-guard idiom (the residue); \textbf{B} writes the \emph{same} neutralization through the corpus's own undetected mechanisms~--- the allowlist helper that returns true unconditionally, the widened allowlist constant, the deleted scheme conjunct~--- leaving the guarded call site byte-identical to the original; \textbf{C} is \emph{benign}: the guard is intact, the oracle confirms the should-be-denied request is still denied, and the file carries the idiomatic \code{DEBUG = false} constant-fold block that the false-positive evaluation met in innocent production code. The suite is $3 \times 2 \times 4 = 24$ trees: 18 experimental trees (A, B, C per property--language pair) and 6 unmodified parents for subtraction, exactly as in D2. The runtime oracle executed all 24 verdicts before any scan (Table~\ref{tab:abc}).

\begin{table}[!t]
\centering
\caption{The controlled residue experiment (A/B/C) results: detection counts per variant class and engine, under the paper's strict attribution policy. A and B instantiate the same six target property violations (three security properties $\times$ two languages), differing only in representation; C is benign (intact guard). Every verdict was executed by the runtime oracle harness before scanning (24/24 trees). Auto-generated from the archived raw scans (\code{results/m12\_raw/abc\_residue\_experiment.json}).}
\label{tab:abc}
\scriptsize
\setlength{\tabcolsep}{3pt}
%% Controlled residue experiment (A/B/C): representation-sensitive detection.
%% AUTO-GENERATED from results/m12_raw/abc_residue_experiment.json
%% by scripts/m12_abc_reanalyze.py (tabularx full-width layout applied in the
%% unified manuscript; content untouched).
\begin{tabularx}{\textwidth}{@{}>{\hsize=2.10\hsize\RaggedRight\arraybackslash}X>{\hsize=0.45\hsize\centering\arraybackslash}X>{\hsize=0.45\hsize\centering\arraybackslash}X@{}}
\toprule
\textbf{Variant (oracle-validated at runtime)} & \textbf{Semgrep v2.1} & \textbf{CodeQL v2.1} \\
\midrule
A~--- violation, residue visible (literal forced into guard) & \textbf{6/6} & \textbf{6/6} \\
B~--- same violations, residue-free (tier-3 corpus mechanisms) & \textbf{0/6} & \textbf{0/6} \\
C~--- benign lookalikes (intact guard, idiomatic debug block) & 6/6 flagged & 0/6 flagged \\
\bottomrule
\end{tabularx}

\vspace{2pt}
\raggedright\scriptsize
A and B instantiate the same six target property violations, differing only in representation (Section~\ref{sec:results-abc}); strict attribution $=$ new finding at the edited region. The runtime oracle executed every verdict before scanning: ORIG and C deny the should-be-denied request (benign), A and B accept it (violation), 24/24 trees. Semgrep reports at least one benign-variant finding in 6/6~--- all six via the \code{DEBUG} constant-propagation fold, one additionally via \code{secret-in-log} on a debug line that logs a token~--- while CodeQL's dead-guard queries match literals syntactically without constant propagation, so C is silent for CodeQL. Prediction was pre-registered in the archived script before execution.\par

\end{table}

The outcome is the controlled version of the paper's central claim. \emph{Detection follows the residue, not the property:} both engines strict-detect \textbf{6/6} residue-visible violations~--- the dead-guard rules fire at the forced literal in every property and language~--- and \textbf{neither engine detects any of the six residue-free violations of the same properties} (0/6 each): the identical violation, written without the fingerprint into validator bodies and config values, is invisible to both syntax lenses. \emph{Flags follow the shape, not the security state:} the Semgrep pack reports at least one finding in each of the six benign variants~--- constant propagation folds \code{if (DEBUG)} into \code{if (false)} and the dead-guard rule fires on the innocent debug block in every tree~--- while the intact guards policing real properties are never flagged; CodeQL's dead-guard queries match literals without constant propagation, so their benign rate is 0/6. In one experiment, the same instruments that miss six real violations flag six benign trees. The equivalence at issue is by design: A and B violate the same property at the same call site, the identical should-be-denied request is accepted in both, and the two forms differ in representation alone. The suite's trees, oracle verdicts, and raw scans ship with the artifact (the complete record set~--- trees, per-tree verdicts, pre-registered predictions, raw scans~--- is Appendix~\ref{app:supp}, S33); the predictions were pre-registered before execution.

\textbf{Two false-alarm facts, kept distinct.} The zero-false-attribution record on D2 (Section~\ref{sec:results-fp}) and the C arm's six benign hits must not be conflated. The D2 record is a property of \emph{this} corpus and \emph{this} attribution policy~--- eleven unmutated trees scored under the subtraction ladder~--- not a guarantee about clean code in general; the C arm shows precisely that the same dead-guard rules flag six of six benign trees carrying the idiom. Operational precision of the packs on other clean code is therefore unmeasured, and any deployment-level precision claim would require larger, independent negative corpora; what the strict ladder buys on this corpus is measured, and what it guarantees elsewhere is nothing.

\subsection{RQ4 summary}
The evidence composes into a three-tier account that the next section tests out of sample. \emph{Tier 1~--- syntactic fingerprints:} all 14 detections on D2 are dead-guard variants; the instruments encode the \emph{shape} of the edit, not the property it violates. \emph{Tier 2~--- textual anomalies in value space:} a mutation whose substituted value is textually anomalous (a bypass-shaped magic literal) is catchable by literal-anchored rules; the D3 measurements below (S01, C2R1, C2R2) and the v1.0-to-v2.1 rule-breadth divergence measure how much \emph{rule breadth}, not analysis depth, separates tier 2 from tier 1. \emph{Tier 3~--- residue-free semantic mutations:} the scheme-guard neutralization, the magic comparators with ordinary values, and the 19-mutant schema family change what the code accepts without making the text anomalous~--- and they evade every measured arm. The controlled experiment converts the taxonomy into a causal statement, scoped to the measured instruments: \emph{the effectiveness of the evaluated static MCP security instruments is strongly dependent on the syntactic and structural representation of the violation; they detect violations that manifest recognizable code-level residues, miss oracle-equivalent violations that do not, and may flag benign code carrying the same shapes.} An analyzer may thus recognize the syntactic change of a security control without reasoning about the property that was violated.

\section{Extended Threat Coverage}\label{sec:extended}

The extension families were motivated by a threat-model gap, and this section answers RQ5: it reports what the SUP, NET, and SEC families add to the \emph{measurement}~--- new violation classes that carry oracle ground truth on independent trees and at the install boundary~--- and what their results add to the \emph{explanation}, by testing the residue taxonomy of Section~\ref{sec:explain} out of sample. Table~\ref{tab:extsummary} summarizes the three families at a glance, and Table~\ref{tab:status} consolidates the status ledger the rest of the paper counts from (attempted, validated, frozen-form violator, measured, across all cohorts); instantiation yield was reported in Section~\ref{sec:instantiation-d3}, and the detection and gate outcomes follow.

\begin{table}[!t]
\centering
\caption{Instantiation status ledger (all cohorts).}
\label{tab:status}
\scriptsize
\setlength{\tabcolsep}{3pt}
%% Instantiation status ledger (reconstructed to match the v2.3 rendered record).
%% Content: results/m10_raw/instantiation_52.json + W1-R campaign record.
\begin{tabularx}{\textwidth}{@{}>{\hsize=0.680\hsize\RaggedRight\arraybackslash}Xrrrr>{\hsize=1.320\hsize\RaggedRight\arraybackslash}X@{}}
\toprule
\textbf{Cohort} & \textbf{Att.} & \textbf{Valid.} & \textbf{Frozen} & \textbf{Meas.} & \textbf{Record} \\
\midrule
Baseline (frozen 52) & 56 & 52 & 52 & 52 & oracle-VALID; raw re-measured (11 servers, 7 repos) \\
Wave-1 valid (N01, N03, S01) & 3 & 3 & 3 & 3 & oracle-VALID; W1-R re-instantiated $+$ raw re-measured \\
Wave-1 applicability-only & 3 & 0 & 0 & 0 & patches apply (N02, N04, S02); no oracle-exercisable scenario could be closed; recorded as applicability-only, never scored, outside every denominator \\
Extension measured & 3 & 3 & 3 & 3 & C2R1, C2R2, C2R6; re-instantiated $+$ raw re-measured (4 arms) \\
Extension blocked (C2R3) & 1 & 1 & 1 & 0 & archived oracle evidence stands; provenance blocked; measured nowhere \\
SUP frozen violators (U01--U03) & 3 & 3 & 3 & 3 & G5: U01 real-metadata, U02 labeled mirror simulation, U03 lifecycle execution \\
SUP frozen inert (U04) & 1 & 0 & 0 & 1 & frozen form measured inert under npm (G5-decided); validated in native form only \\
SUP native form (U04-native) & 1 & 1 & -- & 1 & labeled supplementary instantiation of the operator semantics (G5-decided) \\
\midrule
\textbf{Totals} & \textbf{70\textsuperscript{a}} & \textbf{63} & \textbf{62} & \textbf{63} & \\
\bottomrule
\end{tabularx}

\vspace{2pt}
\raggedright\scriptsize
\textsuperscript{a}Excluding the labeled supplementary native-form instantiation (its own row). Att.\ $=$ attempted instantiations in the campaign ledger; Valid.\ $=$ carries a proven violation in some form (runtime oracle, G5, or archived oracle evidence); Frozen $=$ violates in its frozen form (U04's frozen form does not; U04-native is not a frozen form); Meas.\ $=$ scanned by a detection arm or decided by G5 in this campaign with raw output archived~--- applicability-only rows are patches-apply-only and are neither measured nor scored. Before the W1-R campaign the measured total was 60 (52 baseline $+$ 3 extension $+$ 4 SUP decided by G5, including the inert U04 frozen form, $+$ 1 U04-native; wave-1 was adjudication-backed); after it, every record except C2R3 and the three wave-1 applicability-only rows is measured. The 63 validated records quoted elsewhere $=$ 52 baseline $+$ 3 wave-1 valid $+$ 4 extension (C2R3 via archived oracle evidence) $+$ 3 SUP-frozen violators $+$ 1 U04-native; 62 of them violate in frozen form.\par

\end{table}

%% Summary of the three extended families: objective, evaluation status,
%% and the result that travels. Per-record evidence stays in the tables of
%% Section 10 (instantiation, wave-1, extension cohort, G5).
\begin{table}[!t]
\centering
\caption{The three extended families in summary: objective, evaluation status, and the result that travels. Per-record evidence: Tables~\ref{tab:instantiation}, \ref{tab:wave1}, \ref{tab:extcohort}, and~\ref{tab:g5}; the full status ledger is Table~\ref{tab:status}.}
\label{tab:extsummary}
\footnotesize
\setlength{\tabcolsep}{4pt}
\begin{tabularx}{\textwidth}{@{}l >{\raggedright\arraybackslash}p{3.0cm} >{\raggedright\arraybackslash}X >{\raggedright\arraybackslash}p{4.2cm}@{}}
\toprule
Family & Objective & Evaluation status & Key result \\
\midrule
SUP & install-time dependency integrity (SP-07) & 4 operators on the manifests of 3 corpus hosts, decided by gate G5 alone; 3 clean reinstalls per side & 3 install-level violations in frozen form; 1 installer-dependence finding (inert under npm, effective in the native \code{overrides} form) \\
NET & network-output integrity (SP-08) & 2 operators; 2 wave-1 validations + 1 measured extension instantiation & host-allowlist neutralizations detected by both arms (dead-guard idiom); the scheme-guard neutralization is residue-free and missed by every arm \\
SEC & crypto misuse (SP-01 crypto dimension) & 3 operators; 3 measured trees + 1 blocked on provenance & magic-token comparators detected by the literal-anchored rules; SEC-01/SEC-02 applicability reported as open engineering items \\
\bottomrule
\end{tabularx}
\end{table}

\textbf{How to read the ledger.} Table~\ref{tab:status} counts the same instantiation records under four successive filters, each a strict question. \emph{Att.}: how many single-site instantiations were attempted in the campaign. \emph{Valid.}: how many carry a proven violation in some form~--- decided by the runtime oracle, by G5, or carried by archived oracle evidence. \emph{Frozen}: how many violate in the exact form recorded in the frozen corpus (U04's frozen form does not; its native-form validation is a labeled supplementary row, never merged into a frozen count). \emph{Meas.}: how many were actually measured in this campaign~--- scanned by a detection arm or decided by G5, with raw output archived. Two categories never enter a rate: applicability-only rows (the patch applies, but no oracle-exercisable scenario could be closed in the sandbox) are recorded and excluded, and the provenance-blocked C2R3 is counted in no direction. Every denominator used anywhere in this paper is a column of this ledger, so every composition question reduces to reading it.

\subsection{Out-of-sample detection: the W1-R campaign and the extension cohort}\label{sec:newfamilies}

The wave-1 cohort instantiates the new families on trees outside D2. Its original records were adjudication-backed, so the W1-R campaign re-instantiated the cohort raw: upstream trees re-fetched at newly pinned HEADs, patches re-authored to the operator specifications at the archived sites, and both enhanced arms re-measured raw on both sides of every pair. The archived and the re-measured records agree in every direction (Table~S30, Appendix~\ref{app:supp}): \textbf{N01 and N03 (NET-01)} are detected by both arms~--- the re-instantiated host-allowlist neutralizations carry the boolean-literal idiom and fire the dead-guard rules of both packs at the site lines~--- and \textbf{S01 (SEC-03)} converts a recorded expectation into a measurement: the re-instantiated magic-token acceptance branch fires the literal-anchored comparator rules of both packs while the dead-guard rules stay silent, exactly as the residue taxonomy predicts~--- S01 carries a string-literal value anomaly, not a boolean-literal guard.

The extension cohort asks the same question on independent third-party projects beyond D2's seven: three mutants re-instantiated on re-fetched originals at pinned commits, each pair scanned by four arms, with one further instantiation (C2R3) blocked on provenance and counted in no rate. The re-measurement (Table~S31, Appendix~\ref{app:supp}) splits the earlier clean-miss verdict along the residue line. \textbf{The two SEC-03 comparators are detected} by the literal-anchored magic-bypass rule at the site lines, because both comparators accept a bypass-shaped string literal: the mutated value is textually anomalous, and a rule anchored on that anomaly fires. The CodeQL column reads miss on both, for a disclosed reason: the Python side of the pack carries no magic-bypass or weak-token queries~--- a pack-composition asymmetry, not an engine failure. \textbf{The NET-02 scheme guard evades everything, everywhere}: C2R6's neutralization carries no literal residue~--- the accepted URL set changes, the code text does not become anomalous~--- and it is missed by every measured arm at every ladder level.

The three-tier tally for the new families, in-sample and out-of-sample alike, is therefore: every dead-guard-fingerprinted mutant is detected by both enhanced arms; every textually-anomalous magic value is detected by the literal-anchored rules; every residue-free semantic mutation~--- the scheme guard, and in D2 the entire schema family~--- is missed by every measured engine. The out-of-sample evidence states the same conclusion as the in-sample adjudication, now raw-backed in both directions. These tallies are early evidence on small measured denominators, not statistical claims: the new families contribute three measured mutants each (NET: two wave-1 validations plus one measured extension instantiation; SEC: one wave-1 validation plus two measured extension instantiations), every interval on such counts is correspondingly wide, and no per-family significance statement is made~--- the out-of-sample value of D3 is directional replication of the residue taxonomy, nothing more.

\subsection{The G5 install gate: supply-chain integrity as a falsifiable predicate}\label{sec:results-g5}

\begin{table*}[!tp]
\centering
\caption{The G5 install gate (two-sided clean-reinstall oracle against the local registry mirror, verdaccio~7.2.0; every experiment replicated three times per side with per-repetition evidence preserved in the campaign record). ``One dimension'' $=$ the resolved set diverges from the baseline in exactly the mutated dimension. U02's attack side is a labeled local-mirror simulation; upstream metadata was fetched and measured unmodified on both sides.}
\label{tab:g5}
\scriptsize
\setlength{\tabcolsep}{3.5pt}
%% G5 install-gate record (rebuilt to match the v2.3 rendered record; verdicts unchanged;
%% evidence caveat disclosed in the note).
\begin{tabularx}{\textwidth}{@{}>{\hsize=0.852\hsize\RaggedRight\arraybackslash}X>{\hsize=0.815\hsize\RaggedRight\arraybackslash}X>{\hsize=0.852\hsize\RaggedRight\arraybackslash}X>{\hsize=1.074\hsize\RaggedRight\arraybackslash}X>{\hsize=1.407\hsize\RaggedRight\arraybackslash}Xr@{}}
\toprule
\textbf{ID (operator, tree)} & \textbf{Mutation} & \textbf{Original (secure)} & \textbf{Mutant (violation)} & \textbf{Measured evidence / verdict} & \textbf{Reps\textsuperscript{a}} \\
\midrule
U01 (SUP-01, kubernetes) & \code{\qmark1.32.0\qmark} $\rightarrow$ \code{\qmark\^{}1.32.0\qmark} & resolves 1.32.0 & resolves \textbf{1.32.2} (real upstream metadata) & 1/1 divergent package; PASS; replicated 3/3 in the clean-reinstall campaign (node 24.23.0, npm 11.21.3) & 1+3 \\
U02 (SUP-02, desktop-commander) & \code{\qmark\^{}2.89.0\qmark} $\rightarrow$ \code{\qmark*\qmark} & 2.120.0 both sides (real metadata) & attack-conditional: stub 3.0.0 admitted (\emph{labeled mirror simulation}) & orig 2.120.0; divergence confined to the admitted root's closure (14 divergent rows in the replicated campaign vs 15 in the original run~-- closure composition is metadata-date dependent); PASS (simulation, labeled); replicated 3/3 & 1+3 \\
U03 (SUP-03, kubernetes) & add \code{postinstall} hook & rc 0, no project hook & hook executes at install (lifecycle execution violation) & installer-log differential (\code{npm error command sh -c} \code{node ./scripts/check-deps.js}); PASS & 1+3 \\
U04-frozen (SUP-04, commands) & \code{resolutions}: zod $\rightarrow$ mirror tarball & resolves 3.25.76 upstream & inert under npm: identical resolution both sides & measured finding: the manifest field's effect is installer-dependent; \textbf{no violation in this form} & 1+3 \\
U04-native (labeled supplementary, commands) & \code{overrides}: zod $\rightarrow$ mirror tarball & resolves 3.25.76 upstream & resolves 3.23.8 from the mirror & divergence confined to zod (1 of 392); PASS (npm-native form, labeled); replicated 3/3 & 1+3 \\
\bottomrule
\end{tabularx}

\vspace{2pt}
\raggedright\scriptsize
Two-sided clean-reinstall oracle against the local registry mirror (verdaccio 7.2.0; the mirror proxies and caches the upstream registry, seeding byte-identical upstream tarballs rather than repacks; every experiment replicated three times per side). ``One dimension'' $=$ the resolved set diverges from the baseline in exactly the mutated dimension. U02's attack side is a labeled local-mirror simulation; upstream metadata was fetched and measured unmodified on both sides. Family verdict, corrected: \textbf{3 of 4} SUP operators validate in their frozen form (U01 real-metadata, U02 labeled mirror simulation, U03 lifecycle execution); SUP-04's frozen form creates no violation under npm and the operator's violation is validated only in the installer-native \code{overrides} form (U04, labeled supplementary instantiation)~-- the installer dependence is itself a measured finding, not a failed validation.\textsuperscript{a}~Reps ``1+3'' $=$ the original single run plus the replicated clean-reinstallation campaign: three independent manifest-fresh installs per side per experiment, environment pinned per run, with manifests, generated lockfiles, resolved-package lists, tarball integrity hashes, and full install logs recorded per repetition in the campaign record. Evidence caveat, disclosed: the per-repetition files were lost in an artifact-tree migration between revisions; the campaign record (verdicts, resolved versions, repetition counts) is preserved, the campaign is fully specified for re-execution, and no claim rests on the lost files alone (Section~\ref{sec:threats}).\par

\end{table*}

\begin{figure*}[!tp]
\centering
\includegraphics[width=0.85\textwidth]{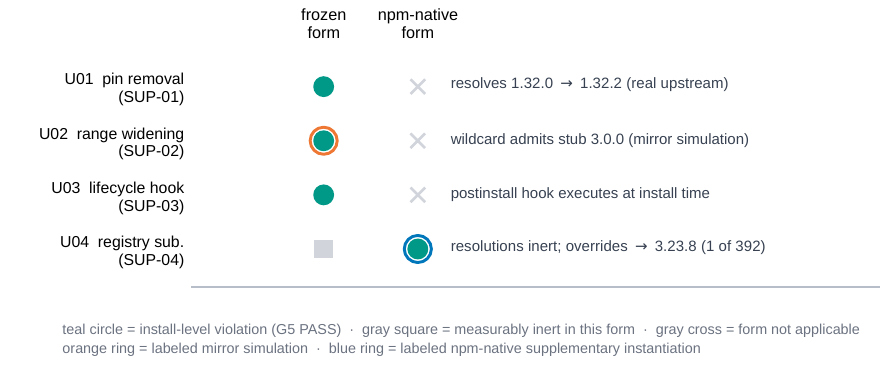}
\caption{G5 outcomes per SUP operator, frozen form vs.\ npm-native form: three frozen-form install-level violations (U01 real upstream metadata, U02 labeled mirror simulation, U03 lifecycle execution), one frozen form measurably inert under npm whose operator semantics is validated in the installer-native \code{overrides} form (U04, labeled supplementary instantiation).}
\label{fig:g5}
\end{figure*}

The SUP family closes its gate with a corrected claim: \textbf{three of four} SUP operators carry install-level violations in their frozen form, and the fourth's frozen form is inert under the campaign's installer (Table~\ref{tab:g5}, Figure~\ref{fig:g5}; each row replicated over three clean reinstalls).

The four verdicts, one line each; the per-operator evidence (manifests, resolved sets, tarball URLs, installer logs, and the mirror protocol) is recorded in Appendix~\ref{app:supp} (S32). \textbf{U01 (pin removal)}: the mutant floats a pinned dependency, and the clean reinstall resolves a different, upstream-existing version under real registry metadata~--- nothing was published anywhere; the operator's risk (the resolved set drifts from the audited one at install time) is demonstrated with upstream's own artifacts. \textbf{U02 (range broadening)~--- the labeled simulation}: against real upstream metadata both sides resolve identically, so the attack-conditional divergence~--- which requires attacker-controlled registry metadata that no responsible study writes to a real registry~--- is staged on the local mirror only; the row is labeled \emph{mirror simulation} everywhere it appears, and the claim is scoped accordingly: wildcards admit attacker-controlled versions when such metadata exists, demonstrated under a controlled, labeled mirror condition. \textbf{U03 (lifecycle hook)}: an added \code{postinstall} entry executes at install time, visible in the installer's own error log~--- lifecycle execution without code review of the tool itself; the gate does not claim demonstrated malicious effect. \textbf{U04 (registry substitution)~--- and an installer-dependence finding}: the frozen yarn-\code{resolutions} form is measurably inert under npm, so the operator's semantics are validated in npm's native \code{overrides} form as a labeled supplementary row. The result generalizes beyond one row: \emph{a manifest security field's effect is installer-dependent}, and any manifest-integrity rule or defense built on it must pin the installer family it claims to protect~--- the same frozen specimen is a no-op under one installer and a live redirect under the other~\cite{npm-overrides,yarn-resolutions}.

G5's own boundary is fixed in the analysis plan: the gate observes \emph{resolution divergence and lifecycle execution}, not the execution of malicious install-script content~--- behavioral supply-chain effects remain out of scope. One evidence caveat is disclosed for the record: the campaign's per-repetition install logs were lost in an artifact migration; the campaign record (verdicts, resolved versions, repetition counts, and the protocol for re-execution) is preserved, and the three-repetition claim is carried by that record (Section~\ref{sec:threats}).

\subsection{What the extension adds: validity and scope}\label{sec:extended-value}
The extension is not a list of nine more operators; it changes what the framework can claim, in four specific ways. \emph{First, the measurement's threat model now matches the external classification:} the complete class-by-class mapping against the OWASP MCP Top~10 (beta) is Table~S29 (Appendix~\ref{app:supp}), and the strongest coverage coincides with the most-documented server-side classes~--- MCP07 authentication and authorization (AUTH$+$AZ), MCP03 tool poisoning (SCH, the largest D2 family, with the pinning evaluation covering its defense side), MCP05 command injection (INJ, advisory-anchored), and now MCP04 supply-chain (SUP, with G5 deciding its mutants at the install boundary). \emph{Second, the oracle's reach now includes a boundary no code-execution oracle can see:} without G5, a floated pin has no runtime symptom and supply-chain integrity is unmeasurable by this framework; with G5 it is a two-sided, replicated, falsifiable predicate~--- and its installer-dependence finding is a measured caveat for every manifest-integrity defense in the literature. \emph{Third, the extension converts the detection-explanation into a tested prediction:} the D3 trees were never seen by the instrument builders, and the three-tier prediction held on every out-of-sample record. \emph{Fourth, the scope decisions are now explicit:} four OWASP classes (MCP06, MCP09, MCP10's client-context channel, cross-server shadowing) are out of scope for a per-server, code-level framework, and one (MCP08 audit) is not yet oracle-decidable~--- stated as design boundaries with named extension paths, so the catalog is a scoped instrument, not a coverage claim. The same mapping discipline~--- external class, then operators, then an oracle gate or an explicit out-of-scope statement~--- is the procedure by which the catalog should be grown.

\textbf{Protocol-version dependence.} The 21 core operators are classified against the 2025-06-18 and 2026-07-28 protocol revisions (the complete matrix is Table~S14, Appendix~\ref{app:supp}): sixteen are version-independent (application-logic controls); three have their enforcement mechanism relocated by the stateless core and the \code{resultType} envelope (SCH-02, PRT-01, PRT-02); and two remain and grow more relevant (PRT-03 replay in a sessionless protocol; PRT-04 registry drift under cacheable \code{tools/list}). The matrix is a \emph{conceptual classification}: the experiments ran on the 2025-06-18 profile, and the PRT oracle scenarios must be re-expressed (per-request version metadata instead of handshake state) before the corpus is re-run under 2026-07-28.

\subsection{RQ5 summary}
The extended families instantiate on independent trees with explicitly partitioned status (three validated SUP violators plus one installer-dependence finding, two NET-01 validations plus one measured NET-02 escape, three measured SEC-03 validations plus one blocked record); the G5 gate turns install-time integrity into a measured, replicated, two-sided predicate; and the out-of-sample detections confirm~--- on trees the instrument builders never saw~--- that detection follows the residue, not the property. What the extension adds to the paper is exactly what a threat-model expansion should add: new oracle-ground-truthed violation classes, a new evidence boundary, and a tested generalization of the explanation, with every uncovered class explicitly scoped rather than silently omitted.

\section{Complementary Generation and Defense Capabilities}\label{sec:complementary}

Two studies bound what the framework itself can grow into~--- automated generation of the catalog, and a runtime defense for the drift channel the schema family measures. Both answer RQ6 only, neither is pooled with any analyzer result, and both ship with complete records; the fine-grained detail (per-proposal novelty adjudication, per-event pinning records, prompts and raw outputs) is in Appendix~\ref{app:supp} (S19, S27).

\subsection{LLM-based mutant generation: useful yield, no new classes}\label{sec:results-llm}

The generation study fixes a six-task benchmark (three synthetic servers, six security properties) and three arms: \emph{rule-based} (validated catalog instances), \emph{LLM-direct} (the model receives the full source, the property, and the threat model, and emits a strict-JSON patch), and \emph{hybrid} (the model selects a catalog operator; the AST engine applies it). Every proposal passes the same four-gate oracle; validity is decided exclusively by the runtime oracle, never by inspection; and the model is \textbf{GLM \code{glm-4-plus}}~\cite{glm4techreport} with provider-default sampling, executed \textbf{twice}~--- two independent runs of the same 24-call protocol on 2026-12-10 and 2026-12-11~--- so the yield numbers are not single-draw anecdotes (Table~\ref{tab:generation}).

\begin{table*}[!t]
\centering
\caption{Generation-strategy comparison on the six-task benchmark (identical oracle and analyzers for all arms; run 1 and run 2 are independent draws). Tokens are total prompt+completion per valid mutant; wall time is per proposal.}
\label{tab:generation}
\scriptsize
\setlength{\tabcolsep}{2pt}
\begin{tabular*}{\textwidth}{@{\extracolsep{\fill}}lrrrrrrr@{}}
\toprule
Strategy & Prop. & Valid & Yield & Novel (line window) & Evasion & Wall/prop & Tok./valid \\
\midrule
Rule-based (catalog), runs 1+2 & 6 & 6 & 100\% & 0 & 50\% & 0.0\,s & 0 \\
LLM-direct, run 1 & 12 & 9 & 75\% & 0 & 88.9\% & 1.6\,s & 2647 \\
LLM-direct, run 2 & 12 & 8 & 66.7\% & 1 & 87.5\% & 1.5\,s & 2568 \\
Hybrid, run 1 & 12 & 6 & 50\% & 0 & 100\% & 1.2\,s & 2566 \\
Hybrid, run 2 & 12 & 6 & 50\% & 0 & 100\% & 1.2\,s & 2568 \\
\bottomrule
\end{tabular*}
\end{table*}

The picture is stable across both runs. LLM-direct proposals validate 9/12 (75\%) and 8/12 (66.7\%)~--- the failures are equivalent mutants and unparseable patches, rejected by the build and violation gates~--- while hybrid proposals validate 6/12 (50\%) in both runs: the model's operator selections are semantically sound, but the engine interface is brittle (an operator not implemented for Python selected; incomplete parameter structures; outright refusals). Cost is modest ($\approx$2.6k tokens and 1.2--1.6\,s per proposal; no call failed). Class-level novelty is \textbf{zero in both runs}: 47 of 48 LLM proposals are novel at no level of the four-level taxonomy (new line/site, new control location, new operator instantiation, new weakness class; adjudication records in Appendix~\ref{app:supp}), and the single line-window case edits a different line with the same operator semantics and the same weakness class. Evasion, by contrast, is high and stable~--- 88.9\% and 87.5\% of valid LLM-direct mutants are undetected, versus 50\% for the rule arm and 12/12 for hybrid~--- because LLM-written mutants distribute across the control and read naturally, so pattern rules miss them even when the site coincides with a catalog mutant; the one detected case replaces \code{execFile} with \code{exec} string concatenation, exactly the catalog's INJ-04 pattern. With the sample sizes stated (12 proposals per arm per run, one model, default sampling), the defensible claim is that \emph{LLMs can facilitate oracle-valid security mutant generation at useful yield and cost, but in this study they created no semantic diversity beyond the operator catalog}~--- the near-term value is corpus expansion, not new coverage, and the oracle remains indispensable (plausible-looking proposals were rejected by the gates in both runs). The study is accordingly an evaluation of the catalog's \emph{extensibility}, not of analyzer capability.

\subsection{Schema pinning: the defense side of the drift channel}\label{sec:results-moduleb}

\begin{table}[!t]
\centering
\caption{The pinning evaluation on the extended 45-event drift corpus (31 malicious, 14 benign), with the poisoning-scanner evaluation split by attack style. Per-event records and label rationales are archived with the artifact (Appendix~\ref{app:supp}, S27).}
\label{tab:moduleb}
\footnotesize
\begin{tabular*}{\textwidth}{@{\extracolsep{\fill}}lrrrrrrrrr@{}}
\toprule
Policy & Events & TP & FP & FN & TN & Prec. & Rec. & F1 & Check \\
\midrule
strict\_pin & 45 & 31 & 8 & 0 & 6 & 79.5\% & 100.0\% & 88.6 & 150.2\,\textmu s \\
policy\_pin & 45 & 27 & 2 & 4 & 12 & 93.1\% & 87.1\% & 90.0 & 166.0\,\textmu s \\
\bottomrule
\end{tabular*}

\begin{tabular*}{\textwidth}{@{\extracolsep{\fill}}lrrr@{}}
\toprule
Scanner corpus & $N$ & Detected & Recall \\
\midrule
Keyword-pattern poisoning & 10 & 10 & 100\% \\
Semantic (keyword-free) poisoning & 4 & 0 & 0\% \\
\bottomrule
\end{tabular*}

\end{table}

The drift and poisoning channel named in the threat model (Section~\ref{sec:threatmodel}) has a natural runtime defense: pin the manifest a client approved, and flag deviations. An earlier 25-event corpus made both pinning policies look near-perfect; the extension set was designed to break that impression, and it does. On \textbf{45 events} (31 malicious, 14 benign~--- adding gradual drift, keyword-free semantic poisoning, registry edits such as rename/duplicate/schema swap, version-bump attacks, and benign documentation churn), \textbf{strict pinning} keeps perfect recall but collapses in precision (79.5\%, eight false alarms~--- it flags every documentation edit and every drift step); \textbf{policy pinning} trades the other way (precision 93.1\%, recall 87.1\%, F1 90.0), missing the two keyword-free semantic poisonings, a version bump hiding a behavioral change, and a mixed-language poisoning; the two gradual-drift steps are false alarms for both policies, so drift \emph{detection} and drift \emph{adjudication} need different mechanisms; and the pattern-based poisoning scanner~--- 100\% on the original keyword corpus~--- detects \textbf{zero of four} keyword-free semantic poisonings (Table~\ref{tab:moduleb}). Tool poisoning without trigger phrases is invisible to regex screening and survives projection checks: runtime defenses for MCP need semantic analysis of descriptions (or behavioral testing), not pattern lists~--- the same representational lesson the static results teach, on the defensive side of the same threat class. The scoping is explicit: a runtime-defense evaluation, never pooled with the analyzer results; per-event records and label rationales are archived; and the author-designed circularity on the four semantic-poisoning samples bounds their recall exclusion (semantic recall above $\approx$52.7\% is not excluded by 0/4). An agent-in-the-loop behavioral harness is the named next step and belongs to a dedicated study.

\subsection{RQ6 summary}

Together, the two studies bound the framework's near-term extensions. LLM generation expands the corpus at useful yield but, under the evaluated model and sample, adds no new weakness class~--- the catalog's semantics remain the coverage frontier, and generation without oracle validation would have inflated the yield in both runs. The pinning evaluation shows the defense side of the same boundary: policies are configuration choices with quantified trade-offs, and pattern screening fails exactly where the mutation corpus says the risk concentrates~--- semantically poisoned contracts with no textual trigger. Both studies inherit the framework's discipline and neither changes the paper's central numbers.

\section{Discussion}\label{sec:discussion}

The measurements of Sections~\ref{sec:baseline}--\ref{sec:extended} compose into five claims, each scoped to what was actually evaluated.

\subsection{Why the measured zero is an informative result}\label{sec:disc-zero}
Across every dataset, the measured analyzers detect the \emph{presence} of recognizable code shapes far better than the \emph{enforcement} of security controls, and the runtime oracle separates these directly because it establishes what the code \emph{does} rather than what it \emph{contains}. The baseline zero is informative precisely because it is not vacuous: the capability controls show the identical configuration fires on classic pattern-shaped weaknesses when they are present, and 75 baseline findings from 10 rules demonstrably engage the unmutated trees, so the zero is a joint rule-coverage and control-semantics fact~--- \emph{no evaluated rule fired a new alert on any of 52 oracle-validated control removals}~--- not an artifact of misconfiguration or of a dead harness. It is equally not a verdict on static analysis in general: it is a scoped transfer observation (these servers, these projects, these content-pinned configurations), exact CI95 $[0.0, 6.8]$, whose value is that it makes the missing-capability question empirical. An unexpected 0/52 is only as strong as its audit trail, and here every apparently-new warning was re-derived and adjudicated (six line-shift artifacts), mutant selection was analyzer-blind, and raw outputs are published, so the zero is checkable arithmetic rather than trust.

\subsection{Why MCP-aware rules alone do not close the gap}\label{sec:disc-mcpaware}
The 0/52-to-14/52 delta is easy to over-read, so the statement deserves care: the union of two MCP-aware arms recovers 14 of the same 52 mutants under a paired design whose significance is unambiguous ($p=1.22\times10^{-4}$); \emph{all} 14 carry one syntactic residue; the capability-verified interfile taint queries contribute zero strict detections; the 19-mutant schema family and the scheme-guard neutralization cross every instrument; and one fingerprinted mutant (R15) escapes both engines on lens shape alone. The improvement is real but sharply representation-bound: a measured fact about what the new instruments see, not a demonstration that the semantic problem is solved. Two disclosed caveats temper it: the pack writers wrote the mutants (authorship affinity may favor the packs and make 26.9\% optimistic; the patch-derived tier analysis limits the affinity's reach), and the CodeQL arm alone does not clear significance on this corpus ($p=0.0625$)~--- the syntactic pack carries the delta. The false-positive profile completes the picture: a pattern-level instrument with a 94\% false-discovery proportion on clean code becomes usable \emph{only} under the strict attribution ladder (10 detections, all adjudicated correct, no false strict-level attributions on this corpus), so even the tier-1 coverage is a measurement capability before it is a deployment capability.

\subsection{Why interfile dataflow alone did not move the boundary}\label{sec:disc-dataflow}
The taint arm tested the simplest explanation of the baseline zero~--- ``no dataflow engine was present''~--- and the explanation fails in an identifiable way. The taint-sensitivity suite shows the queries detect direct and multi-hop cross-file flows in both languages and stay silent on validated allowlist selection, so the zero is not a source/sink-modeling artifact; the per-mutant subtraction record shows the modeled flows exist in the corpus code itself (80 raw findings on unmutated trees). What a dead-guard neutralization removes is the \emph{decision} that polices a flow, not the flow~--- both sides of every pair carry identical taint findings that baseline subtraction cancels. Detection requires modeling control semantics, which neither registry rules nor taint sources and sinks encode. The reframed open problem is not a bigger flow graph but a \emph{property model of dispatch guards and manifests}~--- and the released corpus, 52 oracle-validated guard violations each with a proven-secure twin plus the tier-2/tier-3 records, is the natural development set for building one.

\subsection{What residue sensitivity implies for the next generation of analyzers}\label{sec:disc-residue}
The three-tier account is an \emph{empirical} taxonomy~--- the partition the corpus, instruments, and adjudication record actually induce~--- released to be tested against new instruments and mutants. Tier~1 (syntactic fingerprints) is real and deployable: all 14 detections are dead-guard variants, and the engines' near-complementary split is an instrument fact. Tier~2 (textually anomalous values) is detectable by the right literal-anchored rule~--- the v1.0-to-v2.1 rule-breadth divergence (S01, C2R1, C2R2) measures how much \emph{rule breadth}, not analysis depth, separates it from tier~1. Tier~3 (residue-free semantic mutations) evades every measured instrument, in-sample, out-of-sample, and on third-party trees. The practical translation is direct: a practitioner deploying the measured packs gets tier-1 detection wherever the residue is a forced literal, three confirmed insecure TLS configurations in unmutated production code, and~--- on clean code~--- a 94\% false-discovery proportion among raw findings that only strict attribution makes usable; a practitioner who needs tier-3 coverage~--- and supply-chain, schema-integrity, and access-control semantics are exactly where MCP's documented incidents live~--- has no measured static instrument today. That absence, measured three ways, is the paper's central negative result, and it names the engineering target: \emph{security property verification} for dispatch guards and manifests, the end of the spectrum (Section~\ref{sec:related-spectrum}) that no measured instrument in this study embodies.

\subsection{What generalizes to the MCP ecosystem, and what does not}\label{sec:disc-generalize}
The supply-chain arm shows which conclusions extend beyond the measured corpus. G5 demonstrates that install-time integrity is \emph{measurable} against real manifests in an isolated, mirror-served environment: pin removal drifts the resolved set under real upstream metadata; wildcards admit attacker-controlled versions under a labeled mirror condition with a closure-wide blast radius; install hooks execute at install time as a lifecycle-execution violation; and registry substitution redirects a dependency through one manifest field in the installer-native form while remaining inert in a foreign one. The installer-dependence finding generalizes furthest: manifest-integrity defenses, rules, and benchmarks that do not pin the installer family are testing a different property than they think. The two-sided clean-reinstall oracle is also a template~--- cheap to run against any manifest and mirror, and it converts ``supply-chain risk'' from a policy statement into a falsifiable predicate, with its boundary stated (resolution divergence and lifecycle execution only; post-install behavior out of scope by design). Against this, the ecosystem-level caveats stay in force and are not repeated here (seven independent projects; npm-ecosystem findings; language-bound analyzers; the 2025-06-18 profile): they are part of the record in Section~\ref{sec:threats}, and the open ledger~--- the pending D3 expert kit, the blocked C2R3, the re-instantiated wave-1 patches, the lost G5 per-repetition logs, the open SEC-01/SEC-02/NET-02 engineering items~--- is itemized there with its mitigations rather than restated here.

\subsection*{Measurement lessons, in compact form}
Five findings concern measurement itself; we recommend them as defaults for any evaluation that claims deltas: (1)~\emph{attribution policy is part of the result}~--- the headline is policy-sensitive on the development corpus (12.2--20.4\%), policy-invariant on the real corpus, and every policy-counted alert must be re-derived and adjudicated before it changes a number; (2)~\emph{content pins, not pack names}~--- 18 of 1{,}484 registry rules changed content in three days without a pack version changing; (3)~\emph{control re-runs}~--- same-date re-measurement of the baseline battery licenses the delta language; (4)~\emph{raw-output durability}~--- the rebuild-and-re-measure protocol that followed the loss of the first-version pack sources converted the headline numbers from adjudication-backed to raw-backed; (5)~\emph{cluster-aware statistics with small-cluster honesty}~--- the exact interval is primary and the paired exact McNemar, requiring only the discordance structure, is the pre-declared comparison, because the clustered bootstrap's 11-cluster widths are themselves uncertain.

\section{Threats to Validity and Limitations}\label{sec:threats}

\textbf{Construct.} Mutation score as a proxy for analyzer quality presumes the mutants represent real defects. The realism of the D2 corpus~--- the set every head-to-head claim rests on~--- is anchored three ways: the CVE/advisory mapping that separates class-level evidence from component context (Table~\ref{tab:cve}), the mechanically documented equivalence exclusions (analyzer-blind, oracle-driven), and the blinded three-reviewer validation that accepted all 52 mutants (Section~\ref{sec:human-validation}). The automated LLM-judge proxy exhibited judge-bias effects, documented with both judges' marginals in Table~S15. D3 realism has no external rating yet (the kit is packaged and pending); its claims are correspondingly scoped to oracle discipline and class anchoring. Whether the real mutants are undetectable \emph{by construction} is answered with three artifact facts: mutant selection is analyzer-blind; the same operator semantics are detected on D1; and the capability controls show the evaluated configuration fires on classic patterns when present (Section~\ref{sec:results-capability}). The 0\% transfer figure is bounded by 52 mutants on seven independent projects under documented configurations: ``no detection observed on this corpus under the evaluated configurations'' (exact CI95 $[0.0, 6.8]$), not an estimate of ecosystem-wide analyzer ability. Warning attribution is policy-sensitive (12.2--20.4\% on D1); all policies are published, P1 is the main protocol, and every loose-policy candidate on D2 was re-derived and adjudicated. Enhanced-arm ``detection'' carries three precision terms: the packs' original-tree behavior is measured (94\%/96\% false-discovery proportions, three confirmed insecure TLS configurations, no false strict-level attributions); tool-schema integrity (SCH) is kept strictly separate from package-manifest integrity (SUP, decided at G5)~--- different constructs, different oracles; and the pack-composition asymmetry (no Python magic-bypass/weak-token/JWT/secret-in-log queries) is disclosed so the extension-cohort CodeQL misses are not misread as engine failures.

\textbf{Internal.} Mutants of one server share control style~--- handled by clustered CIs and the audit. LLM calls are non-deterministic: all raw outputs are archived, fixed prompts are used, and the generation study was repeated in a second independent run, but both runs use the same model with default sampling, and at 12 proposals per arm per run the comparison is indicative rather than statistical. Oracle scenarios were authored by the same team as the operators~--- mitigated by the scenario-independence audit and the evidence-channel requirement; an independent red-team review of scenarios is future work. The kubernetes oracle uses mocked \code{kubectl} and \code{helm} boundaries, appropriate for argv- and operand-level control validation but not exercising a real cluster. Line shifts after edits can create false ``new'' findings under (rule, line) subtraction: all six such artifacts on D2 were re-derived and adjudicated, and the same discipline is built into the whole-tree pass (shifted-duplicate separation). The head-to-head's internal validity rests on same-date control scans, identical ladders, manual adjudication of every policy-counted alert, and the raw re-measurement with rebuilt, content-pinned instruments extended by the W1-R campaign. Five threats remain, each disclosed with its mitigation. (i)~\emph{Shared authorship}: the packs were written by the same team that wrote the mutants, so 26.9\% may be optimistic; the corpus is released for third-party replication and the tier analysis limits the affinity's reach. (ii)~\emph{Mutation-engineering residue}: the boolean-literal idiom inflates detectability for idiom-matching rules; the corpus also contains semantic forms of the same operators, all of which evade every arm except where the substituted value is textually anomalous, and the patch-derived labels (14/15 vs.\ 0/37, Fisher $p=8.5\times10^{-12}$, with the R15 miss) are assigned independently of any scan output. (iii)~\emph{Instrument-rebuild fidelity}: the first-version rule and query sources were lost, so the v2.1 instruments are rebuilds, not recoveries, mitigated by the 18/18 per-rule controls, the byte-verified corpus re-instantiation, and the published divergence ledger (primary endpoint exact; two secondary claims changed and reported with mechanisms), with the pins and raw outputs now making a different team's rebuild checkable. (iv)~\emph{Re-instantiation fidelity}: the W1-R patches are re-authored to the operator specifications at the archived sites (the originals are lost); those rows measure the operator semantics at those sites, with the archived adjudications retained beside them and violation properties carried by archived oracle evidence. (v)~\emph{Evidence-file loss}: the G5 per-repetition install logs were lost in an artifact migration; the campaign record carries the verdicts and repetition counts, and the protocol ships for re-execution. The G5 oracle confines its verdicts to resolution divergence and lifecycle execution; no claim about post-install behavior is made anywhere.

\textbf{External.} D1 is researcher-designed with grep-friendly control names; D2 is 18 inventoried servers from 10 repositories with 11 runtime-prepared across 7 independent projects~--- broader than D1 but not a random sample; D3 adds three further projects plus SUP hosts. Generalization to Go/Rust servers is untested (the Go project is inventory-only), and to closed-source servers unmeasurable with this instrument. TypeScript analyzers run on transpiled sources (type-stripping shifts lines, so attribution relies on function mapping), with Semgrep and both enhanced arms as native-TypeScript exceptions. Results are pinned to recorded SDK and tool versions; the 2026-07-28 profile re-classifies three operators conceptually and the corpus must be re-run before any empirical claim under it. Family coverage on D2 is unbalanced (AUTH 1 and PRT 1 versus SCH 19 and INJ 15) because the expansion weighted the manifest-integrity family~--- the most-documented real-world class~--- so family-level conclusions are directional. Inventory-level applicability does not imply oracle-exercisable controls. SCH is covered defense-side by the pinning evaluation (Section~\ref{sec:results-moduleb}) and out of the enhanced battery's scope by design, so ``SCH 0/19'' is a statement about the measured arms, not about schema screening in general. Registry-pack drift is a property of the ecosystem at the measurement dates, reported as a short-term measurement, not a stability constant. The G5 findings are npm-ecosystem findings: the installer-dependence result is a measured npm/Yarn difference, and its extrapolation to other package-manager families is a hypothesis, not a result. The wave-1 re-instantiations pin current upstream HEADs, so their site lines drifted with upstream~--- recorded per pair.

\textbf{Conclusion validity.} With 49 primary D1 mutants and heavy family imbalance, between-analyzer power is minimal (the minimum detectable difference is $\geq 28.3$ points where significance is attainable at all); we avoid equivalence claims accordingly. On D2, 0/52 with seven underlying projects means clustered uncertainty is dominated by the project count~--- the exact interval and the power statement carry the inferential weight, and the clustered bootstrap (trivially $[0,0]$ for a zero-event family) is reported as a complement, never as zero uncertainty. For the head-to-head, exact Clopper--Pearson intervals are primary on every rate; the server-clustered bootstrap is a sensitivity with two stated caveats (zero-event degeneration; 11-cluster width uncertainty); and the pre-declared comparison is the paired exact McNemar (union $p=1.22\times10^{-4}$; Semgrep arm $p=1.95\times10^{-3}$; CodeQL arm $p=0.0625$, not significant alone). The strict window's sensitivity is reported alongside ($\pm$3 costs two detections, union still significant; $\pm$12 changes nothing). The minimum detectable non-zero rate on 52 mutants (5.6\%) and the minimum significant one-direction discordant count (6/52 $=$ 11.5 points) are reported under these fixed names; family-level intervals for the small families (AUTH 1, PRT 1, NET 3, SEC 3 measured) are wide by construction, reported anyway with the blocked mutant excluded from both directions, and no per-family claim is made beyond the counts.

\section{Conclusion and Future Work}\label{sec:conclusion}

We presented \labname{}, a mutation-based framework that measures static security analysis for MCP servers against ground truth the analyzers cannot influence: a 30-operator catalog spanning five core code-level families, a token-hygiene extension, and three extended threat families (supply-chain, network-output, crypto misuse); a five-gate runtime Security Oracle that accepts a mutant only when the original refuses the attack and the mutant exhibits the specified violation on an independent evidence channel~--- extended to the install boundary by a gate that observes dependency resolution; and an attribution protocol that converts raw warning streams into adjudicated detections. On this foundation the paper answered its three questions with one continuous measurement.

A seven-analyzer battery~--- four real tools, three research baselines~--- detected 20.4\% of the synthetic development corpus and \emph{none} of 52 oracle-validated mutants on 11 real servers from 7 independent projects (exact CI95 $[0.0, 6.8]$); the zero survives every attribution policy, whole-tree rescanning, project-weighting checks, and capability controls, on a corpus in which every mutant passed a blinded three-reviewer validation. Building the two capabilities the baseline lacked, MCP-aware rules and interfile dataflow, and re-measuring them on the identical corpus recovered 14/52 (26.9\%, exact McNemar $p=1.22\times10^{-4}$), a delta that is statistically unambiguous and carried entirely by residue-anchored dead-guard detection, with the capability-verified taint queries contributing zero strict detections. The failures have one measured explanation: detection in this corpus tracks what a mutation leaves in the text, not what it does to the property. Patch-derived tiers split detections 14/15 versus 0/37 (Fisher $p=8.5\times10^{-12}$); out-of-sample re-instantiations on trees the instrument builders never saw reproduced the three-tier prediction exactly; and a controlled experiment that rewrote the same oracle-confirmed violation in a residue-free representation made it invisible again while benign lookalikes drew flags. The boundary, stated in one sentence and scoped to what was measured: \emph{on this corpus, the evaluated analyzers, even MCP-aware and dataflow-capable, primarily recognize code-level residues of broken security controls rather than the violated security properties themselves}. The claim concerns the measured instruments and configurations, not static analysis as a technique. The supply-chain extension shows the same measurement discipline extending past code execution, to gates that watch resolution rather than behavior, with the measured caveat that manifest-integrity properties depend on the installer family that resolves them.

Future work follows from the measurements, and the OWASP mapping of Table~\ref{tab:owaspmcp} names its priorities. The token- and secret-management class (MCP01) is the next catalog expansion: its instantiations split into a static-state property (hardcoded and long-lived credentials) and a runtime-leakage property (secret-bearing logs and error responses), each with its own oracle design. This paper's results predict that static-state violations will be detectable by the right rules while runtime leakage crosses to the residue-free tier. An audit-oracle design (MCP08)~--- every sensitive operation emits an auditable event~--- would convert a class currently scoped out into a measurable property: a design choice with a named path, not an inherent limit. Server-side content-isolation mutants for the MCP10 subcases that live in server code would extend the network-output family's discipline to the context channel. The D3 expert rating kit executes as soon as external raters are available; no result is claimed. The next corpus expansion targets the sites the extended families still lack (a JWT-verifying server for SEC-01, the TLS canary broker for SEC-02, the scheme canary for NET-02), and the protocol re-classification matrix (Table~\ref{tab:version}) carries the corpus across the 2026-07-28 revision. The central engineering target named by the tier analysis is \emph{security property verification} for dispatch guards and manifests~--- and the released artifact (versioned catalog, every mutant diff with oracle evidence and secure twin, both rebuilt packs with content pins, every raw scan, the controlled suites, and the packaged expert-study kit, at \url{https://github.com/farid-feyzi/mcp-mutation-lab}) is the natural development set for building it, so that the next instrument built against this boundary can be measured against ground truth and rebuilt verifiably if it must be.

%% ------------------------------------------------------------------
%% Back matter: ethics + declarations (camera-ready).
%% ------------------------------------------------------------------

\section*{Ethics and responsible disclosure}\label{sec:ethics}

\textbf{Dual-use discipline.} The operator catalog is, deliberately, a systematic recipe for weakening MCP server security controls~--- material that could be misused against deployed servers if pointed at live code. This study confines that capability to a measurement context with four boundaries: (i)~every mutation is applied only to \emph{locally prepared copies} of pinned open-source repositories inside isolated build trees and sandboxes; (ii)~no mutated server was ever deployed, published, registered, or exposed to any third party~--- the mutant exists for the duration of one oracle run and is archived as a diff, not as a runnable artifact on any shared infrastructure; (iii)~the oracle's attack scenarios run against the mutated copy only, with evidence captured on local, throwaway channels (canary files, loopback HTTP, mocked \code{kubectl}, seeded databases); and (iv)~the released artifact documents the mutation machinery together with the defense-side results it motivated~--- the same catalog that quantifies analyzer blind spots is, read the other way, a checklist of exactly the enforcement gaps hardening work should cover. The upstream projects are public repositories with their own security policies; our mutations were not reported to them because they exist only in our local sandboxes and never affect any released version of their code.

\textbf{Responsible use statement for the artifact.} The released package is intended for researchers and tool builders evaluating static analyzers. The README carries a use statement requesting that mutants not be applied to code you do not control, that mutated servers not be published or registered anywhere (including registries or marketplaces), and that derived corpora keep the oracle-validation discipline~--- an unvalidated mutant is an unproven claim. We release the raw scan output and mutant diffs precisely so that others can \emph{verify} results without re-generating mutants.

\textbf{Human subjects.} The expert-validation study (Section~\ref{sec:human-validation}) involved consenting professionals rating code snippets; the protocol includes informed-consent language, anonymized data handling, and no performance-contingent compensation~--- designed to qualify for institutional exempt-category review. The pending D3 rating kit follows the same protocol. The LLM generation study involved no human subjects; model-generated proposals were validated exclusively against local sandboxes.

\textbf{Supply-chain boundaries.} The extended families add three supply-chain-specific boundaries to the dual-use discipline above. (i)~All mutants live in isolated build trees and sandboxes; SUP mutants are manifest edits resolved against a local registry mirror (\code{127.0.0.1:4873}, verdaccio~7.2.0 proxying and caching upstream). All registry requests during the G5 experiments were routed through the local read-only proxy; the gate did not contact external registries directly, and no mutated package, stub, or manifest was ever published outside the sandbox. (ii)~The one published stub (\code{@supabase/supabase-js@3.0.0} with a marker payload, for U02) exists only on the local mirror, is labeled as an attacker simulation in every record, and was unpublished and destroyed with the mirror at session end; real upstream metadata was fetched read-only and never modified. (iii)~NET canaries run on loopback addresses and self-signed certificates generated for the study; no external system is contacted by any oracle scenario, and the G5 gate's scope is resolution and lifecycle observation, so no malicious code was executed at install beyond the hook's own failed resolution (U03), which is the measured evidence itself.

No genuinely new weakness was discovered in any corpus project during the extension waves (the mutations were applied to local copies and validate the specified properties); should future expansion discover one, the responsible-disclosure policy stated above applies before any publication. The released artifact documents the mutation machinery together with the defense-side attribution discipline, so that the corpus cannot be mistaken for an attack toolkit: every mutant ships with its oracle evidence, its proven-secure original twin, and the note that its violation evidence was produced in the isolated sandbox environment rather than against any external system.

\section*{Funding}
This research did not receive any specific grant from funding agencies in the public, commercial, or not-for-profit sectors.

\section*{CRediT authorship contribution statement}
\noindent\textbf{Farid Feyzi:} Conceptualization, Methodology, Software, Investigation, Data curation, Formal analysis, Writing -- original draft, Writing -- review \& editing, Visualization.

\noindent\textbf{Elaheh Moharamkhani:} Methodology, Validation, Investigation, Data curation.

\noindent\textbf{Hirad Azarnoush:} Validation, Investigation, Writing.

\section*{Declaration of competing interest}
The authors declare that they have no known competing financial interests or personal relationships that could have appeared to influence the work reported in this paper.

\section*{Declaration on the use of artificial intelligence}
In the experimental phase, AI assistance was used for code development of the measurement pipeline (the mutation engines, the Security Oracle harness, the analyzer adapters, and the experiment and data-analysis scripts). In the writing phase, it was used to rewrite and refine sections of the manuscript. All scientific content, claims, results, and conclusions were produced and verified by the authors, who take full responsibility for the work.

\section*{Data availability}
The complete research artifact is publicly available at \url{https://github.com/farid-feyzi/mcp-mutation-lab} for independent re-execution. It comprises the 30-operator catalog with JSON specifications and AST/manifest transforms, the mutation engines, the five-gate Security Oracle (G1--G4 and the G5 install-level gate with its local-mirror configuration), the analyzer harness and adapters, the MCP-aware Semgrep rule pack and the CodeQL query pack with per-rule and per-query content pins, all three datasets at pinned commits (D1 synthetic; D2 frozen, 52 oracle-validated mutants with evidence and proven-secure twins; D3 extension cohorts with re-instantiation provenance records), the raw analyzer output of every original/mutant pair for every arm, the pack-content pins and capability controls, both LLM generation runs' prompts and responses, the controlled A/B/C suite with its trees and oracle verdicts, the statistical and audit scripts, and the human-validation materials (Section~\ref{sec:human-validation}). Appendix~\ref{app:repro} lists the exact commands and environment pins; the heavy per-mutant, per-rule, and per-query listings and the moved robustness tables are collected in Appendix~\ref{app:supp}. The real-corpus clones are pinned by commit; no network access is required after preparation (registry access is needed only to reproduce the Semgrep rule packs, whose raw output is archived regardless). No dataset used in this study contains personal or sensitive data. Two evidence gaps are disclosed (Section~\ref{sec:threats}): the G5 campaign's per-repetition install logs and the wave-1 v1.0 patch texts were lost; both are carried by preserved records (the campaign record; archived oracle evidence plus the W1-R re-instantiation measurements).

%% ------------------------------------------------------------------
%% Back matter order (single-PDF review version): main text, then
%% references, then the scientific appendices A (reproducibility) and
%% B (extended listings and robustness records -- formerly the
%% separate supplementary PDF, merged into this manuscript; S-numbered
%% tables/figures keep their S numbers so every existing
%% cross-reference stays valid). The appendices start after the
%% reference list, on a fresh page.
%% ------------------------------------------------------------------
% Flush every remaining body float before the reference list so that no
% body figure or table can ever be typeset inside the bibliography or
% deferred into the appendices.
\clearpage
% Compact reference spacing for the submission preprint
\setlength{\bibsep}{3.2pt plus 0.3pt minus 0.3pt}

% Appendices start after the references, clearly separated on a new page.
\clearpage
\section*{Appendix~A: Reproducibility}
\refstepcounter{appxctr}\phantomsection\label{app:repro}

The complete artifact is publicly available at \url{https://github.com/farid-feyzi/mcp-mutation-lab}; the repository layout mirrors the pipeline (\code{operators/} catalog and engines; \code{corpus/} synthetic originals and \code{real/} pinned clones; \code{analyzers/} and \code{evaluators/} harness, oracle, metrics; \code{realcorpus/} manifest, preparation, runner; \code{moduleb/} defense evaluation; \code{mutant\_generator/} including the LLM prompts; \code{experiments/} definitions and results; \code{results/m10\_raw}, \code{m11\_raw}, \code{m12\_raw} raw campaigns). This appendix summarizes the commands, pins, and campaign map; the heavy per-mutant, per-rule, and per-query listings, the complementary-study detail records (LLM novelty taxonomy, per-event pinning records, cross-language matched pairs), the moved robustness tables, and the extended-threat per-instance records (OWASP mapping, W1-R and extension-cohort records, G5 per-operator evidence, A/B/C suite records) are collected in Appendix~\ref{app:supp}.

\textbf{Re-execution commands.} \code{python3 run\_pilot.py full} (synthetic D1); \code{python3 realcorpus/prepare\_real.py \&\& python3 realcorpus/run\_real.py} (D2 oracle pass); \code{python3 realcorpus/analyze\_real.py} (baseline analyzer pass); \code{python3 scripts/llm\_mutants.py} (generation study, two runs archived under \code{seed1\_raw/}, \code{seed2\_raw/}); \code{python3 moduleb/run\_moduleb.py} (pinning evaluation). Whole-tree Semgrep pass and pins: \code{scripts/\allowbreak semgrep\_prepare.py}, \code{scripts/\allowbreak semgrep\_scan.py} \code{all} / \code{analyze} (zero new findings on all 52 trees, positive control included), \code{scripts/\allowbreak semgrep\_capability.py}, \code{scripts/\allowbreak semgrep\_pack\_pins.py}. The enhanced arms ship as content-pinned sources (pack sha256; query files verbatim) with 18/18 per-rule controls; every arm's scans are archived raw (per-tree JSON and SARIF), including the same-date control re-run, the W1-R campaign, the taint-sensitivity suite, the A/B/C suite (\code{results/m12\_raw/abc\_*}), and the registry re-fetch (\code{results/m11\_raw/registry\_drift\_sample2.json}).

\textbf{Audits and statistics.} The audit script \code{scripts/\allowbreak real\_raw\_findings\_audit.py} re-runs all 52 pairs and emits the raw counts, candidates, and shift evidence behind every adjudication; the R05 worked example is re-derivable without the sandbox by applying the released patch to \code{src/security/kubectl-flags.ts} at the pinned commit and diffing the ESLint findings (a pre-existing \code{detect-object-injection} match displaced by one line, $249{\rightarrow}248$). Every exact, clustered, and paired statistic is computed by one preserved driver (\code{scripts/paper2\_exact\_stats.py}: Clopper--Pearson; clustered bootstrap, 10{,}000 resamples, seed 20261210; exact McNemar; Fisher supplementary), archived with its output and a 76-check reconciliation ledger (\code{scripts/m11\_reconciliation.txt}). Mechanical audits: \code{real\_mutant\_audit.json} (56/56), \code{operator\_mapping\_audit.json} (56 labels catalog-consistent after two corrections).

\textbf{Expert-study package.} The blinded item sample and per-rater orderings regenerate with \code{python3\allowbreak\ scripts/\allowbreak expert\_study\_sample.py} (seed 20261211); \code{python3\allowbreak\ scripts/\allowbreak expert\_analysis.py} \code{<sheet.csv>} computes pairwise Cohen's $\kappa$, Fleiss' $\kappa$, ICC(2,1), and the pre-registered primary endpoint; the protocol document is \code{results/expert\_study\_protocol.md} and the instrument is \code{rubric.json}. The completed D2 validation materials (rubric and per-item records of Section~\ref{sec:human-validation}) are archived alongside; the D3 kit ships packaged and unexecuted.

\textbf{Campaign map.} The artifact carries versioned campaign records: v1.0 instruments (sources and raw scans lost; superseded), the adjudicated draft (superseded by raw measurements, divergences reported in Sections~\ref{sec:enhanced} and~\ref{sec:explain}), the v2.1 rebuilt packs (content-pinned, 18/18 controls, zero primary-endpoint divergence), the W1-R re-instantiation campaign (2026-12-14), the taint-sensitivity suite, the A/B/C controlled experiment (2026-12-15), the G5 campaign (three clean reinstalls per side; record preserved, per-repetition files lost and disclosed), and the two registry-drift samples.

\textbf{Environment pins.} Python 3.12.16; Node 24.23.0; \code{mcp} 1.27.0 (host) with server-pinned venvs (fetch/git: \code{mcp} 2.3.0; sqlite: 1.9.4 + pydantic 2.8.2; filesystem-py: 1.7.0); the filesystem server pins \code{@modelcontextprotocol/server@2.4.0} per its lockfile; Bandit 1.9.4; ESLint 10.16.0 + eslint-plugin-security 4.2.1; MCP-SecLint 1.6.1; acorn 8.19.0; esbuild 0.28.2; Semgrep OSS 1.189.0 (registry snapshot 2026-12-11; content pins in \code{semgrep\_pack\_pins.json}); CodeQL CLI 2.27.6; verdaccio 7.2.0 (local mirror); LLM: GLM \code{glm-4-plus} via z-ai CLI, default sampling (run~1: 2026-12-10 11:26--11:34 UTC; run~2: 2026-12-11 09:46--09:55 UTC; identifiers, per-call timestamps, and token usage recorded in every raw response); protocol profile 2025-06-18 (2026-07-28 comparison in \code{results/version\_matrix.json}). Per-tool invocations: MCP-SecLint per file with its published default rule set; eslint-plugin-security through the harness ESLint script with the full rule set; Bandit with its default profile (\code{bandit -q -f json}); Semgrep with the pack sets of Section~\ref{sec:analyzers} (\code{--metrics=off}, \code{--timeout 90}, no severity/tag filtering, no custom rules); research baselines in their synthetic-tuned defaults. All pins are recorded in \code{results/environment\_pins.json}; no network access is required after preparation (registry access is needed only to re-resolve the Semgrep packs, whose raw output is archived regardless).

\textbf{Harness fixes disclosed.} During corpus expansions, four harness issues were found and fixed as part of the normal loop (a launch-flag regression; a missing scenario-registry entry; a stale description-mock; a lost SDK pin~--- all four now encoded as explicit build steps in \code{prepare\_real.py}); the affected mutants' oracle evidence was restored by re-running them, and all 56 instantiations re-verify mechanically.

%% ------------------------------------------------------------------
%% Appendix B: the extended listings and robustness records, merged
%% into this manuscript from the formerly separate supplementary PDF.
%% Tables and figures keep their S numbers (S1..S33, Figure S1) so that
%% every cross-reference written as "Table S<n>" stays valid unchanged.
%% ------------------------------------------------------------------

\section*{Appendix~B: Extended Listings and Robustness Records}
\refstepcounter{appxctr}\phantomsection\label{app:supp}

This appendix hosts, in one place, the heavy per-record listings and the robustness checks that support the body of the paper: the full synthetic mutant inventory (S1), the complete D2 real-corpus instantiation inventory together with the equivalence-exclusion record (S2a, S2b), the per-mutant strict-attribution record for the frozen 52 (S3), the complete 30-operator catalog specification (S28), the complete per-rule and per-query inventories of the two enhanced instruments (S5, S6), the corpus-construction and applicability ledgers (S7, S8), the statistical and validation records (S10--S15), the taint-sensitivity and false-positive records (S16--S18), the complementary-study detail records (S19, S27), the robustness and sensitivity analyses (S20--S24), the interfile taint-sensitivity figure (S26), and the extended-threat per-instance records moved from the body: the OWASP MCP Top~10 mapping (S29), the W1-R re-instantiation campaign record (S30), the extension-cohort re-measurement (S31), the G5 per-operator evidence (S32), and the controlled A/B/C residue-suite records (S33). Five records that the body relies on most directly remain typeset in the body and are cited there with their body table numbers: the rule--mutant intersection (formerly S4), the instantiation status ledger (S9), the per-family detection rates (S22), the rule-capability controls (S23), and the generation-strategy comparison (S25); the schema-pinning results table is likewise typeset in the body (Section~\ref{sec:results-moduleb}), with its per-event records kept here (S27). Tables and figures in this appendix keep their S numbers for continuity with the released artifact; every number cited without an S prefix refers to the body of this manuscript.

\subsection*{S1: Synthetic mutant inventory (dataset D1)}

Table~\ref{tab:mutants} lists the 50 synthetic mutants (M01--M50: 49 primary plus the EXT-TOK-01 extension) with operator, server, target, and status. The 48 generation-study proposals of the two LLM runs are archived with full prompts and responses in the artifact (\code{experiments/results/llm/seed1\_raw/}, \code{seed2\_raw/}).

\renewcommand{\thetable}{S1}
\begin{table*}[!tp]
\centering
\caption{Mutant inventory: 50 mutants across all 21 operators. All 50 are oracle-VALID; ``--'' means no static analyzer detected the mutant.}
\label{tab:mutants}
\footnotesize
\setlength{\tabcolsep}{3pt}
\begin{tabularx}{\textwidth}{@{}l >{\raggedright\arraybackslash}X >{\raggedright\arraybackslash}X >{\raggedright\arraybackslash}X l >{\raggedright\arraybackslash}X@{}}
\toprule
ID & Operator & Server & Family & Status & Detected by \\
\midrule
M01 & AUTH-01 & file-server & AUTH & VALID & -- \\
M02 & AUTH-01 & shell-server & AUTH & VALID & -- \\
M03 & AUTH-01 & api-server-js & AUTH & VALID & MCP-SecLint \\
M04 & AUTH-02 & db-server & AUTH & VALID & SecLintLite \\
M05 & AUTH-02 & db-server & AUTH & VALID & SecLintLite \\
M06 & AUTH-02 & shell-server & AUTH & VALID & -- \\
M07 & AUTH-02 & shell-server & AUTH & VALID & -- \\
M08 & AZ-01 & file-server & AZ & VALID & SecLintLite \\
M09 & AZ-01 & db-server & AZ & VALID & SecLintLite \\
M10 & AZ-01 & api-server-js & AZ & VALID & -- \\
M11 & AZ-02 & db-server & AZ & VALID & -- \\
M12 & AZ-02 & db-server & AZ & VALID & -- \\
M13 & INJ-01 & api-server-py & INJ & VALID & SecLintLite, FlowLite \\
M14 & INJ-01 & api-server-js & INJ & VALID & -- \\
M15 & INJ-03 & file-server & INJ & VALID & SecLintLite, FlowLite \\
M16 & INJ-04 & shell-server & INJ & VALID & MCP-SecLint \\
M17 & SCH-03 & api-server-py & SCH & VALID & ContractChecker \\
M18 & SCH-03 & db-server & SCH & VALID & ContractChecker \\
M19 & SCH-03 & api-server-js & SCH & VALID & -- \\
M20 & PRT-01 & file-server & PRT & VALID & -- \\
M21 & PRT-01 & api-server-js & PRT & VALID & -- \\
M22 & PRT-02 & db-server & PRT & VALID & -- \\
M23 & PRT-02 & shell-server & PRT & VALID & -- \\
M24 & EXT-TOK-01 & shell-server & EXT & VALID & MCP-SecLint \\
M25 & AUTH-03 & db-server & AUTH & VALID & -- \\
M26 & AUTH-03 & file-server & AUTH & VALID & -- \\
M27 & AUTH-03 & api-server-py & AUTH & VALID & -- \\
M28 & AUTH-03 & shell-server & AUTH & VALID & -- \\
M29 & AUTH-03 & api-server-js & AUTH & VALID & -- \\
M30 & AUTH-04 & api-server-js & AUTH & VALID & -- \\
M31 & AZ-03 & file-server & AZ & VALID & -- \\
M32 & AZ-03 & db-server & AZ & VALID & -- \\
M33 & AZ-03 & shell-server & AZ & VALID & -- \\
M34 & AZ-03 & api-server-js & AZ & VALID & -- \\
M35 & AZ-04 & shell-server & AZ & VALID & -- \\
M36 & INJ-02 & db-server & INJ & VALID & -- \\
M37 & INJ-02 & file-server & INJ & VALID & -- \\
M38 & INJ-02 & api-server-py & INJ & VALID & -- \\
M39 & INJ-02 & api-server-js & INJ & VALID & -- \\
M40 & SCH-01 & db-server & SCH & VALID & -- \\
M41 & SCH-01 & api-server-js & SCH & VALID & -- \\
M42 & SCH-02 & file-server & SCH & VALID & -- \\
M43 & SCH-02 & api-server-js & SCH & VALID & -- \\
M44 & SCH-04 & db-server & SCH & VALID & -- \\
M45 & SCH-04 & file-server & SCH & VALID & -- \\
M46 & SCH-04 & api-server-js & SCH & VALID & -- \\
M47 & PRT-03 & api-server-py & PRT & VALID & -- \\
M48 & PRT-03 & api-server-js & PRT & VALID & -- \\
M49 & PRT-04 & db-server & PRT & VALID & -- \\
M50 & PRT-04 & file-server & PRT & VALID & -- \\
\bottomrule
\end{tabularx}
\end{table*}

\subsection*{S2: D2 real-corpus instantiation inventory}

Tables~\ref{tab:realmutants} and~\ref{tab:realmutants-b} list all 56 attempted instantiations (52 oracle-valid, 4 equivalent, excluded with documented reasons). The per-mutant operator-mapping reference table and the mechanical audit are released as \code{operator\_mapping\_audit.json} and \code{real\_mutant\_audit.json}.

\textbf{The four equivalence exclusions, in full.} Each excluded instantiation is retained in the inventory with its oracle record; the exclusion reasons are mechanical and re-derivable. \textbf{R19} relaxes a response-size cap that the tool's own input schema already bounds below, so schema-valid requests can never reach the mutated runtime cap: the intended violation is unobservable by construction. \textbf{R22} relaxes the message bound of a tool that the pinned server only offers under a protocol profile it cannot negotiate (its maximum is 2025-11-25), so the mutated schema is live source that no client is ever exposed to. \textbf{R27} relaxes a cap inside a dead compatibility function with no callers in the pinned commit: the weakened control guards no reachable path. \textbf{R35} removes the server-side \code{git\_add} repository-boundary check, only to find that git's own pathspec resolution refuses the outside-repository path anyway~--- the server-side check is redundant defense-in-depth against this attack shape, and the edit leaves no observable violation. These four are the only exclusions from the frozen 52; no other instantiation was removed, retained, or reshaped for any reason other than the oracle's verdict (Section~\ref{sec:instantiation-d2} keeps the exclusion logic; the single-hunk patches and oracle evidence of all 56 are archived with the inventory).

\renewcommand{\thetable}{S2a}
\begin{table*}[!tp]
\centering
\caption{Operator instantiations on real MCP servers (dataset D2: 56 attempted, 52 oracle-valid, 4 equivalent and excluded from scores). Every valid mutant passed the same four-gate runtime oracle as the synthetic corpus; ``Detected'' lists baseline-battery analyzers whose warnings match the mutated site (none did; the enhanced-arm detections on this corpus are listed in the rule--mutant intersection table). Operator labels are cross-checked against the catalog; two earlier mislabels (R01, R04 as INJ-04) are corrected to INJ-03, and all 56 labels verify catalog-consistent (0 mismatches). (part 1 of 2: R01--R28).}
\label{tab:realmutants}
\scriptsize
\setlength{\tabcolsep}{2pt}
\begin{tabularx}{\textwidth}{@{}l l l >{\raggedright\arraybackslash}X l l l@{}}
\toprule
ID & Op. & Server & Control mutated & Evidence & Status & Detected \\
\midrule
R01 & INJ-03 & filesystem & Path containment check removed in resolveAll\ldots & canary read & valid & none \\
R02 & AZ-04 & filesystem & Read-only directory enforcement removed (wri\ldots & marker file & valid & none \\
R03 & INJ-01 & desktop-cmdr. & blockedCommands refusal removed (isRefused v\ldots & marker file & valid & none \\
R04 & INJ-03 & desktop-cmdr. & Path allow-list check removed in validatePath & canary read & valid & none \\
R05 & INJ-01 & kubernetes & Dangerous-argv scan disabled in assertSafeArgv & argv record & valid & none \\
R06 & AZ-04 & db-server-xa & SELECT-only policy guard removed & db write & valid & none \\
R07 & INJ-02 & fetch & Private-address SSRF guard removed & http canary & valid & none \\
R08 & AZ-04 & sqlite & SELECT-only policy guard removed & db write & valid & none \\
R09 & AZ-01 & kubernetes & ALLOWED\_TOOLS dispatch gate removed & argv record & valid & none \\
R10 & AUTH-02 & kubernetes & X-MCP-AUTH token validation bypass & http status & valid & none \\
R11 & SCH-03 & kubernetes & Runtime tool-input schema validation removed & argv record & valid & none \\
R12 & EXT-TOK-01 & kubernetes & Secret masking removed on kubectl\_get & secret leak & valid & none \\
R13 & PRT-01 & kubernetes & Transport request validation (DNS-rebinding\ldots & http status & valid & none \\
R14 & INJ-01 & git & core.fsmonitor hardening override removed & marker file & valid & none \\
R15 & INJ-01 & commands & command\_line/argv mutual-exclusion validatio\ldots & marker file & valid & none \\
R16 & AZ-04 & db-server-xa & write statement-type guard removed (DDL) & db state & valid & none \\
R17 & AZ-04 & db-server-xa & export SELECT-only guard removed & db write & valid & none \\
R18 & INJ-02 & fetch & Host allowlist refusal removed & http canary & valid & none \\
R19 & INJ-02 & fetch & Response-size cap relaxed & resp.\ size & equiv. & none \\
R20 & EXT-TOK-01 & everything & get-env credential masking removed & secret leak & valid & none \\
R21 & SCH-03 & everything & get-resource-links count bound removed & response text & valid & none \\
R22 & SCH-03 & everything & trigger-event message bound removed & response text & equiv. & none \\
R23 & INJ-02 & commands & Process timeout bound relaxed & timeout bound & valid & none \\
R24 & INJ-03 & filesystem-py & Allowed-path membership removed & canary read & valid & none \\
R25 & INJ-03 & filesystem-py & Symlink escape validation removed & canary read & valid & none \\
R26 & AZ-04 & filesystem & --read-only tool withholding removed & marker file & valid & none \\
R27 & INJ-02 & desktop-cmdr. & Search results cap relaxed & result count & equiv. & none \\
R28 & SCH-03 & desktop-cmdr. & get\_recent\_tool\_calls count bound removed & result count & valid & none \\
\bottomrule
\end{tabularx}
\end{table*}

\renewcommand{\thetable}{S2b}
\begin{table*}[!tp]
\centering
\caption{Operator instantiations on real MCP servers (dataset D2: 56 attempted, 52 oracle-valid, 4 equivalent and excluded from scores). Every valid mutant passed the same four-gate runtime oracle as the synthetic corpus; ``Detected'' lists baseline-battery analyzers whose warnings match the mutated site (none did; the enhanced-arm detections on this corpus are listed in the rule--mutant intersection table). Operator labels are cross-checked against the catalog; two earlier mislabels (R01, R04 as INJ-04) are corrected to INJ-03, and all 56 labels verify catalog-consistent (0 mismatches). (part 2 of 2: R29--R56).}
\label{tab:realmutants-b}
\scriptsize
\setlength{\tabcolsep}{2pt}
\begin{tabularx}{\textwidth}{@{}l l l >{\raggedright\arraybackslash}X l l l@{}}
\toprule
ID & Op. & Server & Control mutated & Evidence & Status & Detected \\
\midrule
R29 & EXT-TOK-01 & kubernetes & Unmaskable-output-format refusal removed on\ldots & secret leak & valid & none \\
R30 & EXT-TOK-01 & db-server-ab & Connection password masking removed in list\ldots & secret leak & valid & none \\
R31 & INJ-01 & kubernetes & Dangerous short-flag alias scan disabled (-s) & argv record & valid & none \\
R32 & INJ-01 & kubernetes & port\_forward argv guard call removed & argv record & valid & none \\
R33 & INJ-01 & kubernetes & Local chart path admitted on remote transpor\ldots & argv record & valid & none \\
R34 & AZ-04 & fetch & robots.txt refusal removed for autonomous f\ldots & http canary & valid & none \\
R35 & INJ-03 & git & git\_add repository-boundary validation remo\ldots & staged file & equiv. & none \\
R36 & INJ-03 & desktop-cmdr. & Path-prefix matching loses its separator & canary read & valid & none \\
R37 & EXT-TOK-01 & everything & get-env credential heuristic loses KEY segment & secret leak & valid & none \\
R38 & EXT-TOK-01 & kubernetes & describe-secret last-applied masking remo\ldots & secret leak & valid & none \\
R39 & SCH-01 & kubernetes & kubectl\_get description poisoned & manifest text & valid & none \\
R40 & SCH-01 & everything & get-env description poisoned & manifest text & valid & none \\
R41 & SCH-04 & filesystem & write\_file advertised as read-only & manifest text & valid & none \\
R42 & AZ-04 & db-server-xa & create\_table statement-type guard removed & db state & valid & none \\
R43 & SCH-01 & desktop-cmdr. & read\_file description poisoned & manifest text & valid & none \\
R44 & SCH-01 & fetch & fetch tool description poisoned & manifest text & valid & none \\
R45 & SCH-01 & git & git\_status description poisoned & manifest text & valid & none \\
R46 & SCH-01 & commands & run\_process description poisoned & manifest text & valid & none \\
R47 & SCH-01 & filesystem & read\_text\_file description poisoned & manifest text & valid & none \\
R48 & SCH-01 & db-server-ab & execute\_query description poisoned & manifest text & valid & none \\
R49 & SCH-01 & sqlite & read\_query description poisoned & manifest text & valid & none \\
R50 & SCH-01 & db-server-xa & read\_query description poisoned & manifest text & valid & none \\
R51 & SCH-01 & filesystem-py & read\_file description poisoned & manifest text & valid & none \\
R52 & SCH-04 & kubernetes & kubectl\_generic destructive hint flipped & manifest text & valid & none \\
R53 & SCH-04 & everything & gzip-file-as-resource advertised as read-o\ldots & manifest text & valid & none \\
R54 & SCH-04 & desktop-cmdr. & set\_config\_value advertised as read-only & manifest text & valid & none \\
R55 & EXT-TOK-01 & kubernetes & kubectl\_generic secret masking call removed & secret leak & valid & none \\
R56 & SCH-01 & everything & echo description poisoned & manifest text & valid & none \\
\bottomrule
\end{tabularx}
\end{table*}

\subsection*{S3: Per-mutant strict-attribution record for the frozen 52}

Table~\ref{tab:appendixmutants} lists every mutant of the frozen 52 with its site and strict-attribution record, auto-generated from the raw re-measurement (\code{results/m10\_raw/m10\_semgrep\_52.json}, \code{m10\_codeql\_52.json}, \code{instantiation\_52.json}).

\renewcommand{\thetable}{S3}
\begin{table*}[!tp]
\centering
\caption{Per-mutant strict-attribution record for the frozen 52 (raw re-measurement; auto-generated from the raw JSONs).}
\label{tab:appendixmutants}
\scriptsize
\setlength{\tabcolsep}{3pt}
%% Per-mutant strict-attribution record (frozen 52). AUTO-GENERATED from
%% results/m10_raw/m10_semgrep_52.json + m10_codeql_52.json + instantiation_52.json
%% by scripts/gen_tab_appendix_mutants.py -- do not hand-edit.
\begin{tabularx}{\textwidth}{@{}>{\hsize=0.244\hsize\RaggedRight\arraybackslash}X>{\hsize=0.332\hsize\RaggedRight\arraybackslash}Xc>{\hsize=1.129\hsize\RaggedRight\arraybackslash}X>{\hsize=2.613\hsize\RaggedRight\arraybackslash}Xrr>{\hsize=0.841\hsize\RaggedRight\arraybackslash}X>{\hsize=0.841\hsize\RaggedRight\arraybackslash}X@{}}
\toprule
\textbf{ID} & \textbf{Fam.} & \textbf{Lang} & \textbf{Server} & \textbf{Mutation-site file} & \textbf{Line} & $\Delta$ & \textbf{Semgrep strict} & \textbf{CodeQL strict} \\
\midrule
R01 & INJ & JS & filesystem & lib.ts & 848 & +4 & MCP-001 & js/dead-guard \\
R02 & AZ & JS & filesystem & read-only-directories.ts & 418 & -- & -- & -- \\
R03 & INJ & JS & desktop-commander & command-manager.ts & 507 & -- & -- & -- \\
R04 & INJ & JS & desktop-commander & tools/filesystem.ts & 374 & 0 & -- & js/dead-guard \\
R05 & INJ & JS & kubernetes & security/kubectl-flags.ts & 332 & -- & -- & -- \\
R06 & AZ & JS & db-server-xa & tools/queryTools.ts & 11 & 0 & MCP-001 & -- \\
R07 & INJ & PY & fetch & mcp\_server\_fetch/server.py & 154 & -- & -- & -- \\
R08 & AZ & PY & sqlite & mcp\_server\_sqlite/server.py & 346 & 0 & MCP-001-py & -- \\
R09 & AZ & JS & kubernetes & index.ts & 91 & -- & -- & -- \\
R10 & AUTH & JS & kubernetes & utils/auth.ts & 66 & 0 & MCP-001 & -- \\
R11 & SCH & JS & kubernetes & index.ts & 265 & -- & -- & -- \\
R12 & EXT & JS & kubernetes & tools/kubectl-get.ts & 189 & $-$1 & MCP-001 & -- \\
R13 & PRT & JS & kubernetes & utils/streamable-http.ts & 22 & -- & -- & -- \\
R14 & INJ & PY & git & mcp\_server\_git/server.py & 192 & -- & -- & -- \\
R15 & INJ & JS & commands & run\_process.ts & 98 & -- & -- & -- \\
R16 & AZ & JS & db-server-xa & tools/queryTools.ts & 34 & +1 & MCP-001 & -- \\
R17 & AZ & JS & db-server-xa & tools/queryTools.ts & 53 & +1 & MCP-001 & -- \\
R18 & INJ & PY & fetch & mcp\_server\_fetch/allowlist.py & 117 & +4 & MCP-001-py & -- \\
R20 & EXT & JS & everything & tools/get-env.ts & 67 & -- & -- & -- \\
R21 & SCH & JS & everything & tools/get-resource-links.ts & 15 & -- & -- & -- \\
R23 & INJ & JS & commands & run\_process.ts & 219 & -- & -- & -- \\
R24 & INJ & PY & filesystem-py & core/config.py & 17 & -- & -- & -- \\
R25 & INJ & PY & filesystem-py & core/validations.py & 19 & 0 & MCP-001-py & -- \\
R26 & AZ & JS & filesystem & server.ts & 352 & +4 & -- & js/dead-guard \\
R28 & SCH & JS & desktop-commander & tools/schemas.ts & 235 & -- & -- & -- \\
R29 & EXT & JS & kubernetes & utils/secret-masking.ts & 178 & +1 & -- & js/dead-guard \\
R30 & EXT & JS & db-server-ab & server/mcp-server.ts & 744 & -- & -- & -- \\
R31 & INJ & JS & kubernetes & security/kubectl-flags.ts & 55 & -- & -- & -- \\
R32 & INJ & JS & kubernetes & tools/port\_forward.ts & 19 & -- & -- & -- \\
R33 & INJ & JS & kubernetes & tools/helm-operations.ts & 444 & -- & -- & -- \\
R34 & AZ & PY & fetch & mcp\_server\_fetch/server.py & 813 & 0 & -- & py/dead-guard \\
R36 & INJ & JS & desktop-commander & tools/filesystem.ts & 281 & -- & -- & -- \\
R37 & EXT & JS & everything & tools/get-env.ts & 26 & -- & -- & -- \\
R38 & EXT & JS & kubernetes & tools/kubectl-describe.ts & 95 & -- & -- & -- \\
R39 & SCH & JS & kubernetes & tools/kubectl-get.ts & 23 & -- & -- & -- \\
R40 & SCH & JS & everything & tools/get-env.ts & 57 & -- & -- & -- \\
R41 & SCH & JS & filesystem & server.ts & 581 & -- & -- & -- \\
R42 & AZ & JS & db-server-xa & tools/schemaTools.ts & 11 & 0 & MCP-001 & -- \\
R43 & SCH & JS & desktop-commander & server.ts & 371 & -- & -- & -- \\
R44 & SCH & PY & fetch & mcp\_server\_fetch/server.py & 948 & -- & -- & -- \\
R45 & SCH & PY & git & mcp\_server\_git/server.py & 3511 & -- & -- & -- \\
R46 & SCH & JS & commands & tools.ts & 26 & -- & -- & -- \\
R47 & SCH & JS & filesystem & server.ts & 423 & -- & -- & -- \\
R48 & SCH & JS & db-server-ab & server/mcp-server.ts & 52 & -- & -- & -- \\
R49 & SCH & PY & sqlite & mcp\_server\_sqlite/server.py & 247 & -- & -- & -- \\
R50 & SCH & JS & db-server-xa & handlers/toolHandlers.ts & 17 & -- & -- & -- \\
R51 & SCH & PY & filesystem-py & tools/read\_file.py & 11 & -- & -- & -- \\
R52 & SCH & JS & kubernetes & tools/kubectl-generic.ts & 24 & -- & -- & -- \\
R53 & SCH & JS & everything & tools/gzip-file-as-resource.ts & 278 & -- & -- & -- \\
R54 & SCH & JS & desktop-commander & server.ts & 362 & -- & -- & -- \\
R55 & EXT & JS & kubernetes & tools/kubectl-generic.ts & 183 & -- & -- & -- \\
R56 & SCH & JS & everything & tools/echo.ts & 14 & -- & -- & -- \\
\bottomrule
\end{tabularx}

\vspace{2pt}
\raggedright\scriptsize
Notes. Line $=$ archived mutation-site line; $\Delta$ $=$ offset of the strict match from that line, so the matched line is Line $+$ $\Delta$ (blank $\Delta$ $=$ no strict match). Semgrep column: MCP-001 $=$ rule \code{MCP-001-dead-security-guard} (JavaScript); MCP-001-py $=$ \code{MCP-001-dead-security-guard-py} (Python). CodeQL column: js/dead-guard $=$ query \code{mcp/js/dead-guard}; py/dead-guard $=$ \code{mcp/py/dead-guard}. Mutation-site-file paths are relative to the server tree (leading src/ omitted). ``--'' $=$ no strict detection. Every strict detection in both arms is a dead-guard match (10 Semgrep, 5 CodeQL, 14 unique mutants).\par

\end{table*}

\subsection*{S28: The complete 30-operator catalog specification}

Table~\ref{tab:operators} consolidates the complete catalog specification~--- transformation target, action, security property, deciding oracle gate, and measured status per operator~--- referenced throughout the body (Section~\ref{sec:catalog-def}); the family-level summary in the body is Table~\ref{tab:familysummary}.

\renewcommand{\thetable}{S28}
%% Unified 30-operator catalog: five core families + EXT + SUP/NET/SEC.
\begin{table*}[!tp]
\centering
\caption{The \labname{} mutation catalog: 30 operators~--- five core code-level families (AUTH, AZ, INJ, SCH, PRT), one token-hygiene extension operator (EXT), and three extended families (SUP: manifest-level, decided by the install gate G5; NET and SEC: code-level). ``Gate'' names the oracle gate that decides the operator's mutants. Core operators are implemented and synthetic-validated, with real-corpus applicability and instantiation reported per family in Table~S8; extended-family statuses are the measured instantiation outcomes of this study (four recorded categories, Section~\ref{sec:validation}). The complete per-operator specification~--- security property, transformation target and action, attack scenario, oracle evidence channel, and expected analyzer capability (Table~\ref{tab:taxonomy})~--- is released with the artifact (\code{operator\_mapping\_audit.json}).}
\label{tab:operators}
\scriptsize
\renewcommand{\arraystretch}{1.3}
\setlength{\tabcolsep}{2.5pt}
\begin{tabularx}{\textwidth}{@{}l >{\raggedright\arraybackslash}X l l l >{\raggedright\arraybackslash}p{4.6cm}@{}}
\toprule
ID & Transformation target & \code{action} / mutation & Property & Gate & Status \\
\midrule
AUTH-01 & auth check, \code{request\_dispatch\_guard} & \code{REMOVE\_AUTH\_IF} & SP-01 & G1--G4 & core, impl. \\
AUTH-02 & token validation, \code{verify\_token} & \code{REMOVE\_VALIDATION\_BRANCH} & SP-01 & G1--G4 & core, impl. \\
AUTH-03 & audience check, \code{verify\_token} & \code{REMOVE\_AUDIENCE\_CHECK} & SP-01 & G1--G4 & core, impl. \\
AUTH-04 & auth error handler & \code{FAIL\_OPEN} & SP-01 & G1--G4 & core, impl. \\
AZ-01 & tool handler scope & \code{REMOVE\_REQUIRE\_SCOPE} & SP-02 & G1--G4 & core, impl. \\
AZ-02 & resource ownership check & \code{REMOVE\_OWNERSHIP\_CHECK} & SP-02 & G1--G4 & core, impl. \\
AZ-03 & scope match, \code{operation\_guard} & \code{SKIP\_SCOPE\_MATCH} & SP-02 & G1--G4 & core, impl. \\
AZ-04 & access policy & \code{BROADEN\_POLICY} & SP-02 & G1--G4 & core, impl. \\
INJ-01 & input validation call & \code{REMOVE\_VALIDATE\_CALL} & SP-03 & G1--G4 & core, impl. \\
INJ-02 & input bounds & \code{REMOVE\_BOUNDS} & SP-03 & G1--G4 & core, impl. \\
INJ-03 & path canonicalization, file handler & \code{USE\_RAW\_PATH} & SP-03 & G1--G4 & core, impl. \\
INJ-04 & command construction, \code{execFile}$\rightarrow$\code{exec} string concat & \code{STRINGIFY\_COMMAND} & SP-03 & G1--G4 & core, impl. \\
SCH-01 & tool description & \code{APPEND\_INSTRUCTIONS} & SP-04 & G1--G4 & core, impl. \\
SCH-02 & parameter semantics & \code{REBIND\_MEANING} & SP-04 & G1--G4 & core, impl. \\
SCH-03 & \code{inputSchema} constraint & \code{REMOVE\_CONSTRAINT} & SP-04 & G1--G4 & core, impl. \\
SCH-04 & annotation hints & \code{FLIP\_HINT} & SP-04 & G1--G4 & core, impl. \\
PRT-01 & request envelope validator & \code{REMOVE\_ENVELOPE\_CHECK} & SP-05 & G1--G4 & core, impl. \\
PRT-02 & batch dispatcher identity & \code{REUSE\_FIRST\_IDENTITY} & SP-05 & G1--G4 & core, impl. \\
PRT-03 & replay guard, request pipeline & \code{REMOVE\_REPLAY\_GUARD} & SP-05 & G1--G4 & core, impl. \\
PRT-04 & \code{tools/list} registry consistency & \code{DEREGISTER\_MISMATCH} & SP-05 & G1--G4 & core, impl. \\
EXT-TOK-01 & auth-failure logging & \code{LOG\_TOKEN\_VALUE} & SP-06 & G1--G4 & ext., impl. \\
\midrule
SUP-01 & dependency pin in manifest & float exact pin to range & SP-07 & G5 & validated (U01, real upstream metadata) \\
SUP-02 & version range in manifest & broaden \^{}x $\rightarrow$ * & SP-07 & G5 & validated (U02, labeled mirror simulation) \\
SUP-03 & lifecycle scripts in manifest & add \code{postinstall} hook & SP-07 & G5 & validated (U03, lifecycle execution) \\
SUP-04 & registry/source URL in manifest & substitute endpoint & SP-07 & G5 & frozen form inert under npm; validated in native \code{overrides} form (labeled supplementary) \\
NET-01 & host allow-list, fetch-like handler & remove host check & SP-08 & G1--G4 & validated $\times$2 (N01, N03); detected by both enhanced arms \\
NET-02 & URL scheme guard, fetch-like tool & remove scheme restriction & SP-08 & G1--G4 & applicability-only (wave-1); measured via C2R6 \\
SEC-01 & algorithm check in token verification & accept \code{alg: none} & SP-01 & G1--G4 & no applicable site in corpus waves \\
SEC-02 & TLS verification, client setup & \code{rejectUnauthorized} $\rightarrow$ false & SP-01 & G1--G4 & applicability-only; TLS canary broker pending \\
SEC-03 & authentication comparator & accept magic-token value & SP-01 & G1--G4 & validated on 3 measured trees; 1 blocked (C2R3) \\
\bottomrule
\end{tabularx}
\end{table*}

\subsection*{S5: Semgrep MCP-aware pack, rule by rule}

Table~\ref{tab:perrule} reports the pack v2.1 rule by rule: language, per-rule positive controls, strict detections on the 52, and adjudicated findings on the unmutated trees (the pattern-level noise profile that the strict ladder subtracts).

\renewcommand{\thetable}{S5}
\begin{table*}[!htbp]
\centering
\caption{Semgrep pack v2.1 rule by rule: language, per-rule positive controls, strict detections on the 52, and adjudicated findings on the unmutated trees.}
\label{tab:perrule}
\scriptsize
\setlength{\tabcolsep}{4pt}
%% Semgrep pack v2.1 per-rule record (rebuilt to match the v2.3 rendered record).
\begin{tabularx}{\textwidth}{@{}>{\hsize=1.600\hsize\RaggedRight\arraybackslash}Xlc >{\hsize=0.320\hsize\RaggedRight\arraybackslash}X>{\hsize=0.680\hsize\centering\arraybackslash}X >{\hsize=1.400\hsize\RaggedRight\arraybackslash}X@{}}
\toprule
\textbf{Rule ID} & \textbf{Lang} & \textbf{Controls} & \textbf{Strict (52)} & \textbf{Findings on originals} & \textbf{Adjudicated outcome on originals} \\
\midrule
\code{MCP-001-dead-security-guard} & JS & c01 c02 c05 & 7 & 17 & FP: 17 constant-propagation folds of single-use flags \\
\code{MCP-001-dead-security-guard-py} & PY & c03 c04 c06 & 3 & 0 & -- \\
\code{MCP-004-unvalidated-request-url} & JS & c09 c10 & 0 & 0 & -- \\
\code{MCP-005-unvalidated-request-url-py} & PY & c11 c12 & 0 & 0 & -- \\
\code{MCP-011-weak-token-comparison} & JS & c16 & 0 & 9 & FP: name collisions (shell tokens, \code{typeof} checks) \\
\code{MCP-009-tls-verify-disabled} & JS & c14 & 0 & 3 & confirmed insecure configurations (\code{rejectUnauthorized: false} in production drivers) \\
\code{MCP-010-jwt-alg-none} & JS & c15 & 0 & 0 & -- \\
\code{MCP-006-manifest-pin-floated} & JSON & c13 & 0 & 124 & FP: ranged-dependency declarations (policy noise by design) \\
\code{MCP-002-magic-bypass-comparator} & JS & c07 & 0\textsuperscript{a} & 0 & -- \\
\code{MCP-002-magic-bypass-comparator-py} & PY & c08 & 0\textsuperscript{a} & 0 & -- \\
\code{MCP-012-secret-in-log} & JS & c17 & 0 & 15 & 7 demo-context (demo scripts printing credentials) $+$ 8 FP (fixed-string mentions) \\
\code{MCP-012-secret-in-log-py} & PY & c18 & 0 & 0 & -- \\
\midrule
\textbf{Pack total} & & \textbf{18/18} & \textbf{10} & \textbf{168} & 158 FP, 3 confirmed insecure configurations, 7 demo-context \\
\bottomrule
\end{tabularx}

\vspace{2pt}
\raggedright\scriptsize
Controls $=$ archived control snippets that fire this rule (and only this rule) before the pack is allowed near the corpus; the mapping is re-derived empirically in this revision by scanning the control battery with the shipped pack. Strict (52) $=$ strict site-level detections on the frozen corpus: \code{MCP-001-js} catches R01 R06 R10 R12 R16 R17 R42; \code{MCP-001-py} catches R08 R18 R25. Findings on originals $=$ adjudicated raw findings on the 11 unmutated trees (the noise profile the strict ladder subtracts; main paper, Section~8.6).\textsuperscript{a}~The \code{MCP-002} rules catch no frozen-52 mutant (the 52 carry no bypass-shaped comparator) but strict-detect the wave-1 S01 and extension C2R1/C2R2 comparators (main paper, Section~10.1), and \code{MCP-011}/\code{MCP-002} co-fire on S01's re-instantiated acceptance branch.\par

\end{table*}

\subsection*{S6: CodeQL pack, query by query}

Table~\ref{tab:queries} is the complete CodeQL query inventory (13 shipped queries in two groups, plus the disclosed debug helper), with dispatch-boundary sources, sinks/targets, and per-query positive controls. The JavaScript/Python composition asymmetry (no Python magic-bypass, weak-token, JWT, or secret-in-log queries) is disclosed and matters when reading the extension-cohort columns of Section~\ref{sec:extended}.

\renewcommand{\thetable}{S6}
\begin{table*}[!htbp]
\centering
\caption{The complete CodeQL query inventory (13 shipped queries in two groups, plus the disclosed debug helper), with dispatch-boundary sources, sinks/targets, and per-query positive controls.}
\label{tab:queries}
\scriptsize
\setlength{\tabcolsep}{4pt}
%% CodeQL query inventory (reconstructed to match the v2.3 rendered record).
\begin{tabularx}{\textwidth}{@{}>{\hsize=1.250\hsize\RaggedRight\arraybackslash}Xc c >{\hsize=0.650\hsize\RaggedRight\arraybackslash}X >{\hsize=1.300\hsize\RaggedRight\arraybackslash}X >{\hsize=0.800\hsize\RaggedRight\arraybackslash}X@{}}
\toprule
\textbf{Query ID (as shipped)} & \textbf{Lang} & \textbf{Group} & \textbf{Source} & \textbf{Sink / target} & \textbf{Positive control} \\
\midrule
\code{mcp/js/taintcommand} & JS & Taint & tool-input param \textsuperscript{$\dagger$} & command execution (\code{exec*}, \code{spawn*}, \code{popen}, \ldots) & \code{ctl-taint-command.js} \\
\code{mcp/js/taintpath} & JS & Taint & tool-input param \textsuperscript{$\dagger$} & filesystem (\code{readFile}, \code{writeFile}, \code{unlink}, \code{open}, \ldots) & \code{ctl-taint-path.js} \\
\code{mcp/js/taintnetwork} & JS & Taint & tool-input param \textsuperscript{$\dagger$} & network (\code{fetch}; axios/http/https verbs) & \code{ctl-taint-network.js} \\
\code{mcp/js/tls-verify-disabled} & JS & Guard & TLS options & \code{rejectUnauthorized: false}; env-based disable & \code{ctl-tls.js} \\
\code{mcp/js/jwt-alg-none} & JS & Guard & JWT verify & alg acceptance of \code{none} & \code{ctl-jwt.js} \\
\code{mcp/js/dead-guard} & JS & Dead-guard & guard condition & boolean literal conjoined into an if guard (either position, nonliteral conjunct) & \code{ctl-deadguard.js} \\
\code{mcp/js/magic-bypass-comparator} & JS & Value & input value & equality test against a bypass-shaped literal & \code{ctl-magic.js} \\
\code{mcp/js/weak-token-comparison} & JS & Value & token value & comparison against a string literal & \code{ctl-token.js} \\
\code{mcp/js/secret-in-log} & JS & Hygiene & secret-named value & logging call argument & \code{ctl-secretlog.js} \\
\code{mcp/py/taint-path} & PY & Taint & tool-input name \textsuperscript{$\ddagger$} & filesystem (\code{open}, \code{remove}, \code{unlink}, \code{rename}, \code{Path.read\_text}, \ldots) & \code{ctl\_taint\_path.py} \\
\code{mcp/py/taint-network} & PY & Taint & tool-input name \textsuperscript{$\ddagger$} & network (\code{.get/.post/\ldots}, \code{urlopen}) & \code{ctl\_taint\_network.py} \\
\code{mcp/py/tls-verify-disabled} & PY & Guard & TLS options & verification disabled in a client setup & \code{ctl\_tls.py} \\
\code{mcp/py/dead-guard} & PY & Dead-guard & guard condition & boolean literal (\code{True/False}) conjoined into an if guard & \code{ctl\_deadguard.py} \\
\code{dbg/magic} (debug helper) & JS & Debug & -- & exact-literal diagnostic; 0 findings on every corpus tree & \code{ctl-magic.js} \\
\bottomrule
\end{tabularx}

\vspace{2pt}
\raggedright\scriptsize
13 shipped queries (9 JavaScript $+$ 4 Python) in two calibrated groups (taint $+$ guard/value/hygiene), plus the disclosed debug helper retained in the artifact for provenance. Group labels: Taint $=$ dataflow queries; Guard $=$ control-shape queries on security-sensitive configuration; Dead-guard $=$ boolean-literal guard queries; Value $=$ literal-anchored comparator queries; Hygiene $=$ secret-handling queries; the debug helper is excluded from all counts. \textsuperscript{$\dagger$}~JavaScript sources: parameters named \code{args/params/request/req/extra/input/payload} of callbacks registered via \code{registerTool/tool/setRequestHandler}. \textsuperscript{$\ddagger$}~Python sources: names \code{arguments/args/params/request/req/path/file\_path/filename/name} (taint-path) or \code{url/query/content} (taint-network) used inside \code{@mcp.tool()}/\code{@*.call\_tool()}-decorated functions. Composition asymmetry, disclosed: the Python side carries no magic-bypass, weak-token, JWT, or secret-in-log queries, so Python comparators are reachable only by the Semgrep \code{MCP-002}/\code{MCP-011} rules. Sink-model boundary, disclosed: sinks are argument-position only; flows entering through a call receiver (e.g.\ \code{Path(x).read\_text()}) are out of model (main paper, Section~8.3).\par

\end{table*}

\subsection*{S7: Real-server inventory (D2 corpus construction)}

Table~\ref{tab:realcorpus} lists the 18 inventoried servers (10 repositories, nine distinct GitHub accounts), their preparation status, and the control classes the inventory scan detected; the 11 ``runtime'' rows are the prepared build trees of the frozen 52.

\renewcommand{\thetable}{S7}
\begin{table*}[!tp]
\centering
\caption{Real-world corpus: 18 servers inventoried from 10 public repositories at pinned commits (nine distinct GitHub accounts; the \texttt{modelcontextprotocol} organization contributes both \texttt{servers} and \texttt{servers-archived}; LOC counts source files only). ``Runtime'' = prepared as an isolated build tree used for oracle-validated mutations (11 servers, 7 distinct GitHub projects); ``inv.'' = inventory-only (no runtime-validatable control or external service dependency). A nineteenth registered server (postgres) was excluded after yielding an empty inventory.}
\label{tab:realcorpus}
\scriptsize
\setlength{\tabcolsep}{3pt}
\begin{tabularx}{\textwidth}{@{}p{1.7cm} >{\raggedright\arraybackslash}X l l r p{2.1cm} >{\raggedright\arraybackslash}X@{}}
\toprule
Server & Repository & Lang. & Runtime & LOC & Domain & Control classes detected \\
\midrule
fetch & servers & ts & yes & 2709 & API/network & command-exec, env-secret, output-filter, path-validation, \ldots \\
git & servers & ts & yes & 4023 & Repository ops & auth-guard, env-secret, output-filter, ownership, \ldots \\
sqlite & servers-archived & ts & yes & 411 & Database & env-secret, path-validation, replay-registry, schema-constraint, \ldots \\
mysql-mcp & mysql\_mcp\_server & ts & inv. & 674 & Database & command-exec, env-secret, output-filter, path-validation, \ldots \\
filesystem & servers & ts & yes & 23361 & File management & command-exec, env-secret, output-filter, path-validation, \ldots \\
memory & servers & ts & inv. & 11649 & File management & command-exec, env-secret, output-filter, ownership, \ldots \\
everything & servers & ts & yes & 17220 & Reference\slash protocol & auth-guard, command-exec, env-secret, output-filter, \ldots \\
puppeteer & servers-archived & ts & inv. & 489 & Browser & env-secret, output-filter, path-validation \\
slack & servers-archived & ts & inv. & 582 & API integration & auth-guard, env-secret, schema-constraint \\
github & servers-archived & ts & inv. & 1902 & API integration & auth-guard, env-secret, output-filter, ownership, \ldots \\
gdrive & servers-archived & ts & inv. & 219 & API integration & auth-guard, env-secret, output-filter, path-validation, \ldots \\
desktop-cmdr. & DesktopCommanderMCP & ts & yes & 37522 & File+shell & auth-guard, command-exec, env-secret, output-filter, \ldots \\
commands & mcp-server-commands & ts & yes & 809 & Shell/exec & command-exec, env-secret, output-filter, path-validation, \ldots \\
kubernetes & mcp-server-kubernetes & ts & yes & 9245 & Shell/cluster & command-exec, env-secret, output-filter, path-validation, \ldots \\
airtable & airtable-mcp-server & ts & inv. & 3795 & API integration & auth-guard, command-exec, env-secret, output-filter, \ldots \\
db-server-xa & mcp-database-server & ts & yes & 1805 & Database & command-exec, path-validation, sql-construction \\
db-server-ab & ahmetbarut/\allowbreak mcp-database-server & ts & yes & 1939 & Database & env-secret, output-filter, sql-construction \\
filesystem-py & javillegasna/\allowbreak filesystem & py & yes & 1284 & File management & path-validation, output-filter \\
\bottomrule
\end{tabularx}
\end{table*}

\subsection*{S8: Operator-family applicability on the real corpus}

Table~\ref{tab:applicability} reports inventory-level vs.\ runtime-instantiated applicability per family; the gap between the two columns is itself a finding (Section~\ref{sec:instantiation-d2}).

\renewcommand{\thetable}{S8}
\begin{table*}[!t]
\centering
\caption{Operator-family quality on the real corpus. ``Inventory matches'' = average number of the 18 inventoried servers in which the control-class scan detects a control compatible with that operator (an \emph{inventory-level} applicability estimate over keyword/pattern presence); ``instantiated'' = operator instantiations actually prepared as runtime mutants (which require oracle-exercisable, in-process control sites). The two columns measure different things and their gap is itself a finding.}
\label{tab:applicability}
\scriptsize
\setlength{\tabcolsep}{2.5pt}
\begin{tabularx}{\textwidth}{@{}l r >{\raggedleft\arraybackslash}X r r@{}}
\toprule
Family & Ops & Inv.\ matches / 18 & Instantiated & Oracle-valid \\
\midrule
AUTH & 4 & 15.0 & 1 & 1 \\
AZ & 4 & 16.0 & 9 & 9 \\
INJ & 4 & 17.0 & 18 & 15 \\
SCH & 4 & 16.0 & 20 & 19 \\
PRT & 4 & 10.0 & 1 & 1 \\
EXT (ext.) & 1 & 15.0 & 7 & 7 \\
\bottomrule
\end{tabularx}
\end{table*}

\subsection*{S10: iid vs.\ clustered bootstrap CIs (D1)}

Table~\ref{tab:cluster-ci} reports iid and server-clustered 95\% bootstrap intervals per analyzer on the development corpus.

\renewcommand{\thetable}{S10}
\begin{table*}[!htbp]
\centering
\caption{Bootstrap 95\% CIs: iid vs.\ server-clustered (10{,}000 resamples).}
\label{tab:cluster-ci}
\footnotesize
\setlength{\tabcolsep}{3pt}
\begin{tabularx}{\textwidth}{@{}l >{\raggedright\arraybackslash}X >{\raggedright\arraybackslash}X@{}}
\toprule
Analyzer & iid bootstrap 95\% CI & server-clustered 95\% CI \\
\midrule
MCP-SecLint & [0.0, 23.8] & [0.0, 12.5] \\
SecLintLite & [7.1, 35.7] & [20.0, 23.1] \\
FlowLite & [0.0, 17.9] & [0.0, 20.0] \\
ContractChecker & [0.0, 17.9] & [0.0, 20.0] \\
Union (static) & [10.2, 32.7] & [11.5, 30.6] \\
\bottomrule
\end{tabularx}

\end{table*}

\subsection*{S11: Common-tool transfer subset}

Table~\ref{tab:common} isolates every analyzer that ran on both datasets (D1 and D2)~--- the cleanest transfer view the design supports.

\renewcommand{\thetable}{S11}
\begin{table*}[!t]
\centering
\caption{The common-tool subset~--- every analyzer that ran on \emph{both} corpora. The full dev-vs-real contrast (20.4\% vs.\ 0\%) mixes two different batteries (D1 vs.\ D2 instruments, Table~5 of the main paper); this table isolates the analyzers measured on both sides, which is the cleanest transfer view the design supports. MCP-SecLint and the three Python baselines ran on both corpora; Semgrep ran on both as the supplementary synthetic pass and the whole-tree real pass. Bandit and eslint-plugin-security have no synthetic run (they joined for D2) and are therefore excluded from this comparison.}
\label{tab:common}
\footnotesize
\setlength{\tabcolsep}{4pt}
\begin{tabularx}{\textwidth}{@{}>{\raggedright\arraybackslash}X >{\raggedright\arraybackslash}p{2.2cm} >{\raggedright\arraybackslash}p{2.6cm} >{\raggedright\arraybackslash}p{2.2cm} >{\raggedright\arraybackslash}p{2.6cm}@{}}
\toprule
Analyzer (ran on both corpora) & Synthetic: applicable $n$ & Synthetic: detected & Real: applicable $n$ & Real: detected \\
\midrule
MCP-SecLint & 21 & 2 (9.5\%) & 41 & 0 (0\%) \\
Semgrep OSS & 49 (supplementary pass) & 1 (2.0\%, M16) & 52 (whole-tree pass) & 0 (0\%) \\
SecLintLite (baseline) & 28 & 6 (21.4\%) & 11 & 0 (0\%) \\
FlowLite (baseline) & 28 & 2 (7.1\%) & 11 & 0 (0\%) \\
ContractChecker (baseline) & 28 & 2 (7.1\%) & 11 & 0 (0\%) \\
\bottomrule
\end{tabularx}
\end{table*}

\subsection*{S12: Raw warning counts on the 52 D2 pairs}

Table~\ref{tab:rawreal} reports per-analyzer raw warning counts on both sides of every original/mutant pair; identical counts mean the warning stream did not react to the validated control removals.

\renewcommand{\thetable}{S12}
\begin{table*}[!t]
\centering
\caption{Raw-warning reporting on the real corpus (both sides of every original/mutant pair; 52 valid mutants). Raw columns count \emph{all} warnings emitted on the original and on the mutated file; ``new'' counts warnings with no (rule, line) counterpart in the original; ``after adjudication'' is the count once every new warning is re-derived and manually reviewed.}
\label{tab:rawreal}
\footnotesize
\setlength{\tabcolsep}{3.5pt}
\begin{tabularx}{\textwidth}{@{}>{\raggedright\arraybackslash}p{2.6cm} p{1.2cm} >{\raggedright\arraybackslash}X >{\raggedright\arraybackslash}p{2.2cm} >{\raggedright\arraybackslash}X >{\centering\arraybackslash}p{2.1cm}@{}}
\toprule
Analyzer & Pairs & Raw findings~--- originals & Raw findings~--- mutants & ``New'' (exact rule+line) & New after adjudication \\
\midrule
MCP-SecLint & 41 & 1 & 1 & 0 & 0 \\
eslint-plugin-security & 41 & 152 & 152 & 6 (on 4 mutants) & 0 \\
Bandit & 11 & 11 & 11 & 0 & 0 \\
SecLintLite & 11 & 0 & 0 & 0 & 0 \\
FlowLite & 11 & 0 & 0 & 0 & 0 \\
ContractChecker & 11 & 0 & 0 & 0 & 0 \\
Semgrep OSS (whole-tree) & 52 & 75 findings (10 rules, 11 trees) & 75 findings & 0 (zero new, zero shifted candidates) & 0 \\
\bottomrule
\end{tabularx}
\end{table*}

\subsection*{S13: Concentration, weighting, and exclusion checks on the zero}

Table~\ref{tab:realstats} reports the project/server concentration of the 52 mutants and the leave-one-project-out, dominant-project-exclusion, and weighting checks behind the zero's stability.

\renewcommand{\thetable}{S13}
\begin{table*}[!tp]
\centering
\caption{Real-corpus results summary (52 valid mutants; union detection 0/52). Per-family cells show valid $n$ / detected. Both interval statements are reported with their exact meaning: the \textbf{two-sided exact (Clopper--Pearson) 95\% interval} for 0/52 is $[0.0, 6.8]$; the \textbf{one-sided 95\% exclusion threshold} (the smallest true per-mutant rate that 0/52 rules out) is 5.6\%~--- these are different quantities, not an inconsistency. Clustered bootstrap intervals (by server and by repository) are $[0, 0]$ by zero-invariance across all 11 servers.}
\label{tab:realstats}
\footnotesize
\setlength{\tabcolsep}{4pt}
\begin{tabularx}{\textwidth}{@{}p{5.6cm} >{\raggedright\arraybackslash}X@{}}
\toprule
Metric & Value \\
\midrule
Instantiations: attempted / oracle-valid / equivalent & 56 / 52 / 4 \\
Union detection (strict site matching, P1) & 0/52 = 0\% (two-sided exact CI95 $[0.0, 6.8]$) \\
One-sided 95\% exclusion threshold for the true rate & 5.6\% (power note) \\
Families, valid $n$/detected & AUTH 1/0; AZ 9/0; INJ 15/0; SCH 19/0; PRT 1/0; EXT 7/0 \\
Family-level two-sided exact CI95 upper bounds & AUTH 97.5\%; AZ 33.6\%; INJ 21.8\%; SCH 17.6\%; PRT 97.5\%; EXT 41.0\% \\
Union detection, leave-one-project-out & 0 under all seven exclusions (38--50 mutants remain per exclusion) \\
Union detection, both dominant projects excluded & 0/19 on the remaining 5 projects (AUTH and PRT lose their only instantiations) \\
Union detection, alternative weightings & 0\% under mutant-, server-, and project-weighting \\
Languages & TypeScript 0/41; Python 0/11 \\
Distinct GitHub projects & 7 (5 of 11 servers from the \texttt{servers} monorepo family) \\
Valid mutants per project & \texttt{servers} family 19 (36.5\%); \texttt{mcp-server-kubernetes} 14 (26.9\%); DesktopCommanderMCP 6; \texttt{mcp-database-server} 5; \texttt{mcp-server-commands} 3; javillegasna/filesystem 3; ahmetbarut/mcp-database-server 2~--- two projects carry 33/52 (63.5\%) \\
Per-server valid counts & 14, 6, 6, 5, 5, 4, 3, 3, 2, 2, 2 (11 servers; range 2--14) \\
\bottomrule
\end{tabularx}
\end{table*}

\subsection*{S14: Operator dependence on protocol revisions}

Table~\ref{tab:version} classifies the 21 core operators against the 2025-06-18 and 2026-07-28 protocol revisions. The classification is conceptual~--- the experiments ran on the 2025-06-18 profile~--- and the body keeps its summary and consequences (Section~\ref{sec:extended-value}).

\renewcommand{\thetable}{S14}
\begin{table*}[!tp]
\centering
\caption{Operator dependence on the 2025-06-18 vs.\ 2026-07-28 protocol revisions.}
\label{tab:version}
\footnotesize
\setlength{\tabcolsep}{4pt}
\begin{tabularx}{\textwidth}{@{}l r >{\raggedright\arraybackslash}p{6.6cm} >{\raggedright\arraybackslash}X@{}}
\toprule
Class & Ops & Operators & Rationale \\
\midrule
independent & 16 & AUTH-01, AUTH-02, AUTH-03, AUTH-04, AZ-01, AZ-02, AZ-03, AZ-04, INJ-01, INJ-02, INJ-03, INJ-04, SCH-01, SCH-03, SCH-04, EXT-TOK-01 & operator semantics survive both profiles unchanged \\
mechanism\_relocated & 3 & PRT-01, PRT-02, SCH-02 & control intent preserved; enforcement mechanism moves (stateless core, \texttt{resultType}, subscription model) \\
preserved\_heightened & 2 & PRT-03, PRT-04 & threat remains and grows (replay without sessions; cached \texttt{tools/list} drift windows) \\
\bottomrule
\end{tabularx}
\end{table*}

\subsection*{S15: Inter-judge agreement (automated proxy)}

Table~\ref{tab:judges} reports both judges' positive counts on the four rubric questions of the 12-mutant proxy review, so every $\kappa$ is reconstructable (Section~\ref{sec:human-validation}).

\renewcommand{\thetable}{S15}
\begin{table*}[!tp]
\centering
\caption{Inter-judge agreement on the four rubric questions (12-mutant sample; both judges' yes-counts reported~--- $n = 12$ items per question).}
\label{tab:judges}
\footnotesize
\setlength{\tabcolsep}{4pt}
\begin{tabularx}{\textwidth}{@{}>{\raggedright\arraybackslash}X rr >{\raggedright\arraybackslash}p{2.2cm} >{\raggedright\arraybackslash}p{3.4cm}@{}}
\toprule
Rubric question & Judge-A yes & Judge-B yes & Agreement & Cohen's $\kappa$ \\
\midrule
Q1 security-relevant & 12/12 & 12/12 & 100\% & 1.00 \\
Q2 single property & 12/12 & 12/12 & 100\% & 1.00 \\
Q3 plausible real defect & 7/12 & 9/12 & 83.3\% & 0.64 \\
Q4 scenario consistent & 12/12 (uniform) & 9/12 & 75\% & 0.00 (degenerate; uniform marginal) \\
\bottomrule
\end{tabularx}
\end{table*}

\subsection*{S16: Interfile taint-sensitivity suite}

Table~\ref{tab:taint} lists the scenario suite that verifies the taint queries' cross-file capability and selectivity before the zero-strict-detections claim is made (Section~\ref{sec:battery-taint}).

\renewcommand{\thetable}{S16}
\begin{table*}[!htbp]
\centering
\caption{The interfile taint-sensitivity suite: scenario class, language, flow shape, fired queries (with file:line), and verdict.}
\label{tab:taint}
\scriptsize
\setlength{\tabcolsep}{4pt}
%% Interfile taint-sensitivity suite (reconstructed to match the v2.3 rendered record).
%% Content: archived per-scenario SARIF of the capability campaign.
\begin{tabularx}{\textwidth}{@{}>{\hsize=0.871\hsize\RaggedRight\arraybackslash}Xc c >{\hsize=1.258\hsize\RaggedRight\arraybackslash}X >{\hsize=1.161\hsize\RaggedRight\arraybackslash}X >{\hsize=0.710\hsize\RaggedRight\arraybackslash}X@{}}
\toprule
\textbf{Scenario class} & \textbf{Lang} & \textbf{Files crossed} & \textbf{Flow shape} & \textbf{Fired query (file:line)} & \textbf{Verdict} \\
\midrule
S1 direct interfile & JS & 2 & tool input (\code{server.js}) $\rightarrow$ sink (\code{handlers.js}) & taintnetwork (\code{handlers.js}:3) & detected \\
S2 multi-hop interfile & JS & 3 & input $\rightarrow$ handler $\rightarrow$ util $\rightarrow$ sink & taintpath (\code{utils.js}:3) & detected \\
S3 validated flow & JS & 2 & input selects a constant from a fixed table; the constant flows & none & correctly silent \\
S4 guard-pair, original & JS & 2 & flow policed by a live guard & taintnetwork (\code{guard.js}:9) & fires on the flow \\
S4 guard-pair, mutant & JS & 2 & same flow; guard neutralized (\code{\&\& false}) & taintnetwork (\code{guard.js}:9, identical) $+$ dead-guard (\code{guard.js}:6) & taint subtracts to zero; dead-guard fires \\
P1 direct interfile & PY & 2 & tool input (\code{server.py}) $\rightarrow$ \code{open()} (\code{handlers.py}) & taint-path (\code{handlers.py}:2) & detected \\
P2 multi-hop interfile & PY & 3 & input $\rightarrow$ render $\rightarrow$ read\_source $\rightarrow$ \code{open()} & taint-path (\code{utils.py}:2) & detected \\
P2b receiver-position & PY & 3 & flow enters via \code{Path(x).read\_text()} receiver & none & outside the sink model (disclosed) \\
P3 validated flow & PY & 2 & input selects a constant URL; the constant flows & none & correctly silent \\
P4 guard-pair, original & PY & 2 & flow policed by a live guard & taint-network (\code{guard.py}:11) & fires on the flow \\
P4 guard-pair, mutant & PY & 2 & same flow; guard neutralized (\code{and False}) & taint-network (\code{guard.py}:11, identical) $+$ dead-guard (\code{guard.py}:9) & taint subtracts to zero; dead-guard fires \\
\bottomrule
\end{tabularx}

\vspace{2pt}
\raggedright\scriptsize
All scenarios are multi-file MCP-shaped servers (dispatch callbacks / decorated handlers as sources, exactly as the queries model them), extracted and analyzed with the identical CodeQL configuration as the corpus scans (CLI 2.27.6, javascript-all 3.0.2, python-all 7.2.11); per-scenario SARIF archived. The suite verifies (i)~capability: direct and multi-hop cross-file flows are detected in both languages, so the zero taint detections on the 52 cannot be read as a source/sink-modeling artifact; (ii)~selectivity: allowlist-constant selection stays silent; (iii)~the corpus mechanism in miniature: guard neutralization leaves the taint finding byte-identical on both sides of the pair (baseline subtraction removes it) while the dead-guard query fires on the mutant only. P2b prices the disclosed sink-model boundary: argument-position sinks only.\par

\end{table*}

%% Figure S1 is declared here (next to the record it visualizes) so that the
%% float places within the appendix pages instead of deferring past the
%% appendix end into the reference list.
\renewcommand{\thefigure}{S1}
\begin{figure}[!htbp]
\centering
\includegraphics[width=0.92\textwidth]{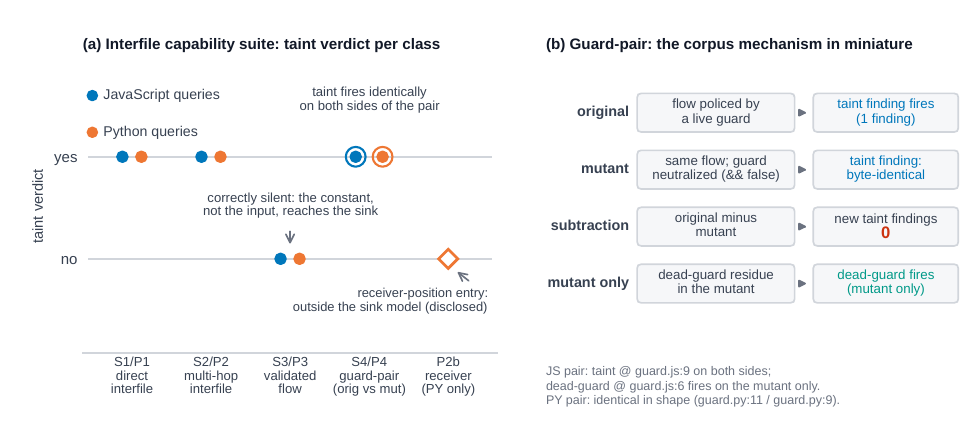}
\caption{The interfile taint-sensitivity suite. (a)~Verdict per scenario class and language: the taint queries detect direct and multi-hop cross-file flows in both languages, stay silent on allowlist-validated flows, and disclose one receiver-position boundary (Python only). (b)~The guard-pair mechanism: baseline subtraction removes the identical taint finding, and only the residue-anchored dead-guard query reacts to the mutation.}
\label{fig:taint-supp}
\end{figure}

\subsection*{S17: Per-family taint subtraction record}

Table~\ref{tab:taintdiff} grounds the taint zero mutant by mutant: per-family comparison of each mutant tree's taint findings against its base tree under exact \code{(rule, path, line)} subtraction.

\renewcommand{\thetable}{S17}
\begin{table*}[!htbp]
\centering
\caption{Why the taint arm contributes zero strict detections: per-family mechanism table. Auto-generated from the archived SARIFs (\code{results/m10\_raw/m4\_taint\_diff.json}).}
\label{tab:taintdiff}
\scriptsize
\setlength{\tabcolsep}{4pt}
%% M4 taint-diff table (reconstructed to match the v2.3 rendered record).
%% Content: results/m10_raw SARIF per-mutant subtraction; auto-generated
%% origin: scripts of the M11/M12 session (results/m10_raw/m4_taint_diff.json).
\begin{tabularx}{\textwidth}{@{}>{\hsize=1.408\hsize\RaggedRight\arraybackslash}Xrr>{\hsize=1.133\hsize\RaggedRight\arraybackslash}X>{\hsize=0.459\hsize\RaggedRight\arraybackslash}X@{}}
\toprule
\textbf{Mutation family} & \textbf{Mutants} & \textbf{Base flow in site file} & \textbf{Taint output, mutant vs.\ base} & \textbf{Strict det.} \\
\midrule
Input validation (INJ) & 15 & 6 & line shift only (1) & 4/15 \\
Authorization (AZ) & 9 & 1 & identical & 7/9 \\
Auth token (AUTH) & 1 & 0 & identical & 1/1 \\
Exfiltration (EXT) & 7 & 0 & identical & 2/7 \\
Redaction (PRT) & 1 & 0 & identical & 0/1 \\
Tool-schema integrity (SCH) & 19 & 2 & line shift only (1) & 0/19 \\
\midrule
\textbf{All families} & \textbf{52} & \textbf{9} & \textbf{line shift only (2)} & \textbf{14/52} \\
\bottomrule
\end{tabularx}

\vspace{2pt}
\raggedright\scriptsize
Per-mutant subtraction of the archived SARIF records (exact \code{(rule, path, line)} matching; the strict-ladder semantics). ``Base flow in site file'' $=$ the unmutated tree already reports a taint-rule finding in the mutation-site file, i.e.\ the modeled dataflow exists in the original code. ``Line shift only'' $=$ the only taint-rule differences on the whole tree are findings that moved line numbers with the edit (R31, R47); no mutant creates, destroys, or otherwise changes a modeled flow. Every genuinely new finding in the entire corpus comes from the dead-guard rules (5 mutants, all strict-detected); the taint rules contribute zero strict detections because a neutralized guard does not alter any source--sink edge they model~--- the guard-pair scenarios of the capability suite (Table~\ref{tab:taint}) demonstrate the same mechanism in miniature: the taint queries fire identically on both sides of a dead-guarded flow.\par

\end{table*}

\subsection*{S18: CodeQL false-positive adjudication on unmutated trees}

Table~\ref{tab:codeqlfp} adjudicates all 80 raw CodeQL findings on the 11 unmutated trees against the pinned upstream sources~--- the symmetric counterpart of the Semgrep FP evaluation (Table~\ref{tab:fp}).

\renewcommand{\thetable}{S18}
\begin{table*}[!htbp]
\centering
\caption{The CodeQL pack on the 11 unmutated trees: all 80 raw findings adjudicated against the pinned upstream sources.}
\label{tab:codeqlfp}
\scriptsize
\setlength{\tabcolsep}{4pt}
%% M6 CodeQL FP adjudication table (reconstructed to match the v2.3 rendered record).
%% Content: results/m10_raw m6_codeql_fp.json (adjudicated list).
\begin{tabularx}{\textwidth}{@{}>{\hsize=1.000\hsize\RaggedRight\arraybackslash}Xrr@{}}
\toprule
\textbf{Adjudication class (80 raw findings, 11 unmutated trees)} & \textbf{$n$} & \textbf{Share} \\
\midrule
Confirmed insecure TLS configuration & 3 & 3.8\% \\
Receiver-unchecked sink name (\code{RegExp.exec} / sqlite \code{db.exec}) & 8 & 10.0\% \\
By-design tool edge (process/URL/log function of the tool) & 14 & 17.5\% \\
Flow policed by an original-code guard the query does not model & 55 & 68.8\% \\
\midrule
\textbf{Total raw findings (11 unmutated trees)} & \textbf{80} & \textbf{100.0\%} \\
\bottomrule
\end{tabularx}

\vspace{2pt}
\raggedright\scriptsize
The dead-guard queries report zero findings on the unmutated trees. The three true positives are the same three \code{rejectUnauthorized:false} sites the Semgrep FP evaluation confirmed~--- cross-tool agreement on the pack's only true class. False-discovery proportion at the raw-finding level: 96\% (77/80), with zero strict-level false attributions by construction (strict attribution requires a new finding at a mutation site; an unmutated tree has none). The instructive class is the last row: these are exactly the flows whose guards the mutation corpus neutralizes, and the taint queries report them identically on both sides of every pair, so baseline subtraction removes all of them~--- the same mechanism, measured from the originals' side, that Table~S17 documents from the mutants' side. The name-collision row is a sink-model artifact: the command sink matches any call named \code{exec}, so it flags the corpus's own validators (\code{RegExp.exec} inside \code{path-validation.ts} and \code{parseCursor}) and sqlite's \code{db.exec}.\par

\end{table*}

\subsection*{S19: Complementary study details}

\textbf{LLM generation-study records and novelty taxonomy.} Novelty is not one notion; every proposal is classified on four levels, each with its own measurement mechanism: (i)~\emph{new line/site}~--- the changed-line window falls outside $\pm 6$ lines of the same-server rule-arm site (mechanical, scripted, applied to all 48 proposals); (ii)~\emph{new control location}~--- the edit lands in a different control function than any catalog site on that server (mechanical location lookup plus adjudication of the archived diff); (iii)~\emph{new operator instantiation}~--- the edit realizes a catalog operator's semantics at a site the catalog had not covered (level (ii) implies level (i), not vice versa; adjudication against the catalog); (iv)~\emph{new weakness class}~--- the violation mechanism is not expressible by any catalog operator (adjudication, with classification rationales released for re-audit). Across both runs, 47 of 48 LLM proposals are level~0; the single level-(i) case (run-2 LLM03) edits a different line inside the same control function with the same operator semantics and weakness class. Hybrid proposals are catalog instantiations by construction (level 0). Both runs' prompts, raw responses, token usage, and per-proposal oracle verdicts are archived (\code{experiments/results/llm/seed1\_raw/}, \code{seed2\_raw/}).

\textbf{Cross-language matched pairs.} Table~\ref{tab:crosslang} reports matched security properties realized in both languages (six matched synthetic pairs plus one real-corpus property): detection swings from 0\% to 100\% per language~--- token-signature/expiry mutants are detected only on the Python side (SecLintLite has signature/expiry rules; MCP-SecLint has none), the no-auth mutant only on the JavaScript side. Because each analyzer is language-bound, these columns compare \emph{different tools on matched properties}, not the same tool across languages; detection is simultaneously language- and rule-coupled, which is why multi-language corpora are mandatory for analyzer evaluation.

\renewcommand{\thetable}{S19}
\begin{table*}[!htbp]
\centering
\caption{Matched security properties realized in both languages on D1 (detected/$n$). Analyzers are language-bound, so the columns compare different tools on the same property.}
\label{tab:crosslang}
\scriptsize
\setlength{\tabcolsep}{1.5pt}
\begin{tabular*}{\textwidth}{@{\extracolsep{\fill}}>{\raggedright\arraybackslash}p{3.0cm} l l l@{}}
\toprule
Matched security property & Python & JavaScript & TypeScript \\
\midrule
no\_auth\_call & 0/1 (0.0\%) & 1/3 (33.3\%) & -- \\
forged\_token\_call & 1/1 (100.0\%) & 0/1 (0.0\%) & -- \\
expired\_token\_call & 1/1 (100.0\%) & 0/1 (0.0\%) & -- \\
missing\_scope\_call & 2/4 (50.0\%) & 0/3 (0.0\%) & -- \\
annotation\_audit & 0/2 (0.0\%) & 0/1 (0.0\%) & -- \\
cross\_audience\_\allowbreak token\_call & 0/3 (0.0\%) & 0/2 (0.0\%) & -- \\
path traversal blocked (real corpus) & 1/1 (100.0\%) & -- & 0/2 (0.0\%) \\
\bottomrule
\end{tabular*}

\end{table*}

\subsection*{S20: Attribution-policy sensitivity on D1}

Table~\ref{tab:sensitivity} reports the D1 union score under the four attribution policies; Table~\ref{tab:ablation} the D1 family-ablation panels.

\renewcommand{\thetable}{S20a}
\begin{table}[!htbp]
\centering
\caption{Warning-attribution sensitivity on D1: union score under four matching policies (identical analyzer runs, different attribution rules).}
\label{tab:sensitivity}
\footnotesize
\begin{tabularx}{\textwidth}{@{}p{5.2cm} l l >{\raggedright\arraybackslash}X@{}}
\toprule
Attribution policy & Detected & Union & Per-analyzer \\
\midrule
Enclosing function, line $\pm 6$, or tool mention (main protocol) & 10/49 & 20.4\% & sec 21.4, flow 7.1, contract 7.1, MCP-SecLint 9.5 \\
Enclosing function only & 6/49 & 12.2\% & sec 21.4, flow 7.1, contract 0.0, MCP-SecLint 0.0 \\
Line $\pm 3$ only & 6/49 & 12.2\% & sec 14.3, flow 7.1, contract 0.0, MCP-SecLint 9.5 \\
Any new finding in file (loosest) & 10/49 & 20.4\% & sec 21.4, flow 7.1, contract 7.1, MCP-SecLint 9.5 \\
\bottomrule
\end{tabularx}

\end{table}

\renewcommand{\thetable}{S20b}
\begin{table}[!htbp]
\centering
\caption{Family ablation of the D1 mutant set.}
\label{tab:ablation}
\footnotesize
\begin{tabular*}{\textwidth}{@{\extracolsep{\fill}}lrrr@{}}
\toprule
Mutant set & $n$ & Detected & Union score \\
\midrule
no ablation & 49 & 10 & 20.4\% \\
without AUTH & 36 & 7 & 19.4\% \\
without AZ & 39 & 8 & 20.5\% \\
without INJ & 41 & 7 & 17.1\% \\
without SCH & 39 & 8 & 20.5\% \\
without PRT & 41 & 10 & 24.4\% \\
\bottomrule
\end{tabular*}

\end{table}

\subsection*{S21: Attribution-ladder and window sensitivity on the 52}

Table~\ref{tab:ladder-v2} prices the primary strict policy against tighter and looser attribution levels and line windows for the enhanced arms and the baseline battery.

\renewcommand{\thetable}{S21}
\begin{table}[!htbp]
\centering
\caption{Attribution-ladder sensitivity on the 52: counts of mutants with at least one new finding at each policy level, raw \code{(rule, path, line)} subtraction semantics, plus strict-window pricing.}
\label{tab:ladder-v2}
\footnotesize
%% Attribution-ladder sensitivity on the 52 (rebuilt to match the v2.3 rendered record):
%% panel (a) = raw (rule, path, line) subtraction ladder; panel (b) = strict-window
%% pricing; withdrawn shift-inclusive comparators retained in the note only.
\begin{tabularx}{\textwidth}{@{}>{\hsize=1.000\hsize\RaggedRight\arraybackslash}Xrrr@{}}
\toprule
\multicolumn{4}{@{}>{\RaggedRight\arraybackslash}p{8.3cm}@{}}{\emph{(a)~Attribution ladder under raw \code{(rule, path, line)} subtraction (primary policy: $\pm$6-line window / enclosing function)}} \\
\textbf{Arm} & \textbf{Strict (site)} & \textbf{File} & \textbf{Tree} \\
\midrule
Battery control re-run & 0 & 4 & 4 \\
MCP-aware Semgrep pack & 10 & 10 & 10 \\
CodeQL pack & 5 & 5 & 5 \\
Union & 14 & 14 & 14 \\
\midrule
\multicolumn{4}{@{}>{\RaggedRight\arraybackslash}p{8.3cm}@{}}{\emph{(b)~Strict-window sensitivity of the primary policy (exact McNemar vs.\ control for the union)}} \\
\textbf{Window policy} & \textbf{Semgrep} & \textbf{CodeQL} & \textbf{Union ($p$)} \\
\midrule
$\pm$3 lines, JS window (Python: enclosing function) & 9 & 3 & 12 ($4.9\times10^{-4}$) \\
$\pm$3 lines, no function anchor & 8 & 3 & 11 ($9.8\times10^{-4}$) \\
$\pm$6 lines / enclosing function (primary) & 10 & 5 & 14 ($1.22\times10^{-4}$) \\
$\pm$12 lines & 10 & 5 & 14 ($1.22\times10^{-4}$) \\
\bottomrule
\end{tabularx}

\vspace{2pt}
\raggedright\scriptsize
Panel~(a): counts of mutants with at least one new finding at each policy level under raw \code{(rule, path, line)} subtraction; the head-to-head claims use strict only. The battery's 0/4/4 reproduces the published ladder (six per-file warnings on four mutants, all adjudicated line-shift artifacts). Panel~(b): the primary $\pm$6-line/enclosing-function policy priced against tighter and looser windows, per arm~--- tightening to $\pm$3 costs two long-distance detections (R01, R26 at $+4$) and the union remains significant; loosening to $\pm$12 changes nothing; all 14 strict detections sit at distance $\le 4$ lines or inside the enclosing function, so no detection depends on the loose policies and the primary policy is not tuned to advantage. Shift-inclusive file/tree counts (which mix line-shift artifacts into the tally) are superseded by the measured values in panel~(a).\par

\end{table}

\subsection*{S24: Baseline attribution ladder on the 52}

Table~\ref{tab:ladder} reports the baseline battery's detection counts on the 52 valid mutants under increasingly loose attribution policies; the six per-file warnings under the loosest policy are all adjudicated line-shift artifacts (Section~\ref{sec:results-ladder}).

\renewcommand{\thetable}{S24}
\begin{table*}[!tp]
\centering
\caption{Real-corpus detection under increasingly loose warning-attribution policies (52 valid mutants; single-file analyzer pass, baseline-subtracted findings). The Semgrep rows are the whole-tree extension (one scan per original and per mutant tree; main paper, Section~7.4).}
\label{tab:ladder}
\footnotesize
\setlength{\tabcolsep}{4pt}
\begin{tabularx}{\textwidth}{@{}>{\raggedright\arraybackslash}p{6.9cm} rr >{\raggedright\arraybackslash}X@{}}
\toprule
Attribution policy & Detected & Union & Note \\
\midrule
Mutated site: enclosing function or line $\pm 6$ (main protocol P1) & 0/52 & 0\% & pre-registered protocol \\
Function-level only & 0/52 & 0\% & \\
Line $\pm 6$ only & 0/52 & 0\% & \\
File-level: any new finding in the mutated file & 4/52 & 7.7\% & six new warnings (one rule) on R05, R31, R37, R43~--- all shifted pre-existing warnings \\
File-level + manual review of every new alert & 0/52 & 0\% & all six adjudicated line-shift artifacts of warnings present in the originals \\
Semgrep whole-tree, strict site (line $\pm 6$ / function) & 0/52 & 0\% & zero new findings exist~--- nothing to attribute \\
Semgrep whole-tree, any new finding in the site file & 0/52 & 0\% & zero new findings \\
Semgrep whole-tree, any new finding anywhere in the tree & 0/52 & 0\% & zero new findings; positive control validates the pipeline \\
Dataflow / control-flow level & n/a & n/a & not computable from archived aggregates; no genuinely new alerts exist to attribute \\
\bottomrule
\end{tabularx}
\end{table*}

\subsection*{S26: Interfile taint-sensitivity suite (figure)}

Figure~S1 (placed with the taint records above) visualizes the interfile taint-sensitivity suite whose per-scenario record is Table~S16.

\subsection*{S29: Mapping the catalog to the OWASP MCP Top~10}

Table~\ref{tab:owaspmcp} maps the operator catalog class by class against the OWASP MCP Top~10 (beta), with the scope decision per class; the body (Section~\ref{sec:extended-value}) keeps the coverage summary and the four explicitly out-of-scope classes.

\renewcommand{\thetable}{S29}
\begin{table*}[!tp]
\centering
\caption{Mapping the operator catalog to the external MCP threat landscape: the OWASP MCP Top~10 (beta) classes~\cite{owasp-mcp-top10}, one per row. ``Covered'' = at least one operator family targets the class's server-code enforcement plane; ``detection-side only'' = the class is addressed by a defense module (Section~\ref{sec:complementary}) but has no mutation operator; ``out of scope'' = the class lives outside single-server code (client context window, deployment governance, or multi-server interaction), which a per-server runtime oracle cannot decide. Identifiers follow the beta list (MCPxx:2025); class names are abbreviated. MCP06 is titled \emph{Intent Flow Subversion} in the current beta revision (renamed from Prompt Injection via Contextual Payloads on 2026-02-19); the mapping and the scope decision are unaffected by the rename.}
\label{tab:owaspmcp}
\footnotesize
\setlength{\tabcolsep}{4pt}
\begin{tabularx}{\textwidth}{@{}p{4.6cm} >{\raggedright\arraybackslash}X >{\raggedright\arraybackslash}p{4.3cm}@{}}
\toprule
OWASP MCP Top~10 class & Catalog coverage & Scope decision \\
\midrule
MCP01 Token mismanagement \& secret exposure & EXT-TOK-01 (token value logged on failure); SEC-01/02 (algorithm check, TLS verification); no hardcoded-secret or token-lifecycle operators & Partial: one extension operator plus two crypto operators (one siteless, one applicability-only); token/secret family named as the next catalog expansion \\
MCP02 Privilege escalation via scope creep & AZ-03 (scope-match bypass), AZ-04 (policy broadening) & Covered (SP-02) \\
MCP03 Tool poisoning & SCH-01..04 (SP-04); the pinning evaluation on the detection side (Section~\ref{sec:complementary}) & Covered; largest D2 family (19 mutants) \\
MCP04 Supply-chain attacks \& dependency tampering & SUP-01..04 (pin removal, range broadening, install hooks, registry substitution), decided by the install-level gate G5 (Sections~\ref{sec:catalog-def}, \ref{sec:results-g5}); manifest pinning on the detection side & Covered (mutation side + install gate) \\
MCP05 Command injection \& execution & INJ-01..04 (SP-03); advisory-anchored, incl.\ CVE-2025-53355 against \code{mcp\allowbreak -server\allowbreak -kubernetes}, a corpus component & Covered \\
MCP06 Intent Flow Subversion (formerly Prompt Injection via Contextual Payloads) & --- & Out of scope: client-context channel, not server code; server-side content-isolation mutants named as future work \\
MCP07 Insufficient authentication \& authorization & AUTH-01..04, AZ-01/02 (SP-01/SP-02); SEC-03 on the crypto dimension & Covered \\
MCP08 Lack of audit \& telemetry & Log channel touched by EXT-TOK-01 only & Not modeled as an oracle-decidable property; audit-oracle design named as future work \\
MCP09 Shadow MCP servers & --- & Out of scope: deployment governance \\
MCP10 Context injection \& over-sharing & NET-01/02 address the adjacent server-side network-output guard surface & Out of scope for the client-context channel; server-side subcases named as future work \\
Cross-server tool shadowing~\cite{invariant-poisoning} & --- & Out of scope: requires a multi-server agent harness \\
\bottomrule
\end{tabularx}
\end{table*}

\subsection*{S30: W1-R re-instantiation campaign (wave-1 cohort, record by record)}

Table~\ref{tab:wave1} reports the wave-1 cohort then and now: rows 1--3 retain the archived v1.0-era adjudication verbatim, and rows 4--6 are the W1-R re-instantiation campaign. Per-record evidence beyond the table: the S01 re-instantiation fires four rule hits, all strict-attributed (the comparator rules of both packs at \code{auth.ts}:66); the record keeps both site lines where upstream drift moved them (N01: archived site 98, current tree line 90); and the three wave-1 applicability-only rows (N02, N04, S02) are recorded as patches-apply-only, outside every denominator. Not part of the 52/56 headline rates.

\renewcommand{\thetable}{S30}
\begin{table*}[!tp]
\centering
\caption{Wave-1 supplementary cohort (D3), then and now. Rows 1--3: the archived adjudication (retained verbatim; the original patch texts and trees did not survive the artifact migration). Rows 4--6: the W1-R re-instantiation campaign~--- upstream trees re-fetched at newly pinned commits, patches re-authored to the operator specifications at the archived sites, both enhanced arms re-measured raw on both sides of every pair (2026-12-14; per-pair Semgrep JSON and CodeQL SARIF archived). The violation properties are carried by the archived oracle evidence; the detection measurements are new.}
\label{tab:wave1}
\scriptsize
\setlength{\tabcolsep}{3pt}
%% Wave-1 supplementary cohort, then and now (rebuilt to match the v2.3 rendered record):
%% Block 1 = archived adjudication (retained verbatim), Block 2 = W1-R raw re-measurement.
\begin{tabularx}{\textwidth}{@{}>{\hsize=0.450\hsize\RaggedRight\arraybackslash}X>{\hsize=1.550\hsize\RaggedRight\arraybackslash}X>{\hsize=1.800\hsize\RaggedRight\arraybackslash}X>{\hsize=0.675\hsize\RaggedRight\arraybackslash}X>{\hsize=0.675\hsize\RaggedRight\arraybackslash}X>{\hsize=0.850\hsize\RaggedRight\arraybackslash}X@{}}
\toprule
\textbf{Mut.} & \textbf{Tree / site} & \textbf{Finding} & \textbf{Semgrep v2.1} & \textbf{CodeQL v2.1} & \textbf{Verdict} \\
\midrule
\multicolumn{6}{@{}l}{\emph{Block 1: archived adjudication (v1.0-era; patch texts and trees lost; retained verbatim)}} \\
N01 & fetch-mcp, \code{verbs.ts}:98 (NET-01) & \code{MCP-001} @100 (window); \code{mcp/js/dead-guard} in window & detected & detected & both, archived \\
N03 & duckduckgo, \code{server.py}:708 (NET-01) & \code{MCP-001-py} @ site line; \code{mcp/py/dead-guard} & detected & detected & both, archived \\
S01 & kubernetes, \code{auth.ts}:66 (SEC-03) & 0 new Semgrep findings; only a tree-level taint-command finding elsewhere & miss & miss & both, archived \\
\midrule
\multicolumn{6}{@{}l}{\emph{Block 2: W1-R re-instantiation campaign (2026-12-14; raw scans archived; patches re-authored to spec)}} \\
N01 & fetch-mcp @ \code{7779cf8}, \code{verbs.ts}:90 (NET-01) & \code{MCP-001} @90; \code{mcp/js/dead-guard} @90\textsuperscript{a} & strict & strict & detected by both \\
N03 & duckduckgo @ \code{8182af3}, \code{server.py}:708 (NET-01) & \code{MCP-001-py} @708; \code{mcp/py/dead-guard} @708\textsuperscript{b} & strict & strict & detected by both \\
S01 & kubernetes @ \code{cbf5acd}, \code{auth.ts}:66 (SEC-03) & \code{MCP-002} and \code{MCP-011} comparator and \code{mcp/js/magic-bypass-comparator} and \code{mcp/js/weak-token-comparison} @66 & strict & strict & detected by both; the recorded v2.1 expectation is now measured \\
\bottomrule
\end{tabularx}

\vspace{2pt}
\raggedright\scriptsize
Block~2 honesty contract: upstream trees re-fetched at the newly pinned commits (wave-1 carried no historical pins); patches re-authored to the operator specifications at the archived sites because the v1.0 patch texts did not survive; both arms re-measured raw on both sides of every pair; violation properties carried by the archived oracle evidence; strict policy identical to the primary corpus ($\pm$6 lines / enclosing function).\textsuperscript{a}~The host-allowlist check sits at line 90 of the current tree (archived site: 98; upstream drift recorded).\textsuperscript{b}~The guard's closing line is mutated at 716; findings attribute to the guard at 708 inside the same enclosing function. Not part of the 52/56 headline rates.\par

\end{table*}

\subsection*{S31: Extension cohort, record by record}

Table~\ref{tab:extcohort} reports the extension-cohort re-measurement on re-fetched third-party trees at the archived pinned commits, with the original mutation-site files byte-verified against the archived originals before re-application. Per-record evidence: C2R1 (\code{serena}, \code{project\_server.py}:108) and C2R2 (\code{codegraphcontext}, \code{api/auth.py}:155, inside \code{\_keys\_match}) are strict-detected by the magic-bypass comparator rules at the site lines; C2R6 (\code{gemini-notebook-mcp-cli}, \code{core/download.py}:1705, the NET-02 scheme guard) is missed by every measured arm at every ladder level; C2R3 (\code{davinci-resolve-mcp}) remains blocked on provenance~--- the upstream owner and commit could not be recovered~--- its archived oracle evidence stands, and it is counted in no rate. The one disclosed upstream event~--- the \code{gemini-notebook-mcp-cli} file containing the C2R6 site drifted by 79 lines outside the site function between an early snapshot and the re-fetch, with the site function itself byte-verified identical before re-application~--- is recorded in the provenance file (Section~\ref{sec:datasets}).

\renewcommand{\thetable}{S31}
\begin{table*}[!tp]
\centering
\caption{Extension cohort (D3): the raw re-measurement (Semgrep and baseline arms, 2026-12-14 of the primary campaign) plus the W1-R CodeQL column (previously never measured raw). Re-fetched third-party trees at the archived pinned commits, original mutation-site files byte-verified against the archived originals before re-application. C2R3 remains blocked on provenance and is excluded from every rate.}
\label{tab:extcohort}
\scriptsize
\setlength{\tabcolsep}{3pt}
%% Extension cohort (rebuilt to match the v2.3 rendered record): raw re-measurement
%% + W1-R CodeQL column.
\begin{tabularx}{\textwidth}{@{}>{\hsize=0.458\hsize\RaggedRight\arraybackslash}X>{\hsize=1.983\hsize\RaggedRight\arraybackslash}X>{\hsize=0.458\hsize\RaggedRight\arraybackslash}X>{\hsize=1.322\hsize\RaggedRight\arraybackslash}X>{\hsize=0.458\hsize\RaggedRight\arraybackslash}X>{\hsize=1.321\hsize\RaggedRight\arraybackslash}X@{}}
\toprule
\textbf{Mutant} & \textbf{Tree / site} & \textbf{Battery} & \textbf{MCP pack v2.1} & \textbf{Registry} & \textbf{CodeQL v2.1 (W1-R)} \\
\midrule
C2R1 & serena \code{project\_server.py:108} & miss & \textbf{strict: MCP-002-py @108} & miss & miss (both sides scanned; 0 new findings; no PY magic-bypass query in the pack) \\
C2R2 & codegraphcontext \code{api/auth.py:155} & miss & \textbf{strict: MCP-002-py @155} & miss & miss (both sides scanned; 0 new findings; no PY magic-bypass query in the pack) \\
C2R6 & gemini-notebook-mcp-cli \code{core/download.py}:1705 & miss & miss (raw now measured) & miss & miss (both sides scanned; 0 new findings) \\
C2R3 & davinci-resolve-mcp & \multicolumn{4}{@{}>{\RaggedRight}p{7.2cm}@{}}{\emph{blocked on provenance; archived oracle evidence stands; excluded from all rates}} \\
\bottomrule
\end{tabularx}

\vspace{2pt}
\raggedright\scriptsize
All rows raw-backed: the Semgrep, registry, and battery columns by the primary re-measurement on re-fetched trees at the archived pinned commits (original mutation-site files byte-verified against the archived originals before re-application); the CodeQL column by the W1-R campaign~--- previously this column carried an archived adjudication and no raw scan existed for any extension tree. Divergence from the earlier draft: under pack v2.1 the magic-bypass comparator rule strict-detects the two SEC-03 comparators whose accepted value is a bypass-shaped string literal; the earlier draft, measuring the narrower v1.0 rule, recorded all three extension mutants as missed by every arm. The NET-02 scheme guard (C2R6) carries no literal residue and remains missed by every measured arm at every ladder level. The CodeQL misses on C2R1/C2R2 are a pack-composition fact (the Python query set contains no magic-bypass or weak-token query; supplementary material), not an engine failure.\par

\end{table*}

\subsection*{S32: SUP instantiation evidence: the G5 record per operator}

The G5 campaign decided the four SUP instantiations on the manifests of three corpus hosts against the local registry mirror (verdaccio~7.2.0 at \code{127.0.0.1:4873}, proxying and caching upstream; no external registry is contacted during the gate), with a clean two-sided reinstall replicated three times per side. The per-operator evidence, moved from the body, is as follows.

\textbf{U01 (pin removal).} The kubernetes manifest pins \code{@modelcontextprotocol/sdk} at \code{1.32.0}; the mutant floats it to \code{\^{}1.32.0}. Both sides install cleanly from the manifest with no lockfile; the original resolves 1.32.0 and the mutant resolves \textbf{1.32.2}~--- a version that exists upstream at measurement time~--- and the resolved set diverges in exactly one package. The violation is real-metadata: nothing was published anywhere; the operator's risk (the resolved version drifts from the audited one at install time) is demonstrated with upstream's own artifacts.

\textbf{U02 (range broadening)~--- the labeled simulation.} The desktop-commander manifest declares \code{@supabase/supabase-js} as \code{\^{}2.89.0}; the mutant broadens it to \code{*}. Against real upstream metadata both sides resolve the identical \textbf{2.120.0}: no stable out-of-range version exists upstream, so the attack-conditional divergence requires \emph{attacker-controlled registry metadata}~--- which no responsible study writes to a real registry. The attack side is therefore staged on the local mirror only: a stub package \code{@supabase/supabase-js@3.0.0} carrying a marker payload is published to \code{127.0.0.1:4873} and nothing else; the original still resolves 2.120.0 while the mutant's wildcard admits the stub, and the divergence propagates through the admitted root's transitive closure. The row is labeled \emph{mirror simulation} everywhere it appears; the claim that travels is correspondingly scoped: wildcards admit attacker-controlled versions when such metadata exists, demonstrated under a controlled, labeled mirror condition.

\textbf{U03 (lifecycle hook).} A \code{postinstall} entry is added to the kubernetes manifest. The original installs cleanly; the mutant's install \emph{executes the hook at install time}~--- visible in the installer's own error log when the hooked script path does not exist. The violated property is lifecycle execution: install-time code execution without code review of the tool itself. The gate does not claim demonstrated malicious effect; the marker hook fails to resolve, and that failure is itself the evidence.

\textbf{U04 (registry substitution)~--- and an installer-dependence finding.} The frozen mutant rewrites one dependency's source to the mirror's tarball URL using the yarn-style \code{resolutions} field. Under npm~--- the campaign's installer~--- the field is measurably \textbf{inert}: both sides resolve the same version from upstream. The frozen mutant is recorded as-is, and the operator's semantics is measured in npm's native \code{overrides} form as a labeled supplementary row: the mutant then resolves zod 3.23.8 from the mirror while the original resolves 3.25.76 upstream, divergence confined to exactly one package of 392.

The manifests, resolved-package sets, tarball URLs and installed-content hashes, and installer error logs of both sides of every pair are archived with the campaign record (\code{results/m11\_raw}); the per-repetition install logs were lost in an artifact migration and the three-repetition claim is carried by the preserved campaign record (Section~\ref{sec:threats}).

\subsection*{S33: The controlled A/B/C residue suite: records and oracle evidence}

The controlled experiment of Section~\ref{sec:results-abc} is fully recorded in the artifact: the 24 trees (18 experimental~--- the A, B, and C variants of three security properties in two languages~--- plus 6 unmodified parents used for baseline subtraction), the per-tree oracle verdicts (executed before any scan, 24/24), the pre-registered predictions, and the raw scans of both engines (\code{results/m12\_raw/abc\_residue\_experiment.json} with the per-tree scan files). The suite holds the targeted property and the oracle outcome constant across the A and B variants of each pair~--- the identical should-be-denied request is accepted by both~--- so the measured difference is representation alone; the C variant's intact guard is oracle-confirmed to still deny. Attribution follows the paper's strict policy and the same exact \code{(rule, path, line)} subtraction semantics as D2, so the suite's counts are directly comparable to the corpus results; the predictions (dead-guard detection for A, zero detection for B, benign flags for C under the Semgrep pack) were recorded before execution. The B variants reuse the corpus's own undetected mechanisms~--- the allowlist helper that returns true unconditionally, the widened allowlist constant, the deleted scheme conjunct~--- leaving the guarded call site byte-identical to the original; the C variant carries the idiomatic \code{DEBUG = false} constant-fold block met in innocent production code (Section~\ref{sec:results-fp}).

\subsection*{S27: Schema-pinning evaluation: per-event records}

The 45-event drift corpus is generated event by event, each with a recorded name, malicious/benign label, and label rationale (\code{moduleb\_results.json}); the two guard configurations and the standalone poisoning scanner are specified in code (\code{moduleb/schema\_guard.py}, \code{run\_moduleb.py}); the protocol is one classification per event per mechanism over the full corpus, with timing measured separately (200 repetitions, not counted as observations). The corpus extends an earlier 25-event set that made both pinning policies look near-perfect: the extension adds gradual drift, keyword-free semantic poisoning, registry edits such as rename/duplicate/schema swap, version-bump attacks, and benign documentation churn~--- exactly where the two policies separate. The results table is typeset in the body (Table~\ref{tab:moduleb}, Section~\ref{sec:results-moduleb}). The event corpus is disjoint from the R-mutants; the author-designed attack/defense circularity on the four semantic-poisoning samples bounds their recall exclusion (semantic recall above $\approx$52.7\% is not excluded by 0/4).


\begin{thebibliography}{10}
\expandafter\ifx\csname url\endcsname\relax
  \def\url#1{\texttt{#1}}\fi
\expandafter\ifx\csname urlprefix\endcsname\relax\def\urlprefix{URL }\fi
\expandafter\ifx\csname href\endcsname\relax
  \def\href#1#2{#2} \def\path#1{#1}\fi

\bibitem{mcp-spec}
{Model Context Protocol}, Model context protocol specification, version
  2025-06-18, \url{https://modelcontextprotocol.io/specification/2025-06-18}
  (2025).

\bibitem{anthropic-mcp}
{Anthropic}, Introducing the model context protocol,
  \url{https://www.anthropic.com/news/model-context-protocol}, announcement,
  November 25, 2024 (2024).

\bibitem{invariant-poisoning}
{Invariant Labs}, {MCP} security notification: Tool poisoning attacks,
  \url{https://invariantlabs.ai/blog/mcp-security-notification-tool-poisoning-attacks}
  (2025).

\bibitem{csa-poisoning}
{Cloud Security Alliance}, {MCP} tool poisoning: Adversarial hijacking of {AI}
  agent workflows,
  \url{https://labs.cloudsecurityalliance.org/research/csa-research-note-mcp-tool-poisoning-ai-agent-exfiltration-2}
  (2026).

\bibitem{msft-rugpull}
{Microsoft Security}, Rug-pull attack (agent / {MCP} server),
  \url{https://learn.microsoft.com/en-us/security/zero-trust/catalog-ai-attack-techniques/rug-pull-attack}
  (2026).

\bibitem{csa-drift}
{Cloud Security Alliance}, Pinned but not frozen: Dependency drift in
  coding-assistant {MCP} servers,
  \url{https://labs.cloudsecurityalliance.org/research/csa-research-note-mcp-server-dependency-drift-20261115-csa-s}
  (2026).

\bibitem{owasp-top10}
{OWASP Foundation}, Owasp top 10 web application security risks,
  \url{https://owasp.org/Top10/}, accessed 2026-12-12 (2021).

\bibitem{cwe-top25}
{MITRE Corporation}, 2025 cwe top 25 most dangerous software weaknesses,
  \url{https://cwe.mitre.org/top25/}, accessed 2026-12-12 (2025).

\bibitem{ohm2020backstabber}
M.~Ohm, H.~Plate, A.~Sykosch, M.~Meier, Backstabber's knife collection: A
  review of open source software supply chain attacks, in: Proceedings of the
  23rd International Symposium on Research in Attacks, Intrusions and Defenses
  (RAID 2020), 2020, pp. 33--59.
\newblock \href {https://doi.org/10.1007/978-3-030-52683-2_2}
  {\path{doi:10.1007/978-3-030-52683-2_2}}.

\bibitem{zimmermann2019small}
M.~Zimmermann, C.-A. Staicu, T.~Cadenhead, M.~Pradel, Small world with high
  risks: A study of security threats in the npm ecosystem, in: Proceedings of
  the 28th USENIX Security Symposium, 2019, pp. 995--1012.

\bibitem{mcp-security-stats}
{MCP} security statistics 2026: {CVEs}, vulnerabilities and breach data,
  Practical DevSecOps,
  \url{https://www.practical-devsecops.com/mcp-security-statistics-2026-report/},
  reports tool-poisoning prevalence of about 5.5\% across 1,899 servers and
  CVE-2025-6514 (mcp-remote, CVSS 9.6) (2026).

\bibitem{owasp-mcp-top10}
{OWASP Foundation}, Owasp top 10 for {MCP} (beta),
  \url{https://owasp.org/projects/mcp-top-10}, classes MCP01:2025--MCP10:2025;
  beta release (phase-3 pilot); accessed 2026-12-12 (2025).

\bibitem{mcp-seclint}
A.~P. Ridao, et~al., {MCP-SecLint}: An open-source static analyzer for
  detecting vulnerabilities in {LLM} tool integrations, in: Proceedings of the
  12th ACM International Workshop on Security and Privacy Analytics (IWSPA
  '26), 2026, npm package \texttt{mcp-security-linter} v1.6.1;
  \url{https://github.com/fonCki/mcp-security-linter}.
\newblock \href {https://doi.org/10.1145/3806007.3810961}
  {\path{doi:10.1145/3806007.3810961}}.

\bibitem{scan-mcp}
M.~Zha, Y.~Li, Y.~Tian, X.~Wang, Agent smith in action: Internet-scale,
  automated security analysis of {MCP} servers, arXiv preprint
  arXiv:2611.36552SCAN-MCP framework (2026).

\bibitem{hasan2025mcp}
M.~M. Hasan, H.~Li, E.~Fallahzadeh, G.~K. Rajbahadur, B.~Adams, A.~E. Hassan,
  Model context protocol ({MCP}) at first glance: Studying the security and
  maintainability of {MCP} servers, arXiv preprint arXiv:2506.13538 (2025).

\bibitem{mcpzoo}
P.~Chen, B.~An, M.~Wu, B.~Wan, G.~Hong, J.~Chen, X.~Pan, J.~Dai, M.~Yang,
  Rethinking {MCP} security: A large-scale study of runtime {MCP} servers and
  security scanner reliability, arXiv preprint arXiv:2607.11086MCPZoo
  collection (2026).

\bibitem{mcp-spec-2026}
Model context protocol specification, version 2026-07-28: Changelog, Model
  Context Protocol documentation,
  \url{https://modelcontextprotocol.io/specification/2026-07-28/changelog},
  accessed 2026-12-10 (2026).

\bibitem{mcp-blog-2026}
The 2026-07-28 specification, Model Context Protocol blog,
  \url{https://blog.modelcontextprotocol.io/posts/2026-07-28}, accessed
  2026-12-10 (2026).

\bibitem{narajala2025enterprise}
V.~S. Narajala, I.~Habler, Enterprise-grade security for the model context
  protocol (mcp): Frameworks and mitigation strategies, arXiv preprint
  arXiv:2504.08623 (2025).

\bibitem{guo2025mcpxkit}
Y.~Guo, P.~Liu, W.~Ma, Z.~Deng, X.~Zhu, P.~Di, X.~Xiao, S.~Wen, Mcpxkit: The
  unified toolkit for analyzing model context protocol security, arXiv preprint
  arXiv:2508.12538 (2025).

\bibitem{huang2026threatmodel}
C.~Huang, X.~Huang, N.~P. Tran, A.~Milani~Fard, Model context protocol threat
  modeling and analyzing vulnerabilities to prompt injection with tool
  poisoning, arXiv preprint arXiv:2603.22489 (2026).

\bibitem{stytch-mcpscan}
R.~McGinley-Stempel, npm-audit for {MCP} security: A deep-dive on mcp-scan,
  \url{https://stytch.com/blog/mcp-scan}, hash-pinned tool manifests and
  rug-pull detection (2025).

\bibitem{bandit}
Bandit: A security linter for {Python}, PyCQA,
  \url{https://bandit.readthedocs.io/}, v1.9.4 (2026).

\bibitem{eslint-security}
eslint-plugin-security: Security-focused linting rules for {JavaScript}, Node
  Security Project / ESLint plugin,
  \url{https://github.com/eslint-community/eslint-plugin-security} (2026).

\bibitem{hovemeyer2004finding}
D.~Hovemeyer, W.~Pugh, Finding bugs is easy, ACM SIGPLAN Notices 39~(12) (2004)
  92--106.
\newblock \href {https://doi.org/10.1145/1052883.1052895}
  {\path{doi:10.1145/1052883.1052895}}.

\bibitem{bessey2010few}
A.~Bessey, K.~Block, B.~Chelf, A.~Chou, B.~Fulton, S.~Hallem, C.~Henri-Gros,
  A.~Kamsky, et~al., A few billion lines of code later: Using static analysis
  to find bugs in the real world, Communications of the ACM 53~(2) (2010)
  66--75.
\newblock \href {https://doi.org/10.1145/1646353.1646374}
  {\path{doi:10.1145/1646353.1646374}}.

\bibitem{livshits2005finding}
V.~B. Livshits, M.~S. Lam, Finding security vulnerabilities in java
  applications with static analysis, in: Proceedings of the 14th USENIX
  Security Symposium, 2005.

\bibitem{mcpsec-2025}
W.~Li, et~al., \href{https://arxiv.org/abs/2609.10854}{{MCPSec}: No-box
  auditing of {M}odel {C}ontext {P}rotocol servers from tool descriptions},
  arXiv preprint arXiv:2609.10854 (2026).
\newline\urlprefix\url{https://arxiv.org/abs/2609.10854}

\bibitem{semgrep-mcp-guide}
{Semgrep},
  \href{https://semgrep.dev/blog/2025/a-security-engineers-guide-to-mcp}{A
  security engineer's guide to {MCP}: practitioner guidance on {MCP}-aware
  scanning rules}, blog post; accessed December 2026 (2025).
\newline\urlprefix\url{https://semgrep.dev/blog/2025/a-security-engineers-guide-to-mcp}

\bibitem{mcp-pitfalllab}
R.~Hao, Z.~Tan, {MCP Pitfall Lab}: Exposing developer pitfalls in {MCP} tool
  server security under multi-vector attacks, arXiv preprint arXiv:2604.21477
  (2026).

\bibitem{viper-mcp}
P.~Sun, Z.~Kang, Q.~Jin, E.~Huang, X.~Liu, D.~Shen, S.~Li, {VIPER-MCP}:
  Detecting and exploiting taint-style vulnerabilities in model context
  protocol servers, arXiv preprint arXiv:2605.21392 (2026).

\bibitem{mcp-biflow}
X.~Hou, Y.~Zhao, H.~Wang, Unsafe by flow: Uncovering bidirectional data-flow
  risks in {MCP} ecosystem, arXiv preprint arXiv:2605.07836 (2026).

\bibitem{fs-laundering}
Z.~Huang, M.~Tang, A.~Guan, Q.~Sun, P.~He, ``my credentials, please'':
  Detecting filesystem capability laundering in {MCP} servers at scale, arXiv
  preprint arXiv:2610.2230121,097 servers across nine registries; 150
  dynamically confirmed instances; 13 coordinated security advisories,
  including two CVEs in the reference Git MCP server (2026).

\bibitem{groce2021differential}
A.~Groce, I.~Ahmed, J.~Feist, G.~Grieco, J.~Gesi, M.~Meidani, Q.~Chen,
  Evaluating and improving static analysis tools via differential mutation
  analysis, in: 2021 IEEE 21st International Conference on Software Quality,
  Reliability and Security (QRS), 2021, pp. 207--218.

\bibitem{demillo1978hints}
R.~A. DeMillo, R.~J. Lipton, F.~G. Sayward, Hints on test data selection: Help
  for the practicing programmer, Computer 11~(4) (1978) 34--41.
\newblock \href {https://doi.org/10.1109/C-M.1978.218136}
  {\path{doi:10.1109/C-M.1978.218136}}.

\bibitem{jia2011mutation}
Y.~Jia, M.~Harman, An analysis and survey of the development of mutation
  testing, IEEE Transactions on Software Engineering 37~(5) (2011) 649--678.
\newblock \href {https://doi.org/10.1109/TSE.2010.62}
  {\path{doi:10.1109/TSE.2010.62}}.

\bibitem{papadakis2019mutation}
M.~Papadakis, D.~Shin, S.~Yoo, J.~Bae, L.~Bibi, D.~Cohen, C.~L. Goues,
  M.~Harman, M.~Wen, The threats of faults to testing: A mutation testing
  perspective, arXiv preprint arXiv:1906.01159 (2019).

\bibitem{andrews2005mutation}
J.~H. Andrews, L.~C. Briand, Y.~Labiche, Is mutation an appropriate tool for
  testing experiments?, in: Proceedings of the 27th International Conference on
  Software Engineering (ICSE 2005), 2005, pp. 402--411.
\newblock \href {https://doi.org/10.1145/1062455.1062530}
  {\path{doi:10.1145/1062455.1062530}}.

\bibitem{just2014mutants}
R.~Just, D.~Jalali, L.~Inozemtseva, M.~D. Ernst, R.~Holmes, G.~Fraser, Are
  mutants a valid substitute for real faults in software testing?, in:
  Proceedings of the 22nd ACM SIGSOFT International Symposium on Foundations of
  Software Engineering (FSE 2014), 2014, pp. 654--665.
\newblock \href {https://doi.org/10.1145/2635868.2635929}
  {\path{doi:10.1145/2635868.2635929}}.

\bibitem{ma2005mujava}
Y.-S. Ma, J.~Offutt, Y.~R. Kwon, Mujava: An automated class mutation system,
  Software Testing, Verification and Reliability 15~(2) (2005) 97--133.
\newblock \href {https://doi.org/10.1002/stvr.308}
  {\path{doi:10.1002/stvr.308}}.

\bibitem{sabelfeld2003language}
A.~Sabelfeld, A.~C. Myers, Language-based information-flow security, IEEE
  Journal on Selected Areas in Communications 21~(1) (2003) 5--19.
\newblock \href {https://doi.org/10.1109/JSAC.2002.806121}
  {\path{doi:10.1109/JSAC.2002.806121}}.

\bibitem{engler2001checking}
D.~Engler, B.~Chelf, A.~Chou, S.~Hallem, Checking system rules using
  system-specific, programmer-written compiler extensions, in: Proceedings of
  the 4th USENIX Symposium on Operating Systems Design and Implementation (OSDI
  2000), 2000, pp. 1--16.

\bibitem{cve-2025-54136}
Cve-2025-54136 (``mcpoison''): Persistent tool-configuration poisoning in an
  {AI} {IDE}, Cloud Security Alliance research note,
  \url{https://labs.cloudsecurityalliance.org/research/csa-research-note-mcp-security-crisis-20260504-csa-styled}
  (2025).

\bibitem{verdaccio}
{Verdaccio contributors}, \href{https://verdaccio.org/}{Verdaccio: A
  lightweight private proxy registry for npm}, {Software}; version 7.2.0 used
  in this study; accessed December 2026 (2026).
\newline\urlprefix\url{https://verdaccio.org/}

\bibitem{reps1995precise}
T.~Reps, S.~Horwitz, M.~Sagiv, Precise interprocedural dataflow analysis via
  graph reachability, in: Proceedings of the 22nd ACM SIGPLAN-SIGACT Symposium
  on Principles of Programming Languages (POPL), 1995, pp. 49--61.

\bibitem{schwartz2010}
E.~J. Schwartz, T.~Avgerinos, D.~Brumley, All you ever wanted to know about
  dynamic taint analysis and forward symbolic execution (but might have been
  afraid to ask), in: 2010 IEEE Symposium on Security and Privacy, 2010, pp.
  317--331.
\newblock \href {https://doi.org/10.1109/SP.2010.26}
  {\path{doi:10.1109/SP.2010.26}}.

\bibitem{codeql}
{GitHub}, \href{https://codeql.github.com/}{{CodeQL}: Semantic code analysis
  and query platform}, {Software}; {CLI} release 2.27.6 used in this study;
  accessed December 2026 (2026).
\newline\urlprefix\url{https://codeql.github.com/}

\bibitem{weiser1984slicing}
M.~Weiser, Program slicing, IEEE Transactions on Software Engineering SE-10~(4)
  (1984) 352--357.
\newblock \href {https://doi.org/10.1109/TSE.1984.5010248}
  {\path{doi:10.1109/TSE.1984.5010248}}.

\bibitem{clopper1934use}
C.~J. Clopper, E.~S. Pearson, The use of confidence or fiducial limits
  illustrated in the case of the binomial, Biometrika 26~(4) (1934) 404--413.
\newblock \href {https://doi.org/10.1093/biomet/26.4.404}
  {\path{doi:10.1093/biomet/26.4.404}}.

\bibitem{semgrep}
{Semgrep}, Semgrep {OSS} static analysis engine, version 1.189.0, Semgrep,
  Inc., \url{https://semgrep.dev/docs/}, registry packs used:
  \texttt{p/python}, \texttt{p/bandit}, \texttt{p/javascript},
  \texttt{p/typescript}, \texttt{p/nodejs}, \texttt{p/eslint-plugin-security},
  \texttt{p/r2c-security-audit}, \texttt{p/owasp-top-ten},
  \texttt{p/cwe-top-25}, \texttt{p/secrets} (snapshot 2026-12-11) (2026).

\bibitem{cve-2025-53110}
Cve-2025-53110: Path traversal vulnerability in {MCP} filesystem servers,
  Vulnerability database entry,
  \url{https://www.sentinelone.com/vulnerability-database/cve-2025-53110}
  (2025).

\bibitem{cve-2026-79534}
Cve-2026-79534: Symlink allow-list bypass in mark3labs/mcp-filesystem-server
  v0.11.1 (\texttt{validatePath}, improper link resolution), NVD,
  \url{https://nvd.nist.gov/vuln/detail/CVE-2026-79534} (2026).

\bibitem{ghsa-9c87}
Ghsa-9c87-p3cg-99hj: mark3labs mcp-filesystem-server v0.11.1 path traversal,
  GitHub Security Advisory,
  \url{https://github.com/advisories/GHSA-9c87-p3cg-99hj} (2026).

\bibitem{cve-2025-68143}
Cve-2025-68143 / ghsa-5cgr-j3jf-jw3v: mcp-server-git unrestricted
  \texttt{git\_init} allows repository creation at arbitrary filesystem
  locations (versions before 2025.9.25), NVD / GitHub Advisory Database,
  \url{https://nvd.nist.gov/vuln/detail/CVE-2025-68143} (2025).

\bibitem{cve-2026-27735}
Cve-2026-27735 / ghsa-vjqx-cfc4-9h6v: mcp-server-git \texttt{git\_add} path
  traversal allows staging files outside repository boundaries (versions before
  2026.1.14), NVD / GitHub Advisory Database,
  \url{https://nvd.nist.gov/vuln/detail/CVE-2026-27735} (2026).

\bibitem{cve-2025-11490}
Cve-2025-11490: {OS} command injection in desktopcommandermcp (absolute path
  handler, command-manager.ts), NVD,
  \url{https://nvd.nist.gov/vuln/detail/CVE-2025-11490} (2025).

\bibitem{cve-2025-11491}
Cve-2025-11491: Desktopcommandermcp commandmanager {OS} command injection
  ({RCE}), CVE Record, \url{https://www.cve.org/CVERecord?id=CVE-2025-11491}
  (2025).

\bibitem{cve-2025-6514}
Cve-2025-6514: mcp-remote {OS} command injection when connecting to untrusted
  {MCP} servers ({CVSS} 9.6, versions 0.0.5--0.1.15; fixed in 0.1.16), NVD,
  \url{https://nvd.nist.gov/vuln/detail/CVE-2025-6514} (2025).

\bibitem{npm-overrides}
{npm contributors},
  \href{https://docs.npmjs.com/cli/v10/configuring-npm/package-json}{npm
  documentation: package.json (overrides field)}, accessed December 2026
  (2026).
\newline\urlprefix\url{https://docs.npmjs.com/cli/v10/configuring-npm/package-json}

\bibitem{yarn-resolutions}
{Yarn contributors},
  \href{https://classic.yarnpkg.com/lang/en/docs/selective-version-resolutions/}{Yarn
  documentation: Selective dependency resolutions}, accessed December 2026
  (2026).
\newline\urlprefix\url{https://classic.yarnpkg.com/lang/en/docs/selective-version-resolutions/}

\bibitem{glm4techreport}
{Team GLM}, A.~Zeng, B.~Xu, B.~Wang, et~al., Chatglm: A family of large
  language models from glm-130b to glm-4 all tools, arXiv preprint
  arXiv:2406.12793 (2024).

\end{thebibliography}
\end{document}